\documentclass[longauth]{aa}

\usepackage{graphicx}
\usepackage{txfonts}
\usepackage[breaklinks=true]{hyperref}
\usepackage{xspace}
\usepackage[dvipsnames]{xcolor}
\usepackage[normalem]{ulem}
\usepackage{multicol}
\usepackage{booktabs}
\usepackage{supertabular}
\usepackage{journals}
\usepackage{listings}
\usepackage{algpseudocode,algorithm}

\definecolor{dkgreen}{rgb}{0,0.6,0}
\definecolor{gray}{rgb}{0.5,0.5,0.5}
\definecolor{mauve}{rgb}{0.58,0,0.82}
\newcommand{\orcit}[1]{\protect\href{https://orcid.org/#1}{\protect\includegraphics[width=8pt]{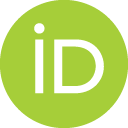}}}
\newcommand{\instref}[1]{\inst{\ref{inst:#1}}}

\newcommand{\gaia}{\textit{Gaia}\xspace}
\newcommand{\gdr}[1]{\gaia~DR#1\xspace}

\newcommand{\gaiaxpy}{\texttt{GaiaXPy}\xspace}

\newcommand{\xp}{{BP/RP}\xspace}
\newcommand{\gband}{\ensuremath{G}\xspace}
\newcommand{\bprp}{\ensuremath{G_{\rm BP}-G_{\rm RP}}\xspace}
\newcommand{\gbp}{\ensuremath{G_{\rm BP}}\xspace}
\newcommand{\grp}{\ensuremath{G_{\rm RP}}\xspace}

\newcommand{\Msun}{\ensuremath{{\rm M}_\odot}}

\newcommand{\aij}{$a_{\rm ij}$\xspace}

\authorrunning{F.~De~Angeli~et~al.}

\begin{document} 

\title{\gaia Data Release 4: BP/RP spectra calibration and catalogue} 

\author{
F.~De~Angeli\orcit{0000-0003-1879-0488}\instref{ioa}\fnmsep\thanks{Corresponding author: F.~De~Angeli\newline
e-mail: \href{mailto:fda@ast.cam.ac.uk}{\tt fda@ast.cam.ac.uk}}
\and
P.~Montegriffo\orcit{0000-0001-5013-5948}\instref{oabo} 
\and
R.~Andrae\orcit{0000-0001-8006-6365}\inst{\ref{inst:mpia},\ref{inst:dza}}
\and
P.~W.~Burgess~\orcit{0009-0002-6668-4559}\instref{ioa} 
\and
M.~Riello \orcit{0000-0002-3134-0935}\instref{ioa} 
\and
D.~W.~Evans \orcit{0000-0002-6685-5998}\instref{ioa}
\and
J.~M.~Carrasco \orcit{0000-0002-3029-5853}\inst{\ref{inst:ub},\ref{inst:ubextra},\ref{inst:ubieec}}
\and
M.~Bellazzini \orcit{0000-0001-8200-810X}\instref{oabo}
\and
G.~Busso \orcit{0000-0003-0937-9849}\instref{ioa}
\and
L.~Delchambre\instref{liege}
\and
M.~Fouesneau\instref{mpia} 
\and
D.~Capilla-Guilarte\instref{ioa}
\and
Z.~Kostrzewa-Rutkowska\inst{\ref{inst:leiden}}
\and
D.~Ruz-Mieres \orcit{0000-0002-9455-157X}\instref{ioa}
\and
C.~Cacciari \orcit{0000-0001-5174-3179}\instref{oabo}
\and
M.~Davidson\instref{ifa}
\and
D.~L.~Harrison \orcit{0000-0001-8687-6588}\inst{\ref{inst:ioa}}
\and
S.~T.~Hodgkin \orcit{0000-0002-5470-3962}\instref{ioa}
\and
P.~J.~Osborne\instref{ioa}
\and
E.~Pancino~\orcit{0000-0003-0788-5879}\inst{\ref{inst:oafi}}
\and
Y.~Fremat\instref{brussels}
\and
N.~C.~Hambly \orcit{0000-0002-9901-9064}\instref{ifa}
\and 
L.~M.~Sarro\instref{uned}
\and
R.~Sordo\instref{oapd}
\and 
S.~Ahmed\instref{ioa}
\and
G.~Altavilla~\orcit{0000-0002-9934-1352}\inst{\ref{inst:oaroma},\ref{inst:asi}}
\and
M.~A.~Barstow \orcit{0000-0002-7116-3259}\instref{lei}
\and
C.~A.~L.~Bailer-Jones\instref{mpia}
\and
A.~G.~A.~Brown \orcit{0000-0002-7419-9679}\instref{leiden}
\and
M.~Castellani \orcit{0000-0002-7650-7428}\instref{oaroma}
\and
S.~Cowell\instref{ioa}
\and
F.~De~Luise~\orcit{0000-0002-6570-8208}\instref{oate}
\and
C.~Diener\instref{ioa}
\and
G.~Gilmore~\orcit{0000-0003-4632-0213}\instref{ioa}
\and
G.~Giuffrida~\orcit{0000-0002-8979-4614}\instref{oaroma}
\and
G.~Holland\instref{ioa}
\and
F.~van~Leeuwen\instref{ioa}
\and 
A.~Lobel\instref{brussels}
\and
S.~Marinoni \orcit{0000-0001-7990-6849}\inst{\ref{inst:oaroma},\ref{inst:asi}}
\and
C.~Pagani\instref{lei}
\and
L.~Palaversa\inst{\ref{inst:zag},\ref{inst:ioa}}
\and
A.~M.~Piersimoni \orcit{0000-0002-8019-3708}\instref{oate}
\and
L.~Pulone \orcit{0000-0002-5285-998X}\instref{oaroma}
\and
M.~Rainer \orcit{0000-0002-8786-2572}\inst{\ref{inst:brera}}
\and
V.~Ripepi \orcit{0000-0003-1801-426X}\instref{inaf_naples}
\and
G.~T.~Rixon\inst{\ref{inst:ioa}} 
\and
N.~Rowell\instref{ifa}
\and
N.~Sanna \orcit{0000-0001-9275-9492}\instref{oafi}
\and
N.~A.~Walton \orcit{0000-0003-3983-8778}\instref{ioa}
\and
A.~Yoldas\instref{ioa}
}


\institute{
Institute of Astronomy, University of Cambridge, Madingley Road, Cambridge CB3 0HA, UK\label{inst:ioa}
\and
Institut de Ci\`encies del Cosmos (ICC), Universitat de Barcelona (IEEC-UB), c/ Mart\'{\i} i Franqu\`es, 1, 08028 Barcelona, Spain
\label{inst:ub}
\and
Departament de F\'{\i}sica Qu\`antica i Astrof\'{\i}sica (FQA), Universitat de Barcelona (UB), Mart\'{\i} i Franqu\`es 1, E-08028 Barcelona, Spain
\label{inst:ubextra}
\and
Institut d'Estudis Espacials de Catalunya (IEEC), Edifici RDIT, Campus UPC, 08860 Castelldefels (Barcelona), Spain
\label{inst:ubieec}
\and
INAF -- Osservatorio di Astrofisica e Scienza dello Spazio di Bologna, Via Gobetti 93/3, 40129 Bologna, Italy
\label{inst:oabo}
\and
Max Planck Institute for Astronomy, K\"{o}nigstuhl 17, 69117 Heidelberg, Germany\label{inst:mpia}
\and
Deutsches Zentrum f\"ur Astrophysik, Postplatz 1, 02826 G\"orlitz, Germany\label{inst:dza}
\and
Institute for Astronomy, School of Physics and Astronomy, University of Edinburgh, Royal Observatory, Blackford Hill, Edinburgh, EH9~3HJ, UK
\label{inst:ifa}
\and
INAF -- Osservatorio Astrofisico di Arcetri, Largo E. Fermi, 5, 50125 Firenze, Italy\label{inst:oafi}
\and
INAF -- Osservatorio Astronomico di Roma, via Frascati 33, 00078 Monte Porzio Catone (Roma), Italy\label{inst:oaroma}
\and
Space Science Data Center - ASI, Via del Politecnico SNC, 00133 Roma, Italy\label{inst:asi}
\and
School of Physics \& Astronomy, University of Leicester, Leicester LE9 1UP, UK\label{inst:lei}
\and
Leiden Observatory, Leiden University, Einsteinweg 55, 2333 CC Leiden, The Netherlands\label{inst:leiden}
\and
Institut d’Astrophysique et de G\'eophysique, Universit\'e de Li\`ege, 19c, All\'ee du 6 Ao\^ut, B-4000 Li\`ege, Belgium\label{inst:liege}
\and
INAF - Osservatorio Astronomico d'Abruzzo, Via Mentore Maggini, 64100 Teramo, Italy\label{inst:oate}
\and
Royal Observatory of Belgium, Ringlaan 3, 1180 Brussels, Belgium\label{inst:brussels}
\and
IAC - Instituto de Astrofisica de Canarias, Via L\'{a}ctea s/n, 38200 La Laguna S.C., Tenerife, Spain\label{inst:iac}
\and
Ruđer Bo\v{s}kovi\'c Institute, Bijeni\v{c}ka cesta 54, Zagreb, Croatia\label{inst:zag}
\and 
INAF - Osservatorio Astronomico di Brera, Via E. Bianchi, 46, 23807 Merate (LC), Italy\label{inst:brera}
\and
Dpto. de Inteligencia Artificial, UNED, c/ Juan del Rosal 16, 28040 Madrid, Spain\label{inst:uned}
\and
INAF - Osservatorio Astronomico di Padova, Vicolo Osservatorio 5, 35122 Padova, Italy\label{inst:oapd}
\and
INAF - Osservatorio Astronomico di Capodimonte, Salita Moiariello 16, 80131, Naples, Italy\label{inst:inaf_naples}
}

\date{Received Month Day, Year; accepted Month Day, Year}

\abstract
{
The low-resolution spectra from the \gaia\ Blue (BP) and Red (RP) Photometers have proved a valuable resource in previous data releases. They support a wide range of applications, including integrated photometry, variability analysis, the inference of astrophysical parameters, and the determination of reflectance spectra for Solar System objects. \gaia\ Data Release~4 provides these spectra, both averaged for each source and as individual observed spectra, for a much larger sample of sources.
}
{
We describe the self-calibration procedure that combines the epoch spectra from individual transits into a single mean BP/RP spectrum per source. We summarise the changes relative to the previous release and show how epoch BP/RP spectra support scientific analysis.
}
{
We pre-process 121~billion individual epoch spectra, correcting for the background, the CCD geometry, CCD efficiency, the line-spread function, and the dispersion, including their variation across the focal plane and in time. These partially-calibrated spectra, placed on a common pseudo-wavelength scale for a time-dependent instrument but not on the mean instrument and not in physical wavelength or flux units, are then combined for each source by expansion in continuous basis functions.
}
{
We provide 1.8~billion mean \xp spectra and, for the first time, 121~billion partially-calibrated epoch \xp spectra spanning the first 5.5 years of the Gaia mission. We distribute the mean spectra as coefficient vectors of 51 elements for BP and 55 for RP, with covariance matrices that describe the uncertainties and their correlations. We show one example of how partially-calibrated epoch \xp spectra can be used with \gaiaxpy to infer a classical Cepheid's atmospheric parameters and radius and to trace their variation over time. A possible approach to calibrating epoch spectra for a transient object is also detailed.
}
{
\gaia\ Data Release~4 BP/RP spectra serve both time-averaged and time-resolved studies. Mean spectra give a compact representation for large samples, whereas partially-calibrated epoch spectra trace variability and other time-dependent processes.
}

\maketitle
\nolinenumbers

\section{Introduction}

The European Space Agency's (ESA) \gaia mission~\citep{Prusti2016} represents the pinnacle of modern space-based astrometry, designed to construct a rigorous multi-dimensional map of the Milky Way. The Data Processing and Analysis Consortium (DPAC) remains the sole entity responsible for the complex transformation of raw satellite telemetry into the mission scientific products.

The \gaia catalogue has been colloquially described as a supermarket of astronomical data, mostly due to its volume and variety. The original mission's primary objective was the delivery of high-precision astrometry and photometry for approximately 1 billion celestial sources and high-resolution spectral data for a smaller dataset. However, at each release, the range of data products on offer has been enhanced with higher accuracy and precision for existing products and with a wider variety of new products.

A core principle of the \gaia architecture is its \textit{self-calibrating} philosophy. For the vast majority of its data products, the mission removes instrumental imprints and temporal inhomogeneities using internal measurements and repeated observations of internal calibrators. Within the photometric and low-resolution spectra processing chain, there are two remarkable exceptions to this approach: the physical flux scale and the physical wavelength scale. Because these scales cannot be inferred from \gaia data alone, external data for a small list of spectrophotometric standard stars~\citep[SPSS, ][]{2012MNRAS.426.1767P, Pancino2021} and sources with known emission lines are utilised to anchor the mission's products to absolute physical units~\citep[see][]{DR4-DPACP-287}. In this paper, we focus on the internal calibration.

\gaia's spectrophotometric capabilities are delivered via two low-resolution instruments: the Blue Photometer (BP) and the Red Photometer (RP), jointly referred to as XP. These utilise slit-less fused-silica prisms to disperse light onto the focal plane's CCD detectors.
The BP instrument operates across 330--680\,nm, while the RP instrument covers 640--1050\,nm.
The resolution ($\lambda/\Delta\lambda$) is intrinsically variable; it ranges from 30 to 100 for BP and 70 to 100 for RP, depending on the wavelength and the specific position on the detector.
To optimise telemetry, observations are limited to specific \textit{windows} surrounding detected objects that are transmitted to the ground together with the information required to reconstruct their location in time and space. Bright sources ($G\lesssim11.5$) are transmitted as 2D windows, preserving the full spatial information, while fainter sources are binned into 1D spectra normally consisting of 60 samples. These different configurations are called \textit{window classes}.
For a detailed description of the satellite in general and of the \xp instrument and input data, we refer the reader to Sect.~2 of \citet{2023A&A...674A...2D}.

\xp spectral data were released for the first time in \gdr{3}~\citep{2023A&A...674A...1G}: mean source spectra, obtained from the combination of a number of single observations or epoch spectra, were provided for sources generally brighter than $17.65$ in $G$ with more than 15 epoch spectra, totalling 220 million sources. Faint-end exceptions were implemented for scientifically prioritised categories, including white dwarf candidates, galaxies, QSOs, and ultra-cool dwarfs.
The \gdr{3} \xp spectra had a significant impact, ranging from the re-calibration of ground-based photometry~\citep{2024A&A...692A.115M}, catalogues of stellar metallicities~\citep[e.g.][]{2023ApJS..267....8A}, stellar chemical enrichment~\citep[e.g.][]{2024ApJS..272....2L,2025ApJ...979....5L} and even evidence for individual chemical elements~\citep[e.g.][]{2025ApJ...980...90H} and their emission and absorption lines~\citep[e.g.][]{2023A&A...671A..52W,2026A&A...711A.215C,2026arXiv260621420M}. These value-added catalogues derived from BP/RP spectra themselves enabled important astrophysical insights such as the poor old heart of the Milky Way~\citep{2022ApJ...941...45R} or the three chemo-dynamical evolutionary phases of the Milky Way~\citep{2024ApJ...972..112C}. They also supported the search for neutron-star candidates in binary systems~\citep{2024OJAp....7E..58E} and wide post-common envelope binaries that were not predicted by binary population synthesis models~\citep{2024PASP..136h4202Y}.

\gdr{4}~\citep{DR4-DPACP-297}
will offer for the first time full access to a much larger number of 1.8~billion mean \xp spectra (the availability of a mean spectrum being driven mostly by the level of contamination from crowding and the number of usable epoch spectra) and time-series of individual \xp epoch spectra for most sources, both based on 66 months of data.
Mean \xp spectra are used to infer astrophysical parameters~\citep{DR4-DPACP-237,DR4-DPACP-245}. The analysis of mean \xp spectra is pushed towards the extreme faint end in the Large and Small Magellanic Cloud as well as M31 and M33 in \citet{DR4-DPACP-203}.
Epoch spectra are particularly vital for studying intrinsically variable stars~\citep[see the DR4 performance-verification study of classical pulsating stars by][]{DR4-DPACP-277} or Solar System objects like asteroids~\citep{DR4-DPACP-271,DR4-DPACP-272} that change their orientation or distance relative to the satellite. In these cases, a mean spectrum is often ill-defined, as averaging smears out the exact variability of scientific interest.

As for \gdr{3}, a continuous representation of mean \xp spectra is adopted. Rather than using sampled grids, mean \xp spectra are described by coefficients applied to a set of basis functions.
This is not a choice but a necessity: Given the low spectral resolution that is comparable with the width of the line-spread-function, we cannot simply stack epoch \xp spectra. That would lead to a dramatic loss of information. So while \gaia's RVS spectra have sufficiently high spectral resolution~\citep{2018A&A...616A...5C} to come in the usual format of flux vs.\ wavelength, mean \xp spectra have to be treated differently.
Sampling \xp spectra into a format of flux vs.\ wavelength requires additional assumptions. This can only be done by an external calibration~\citep{DR4-DPACP-287}. While \gdr{3} contained some sampled \xp spectra, this is no longer the case in \gdr{4} due to the significantly increased data volume. Instead, sampled \xp spectra for \gdr{4} can only be obtained via \gaiaxpy~\citep{RuzMieres2026}.

In the case of epoch \xp spectra, the data are provided on the observed sampling grid which is different for each spectrum due to differences in the dispersion function across the focal plane and in the centring of the detected source within the observed window. The location of each sample is converted to a common internal reference system called \textit{pseudo-wavelength} (PWL), the same scale used for internally-calibrated mean spectra. 

Since \gdr{3}, DPAC has provided the Python package \gaiaxpy~\citep{RuzMieres2026} as the official, validated implementation tool for the community to convert the mean spectra continuous representation into sampled spectra in the internal or absolute flux and wavelength system.
With \gdr{4}, a new release of \gaiaxpy is made public, updated to handle both \gdr{3} and \gdr{4} data and offering some new functionalities: simulating mean \xp spectra starting from an absolute SED and fitting user-defined source spectra models to epoch \xp spectra, as well as access to the internal calibration solutions to allow for more complex use cases. Example usage is provided in Appendix~\ref{appendix:using-XP-covariance-matrices}, Appendix~\ref{appendix:epoch-spectra-GaiaXPy} and Appendix~\ref{appendix:epoch-calibration-GaiaXPy}.

This paper is organised as follows. Section~\ref{sect:internal-calibration} describes the internal calibration of the BP/RP spectra, including the pre-processing, the instrument model, the definition of the mean spectra, and the treatment of systematic differences between the two fields of view. Section~\ref{sect:epoch-spectra} introduces the epoch BP/RP spectra and explains how to use them. Section~\ref{sec:validation} presents the validation and the a posteriori calibrations. Section~\ref{sec:summary} summarises the results and the main caveats for users.

\section{BP/RP Internal Calibration}
\label{sect:internal-calibration}

The \gaia satellite observes a given source multiple times, typically 60--70 times in the period of operations contributing to \gdr{4}. Each single observation is called a \textit{transit} or an \textit{epoch} and it is assigned a unique \texttt{transit\_id}. The epoch spectra are first pre-processed to convert ADU into electrons per second, to remove bias non-uniformities, to mitigate CCD defects, to remove the stray-light and astrophysical background and to calibrate them to a common pseudo-wavelength scale by applying the AL geometric calibration and nominal dispersion functions. An assessment of the crowding status is also performed for each transit, in order to flag observations that are significantly affected by contamination or blending from nearby sources, including sources that happen to fall nearby on the focal plane because of the superposition of the images from the two telescopes. More details about the pre-processing are available in \citet{Riello2018, Riello2021, 2023A&A...674A...2D}, and the crowding assessment is described in \citet{DR4-DPACP-288}. Its outcome is released in the transit-level \texttt{xp\_epoch\_crowding} table (Appendix~\ref{app:archive-tables}), which lists the contaminating and blending sources that were treated and those that were left untreated, together with a rough estimate of the additional flux due to crowding within the window. Users should consult this table when selecting transits for their analysis, in particular for sources in crowded regions and when the crowding conditions differ between the transits of a source. 

The pre-processing provides us with partially-calibrated flux measurements $f_i$ at pseudo-wavelengths $u_i$ corresponding to the location of individual samples in each given transit. At this stage, all observations of each source are pooled together to detect possible outliers both at epoch and sample level. This is explained in more detail in Sect.~\ref{sec:outliers}. The generated masks are applied in the calibration process to minimise the impact of outliers.

What renders the BP/RP instrument complex is that its calibration effectively depends on the individual observation conditions (field of view or FoV, CCD row of observation, 1D or 2D window extraction, potential gate activation) as well as on the instrument status and performance at the time of observation. Consequently, every epoch spectrum is observed under unique instrumental conditions. The evolution of the instrument during the satellite operation time needs to be carefully characterised and its effect removed from the individual epoch measurements. 

The essential step of the \xp calibration is to define a \textit{mean instrument} which links the individual epoch spectra $f(u)$ with an intrinsic source spectrum $h(u)$. While $f$ is the pre-processed flux, $h$ resides in the internal reference system or mean instrument.\footnote{This mean instrument does not correspond to any part of the real \xp instrument. Just like we can obtain a mean value from a given sample, without any value from that sample actually being equal to the mean value.} As we show in Appendix~\ref{appendix:epoch-and-mean-instrument-have-same-pseudowavelengths}, the pseudo-wavelength scale $u$ is identical for the mean instrument and all epoch spectra.

As \citet{2021A&A...652A..86C} and \citet{2023A&A...674A...2D} describe in detail, the mean instrument is well approximated by a linear response which transforms the source spectrum $h(u)$ to individual epoch flux measurements $f(u_i)$. This transformation is given by a matrix $a_{ij}$, such that: 
\begin{equation}
    f_i = f(u_i) = \sum_j a_{ij} \underbrace{h_{j}}_{=h(u_j)}\label{eq:intcal}.
\end{equation}
In practice, only $M$ neighbouring pixels around $i$ contribute to $f_i$, i.e.\ the elements $a_{ij}$ are non-zero only for $i-M\leq j\leq i+M$.\footnote{In \citet{2021A&A...652A..86C} and \citet{2023A&A...674A...2D}, we used the notation $f_i = \sum_{j=-M}^M a_{ij} h_{i+j}$ for emphasising that only neighbouring $j$ contribute to $i$. We introduce now this slightly different notation for consistency with the implementation available in \gaiaxpy.}
This equation describes how a range of pseudo-wavelengths in the mean spectrum contributes to each observed sample due to differences in instrument response, line-spread function (LSF) and dispersion across the epoch instrumental conditions with respect to the mean instrument. We emphasise that $a_{ij}$ is a matrix varying with the transit configuration. In practice, the transit sets the instrument configuration namely by the FoV, CCD row of observation, 1D or 2D window class, potential gate activation. Furthermore, the \xp instrument evolves with time, which means the $a_{ij}$ are themselves time-dependent -- even when the considered astrophysical source is \textit{not} variable. 

The source spectrum $h$ in Eq.~\ref{eq:intcal} can represent a variable source $h(u, t)$, with an explicit time-dependence, or it can be constant, $h(u)$. For sources that do not physically change with time and are not affected by crowding (due to the different scan directions and the overlapping FoVs, crowding can affect subsequent transits of the same source in very different ways), observed differences in their epoch spectra must be purely instrumental. There are hundreds of millions of constant sources in the \gaia catalogue, observed more than 60 to 70 times, that can therefore serve as calibrators. The following subsections detail how we use Eq.~\ref{eq:intcal} with these constant sources to simultaneously estimate all the possible $a_{ij}$ matrices and the reference mean spectra of all calibrators $h(u)$ during the internal calibration procedure. Once the system has converged and calibrations are available, we can derive the mean spectra $h(u)$ for all sources by applying these to the available epoch spectra.

For variable sources (e.g.\ Cepheids, RR Lyrae), $h(u)$ is effectively a time-averaged  spectrum and may not be physical. However, a physical model $h(u, t)$ for these sources can be transformed to fit individual epoch spectra $f_{i}(u_i, t)$ using the appropriate $a_{ij}$. Sect.~\ref{sect:epoch-spectra} demonstrates this principle and establishes the procedure for known Cepheid stars. We explain in Sect.~\ref{sect:why-epoch-spectra-are-not-calibrated} why the reverse operation that converts the pre-processed fluxes of individual epoch spectra $f_i(u_i)$ into the mean instrument system is not possible.

Finally, the pseudo-wavelengths ($u$) and  internally calibrated fluxes ($h$) of the mean instrument must be linked to physical wavelengths and physical fluxes \citep[e.g.][]{DR4-DPACP-192} via an additional step of external calibration detailed in \citet{DR4-DPACP-287}. 

\subsection{Internal calibrators}

The internal calibration requires the definition of a reliable dataset that covers adequately all the different instrumental configurations and their variation in time.

For this purpose a source-based selection of internal calibrators is done following the procedure outlined in this section. Outliers at epoch and sample-level are detected by analysing all epochs for a given source together as detailed in Sect. \ref{sec:outliers} and the resulting masks are applied in the calibration. Further filtering of occasional outlier samples is integrated in the iterative least-squares solution algorithm that rejects observations lying beyond $5\sigma$ up to a maximum rejection fraction of 10 per cent.

The selection of internal calibrators for the BP/RP instrument model (internal flux calibration) is composed of two stages producing two complementary datasets that are then added together. In addition to sources selected in these two stages, the final list also included the sources in the Spectro-Photometric Standard Stars (SPSS) and in the Passband Validation Library \citep[PVL, see][for a description of these catalogues]{DR4-DPACP-287}.

The first stage involves selecting sources that have been observed in 2D configurations and are therefore expected to contribute to the mixing between calibration units characterised by different gate and window class. In particular, sources are selected if they have 2D observations in more than one gate configuration, or sources that are
observed in a single 2D gate configuration and have at least 10 valid\footnote{Valid observations are those that are not affected by truncation, multiple gate configuration, CCD defects, Attitude and Orbit Control System updates, gate release, charge injections.} observations, or finally sources that are observed with both 1D and 2D nominal configurations, have at least 10 valid observations with the ratio of the number of 1D observations to the number of 2D observations being within the range $[0.2, 5.0]$. These conditions are assessed separately for BP and RP, and a source is selected if it fulfils the criteria in either.

The second stage aims to increase the pool of calibrators to ensure that instrument variations across the focal plane and in time can be well constrained. For this purpose sources matching the following criteria are selected. Photometry must be available from \gdr{3} in all three bands, \gband, \gbp and \grp, and must have been produced using a minimum of 90, 10 and 10 observations respectively. The \bprp colour must be in the range $[-0.6, 5.0]$. The harmonic amplitude of the goodness of fit from the image parameter determination (the process that generates the flux measurement from the Star Mapper, SM, and Astrometric Field, AF, observations) must be smaller than 0.1. A few criteria are then applied to select the most isolated objects by requiring \texttt{ruwe} to be smaller than 1.5, the fraction of observations where the main peak is matched to the source rather than a secondary peak to be larger than 0.9, the fraction of blended observations (i.e. observations where the source overlaps with a different source) in SM, AF and BP/RP to be lower than 0.1. Note that sources that were selected in the first stage are not considered in the second stage. 

The interval of time that contributes to \gdr{4} is then subdivided into time ranges of 48 OBMT-Rev\footnote{On Board Mission Timeline (OBMT) is the continuous time scale generated by \gaia's onboard clock to log spacecraft events and observations. In this paper, we will refer to OBMT-Rev as OBMT measured in revolutions of the spacecraft around its spin axis since launch. One OBMT revolution corresponds to 6 hours.} and, for each time range, a colour-magnitude diagram (CMD) is formed with the relevant calibrator candidates with a binning of 0.1 mag in magnitude and colour. The distribution of the number of sources per bin is then computed for each time range and the number of sources $N$ to be selected in each cell is defined as its 50th percentile. Within each cell the sources are sorted by increasing \texttt{ruwe} and the $N$ sources with the smallest value are selected. If some of the sources in the cell had already been selected in a previous time range, then $N$ is reduced accordingly to guarantee that the number of selected sources does not exceed $N$.

\begin{figure}
    \centering
    \includegraphics[width=0.9\linewidth]{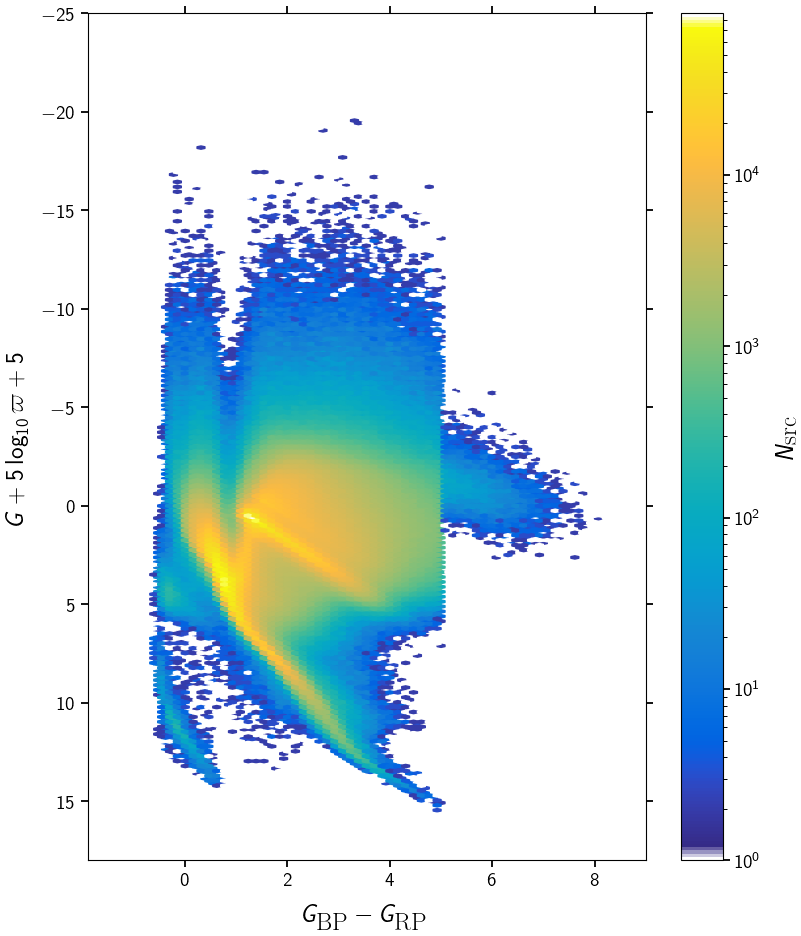}
    \caption{Colour-absolute magnitude diagram of the internal calibrators.}
    \label{fig:ic_hr}
\end{figure}

\begin{figure}
    \centering
    \includegraphics[width=0.9\linewidth]{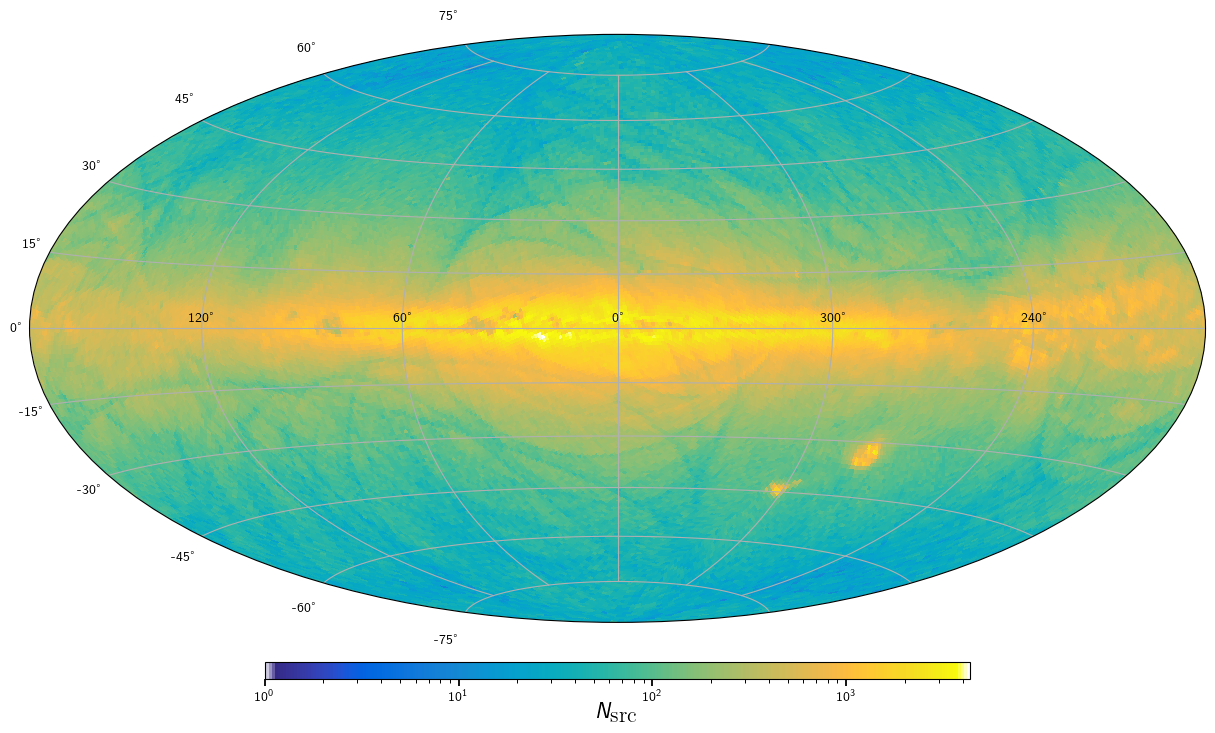}
    \caption{Sky distribution of the internal calibrators.}
    \label{fig:ic_sky}
\end{figure}

Figure~\ref{fig:ic_hr} shows the colour-absolute magnitude diagram of the resulting calibrator selection, while Fig.~\ref{fig:ic_sky} shows their sky distribution. The total number of calibrators selected with this procedure is about 14.3 million sources.

\subsection{The iterative mathematical framework}

The internal calibration of the BP/RP spectra \citep[see also][]{2021A&A...652A..86C,2023A&A...674A...2D} is fundamentally defined as a purely differential process. The primary objective of this stage is the systematic removal of instrumental imprints to ensure a self-consistent and homogeneous data set across the whole focal plane, all instrument configurations and throughout the period of time covered by the data release. This process reduces repeated measurements of internal calibrators to a stable, common reference system, which is a fundamental prerequisite for subsequent absolute calibration into physical units. 

Calibration is achieved through an iterative loop that alternates between the source update and instrument calibration. This framework acknowledges that the instrument's description and the source characteristics are inextricably linked; an improvement in one allows for a more rigorous refinement of the other.
The process begins with an initial estimation of source spectra which allows a first attempt at calibrating the instrument characteristics. At each iteration, improved instrument model parameters permit a more accurate estimation of the source mean spectra which, in turn, provides better constraints for the next iteration of instrument model parameter estimation. 

The core objective of the source update is to solve for a calibrated spectrum ($h$) using partially-calibrated flux measurements ($f_i$) that have already undergone bias, background, geometric and differential dispersion corrections but remain in the reference system of a specific instrument configuration.
The process is defined by Eq.~\ref{eq:intcal}. 
The instrument model matrix accounts for differential effects in the dispersion, response and LSF.

In the instrument calibration step instead, the unknown variables are the elements of the instrument model ($a_{ij}$) which are solved in a least squares (LSQ) solution with contributions from all calibrators that have been observed in a given instrument configuration and time. The combination of an instrument configuration (FoV, CCD, gate and window class) and observation time is labelled as a calibration unit.

While the calibration process iterated over the subset of calibrators only, approximately 121~billion \xp epoch spectra were processed in the last source update to generate the source spectra catalogue for \gdr{4}.
Due to the massive volume of data, the source update required high-performance distributed computing. While earlier cycles utilised the Hadoop Map/Reduce approach, the process for \gdr{4} was ported to Apache Spark. This transition also enabled in-memory iterations between source updates and instrument modelling, which significantly reduced computational costs and allowed for more refined convergence.

\subsection{Generation of mean spectra}
\label{section-where-we-define-B-splines}

For the production of mean spectra, both during the iterative calibration process and at the end of it to generate the source spectra catalogue, the source update step aggregates all valid epoch observations for a given source. 
We solve for the coefficients with a weighted LSQ fit, where each epoch sample is weighted by the inverse of its variance (see also Sect.~\ref{sec:non-linearities} for the consequences of this weighting). For numerical stability, the system is solved by QR decomposition using Householder reflections, rather than through the normal equations.

When different epoch spectra are contributing to the internal calibration process, the mean spectrum $h$ needs to be evaluated at a series of pseudo-wavelengths that is normally different for each transit. For this reason, a continuous representation of the mean spectra is very convenient.

To ensure a continuous and computationally efficient representation of the spectra throughout the calibration process, mean BP and RP data are modelled using a set of continuous basis functions. B-splines were used in \gdr{4}, instead of the Hermite functions adopted in \gdr{3} \citep{2023A&A...674A...2D}. Gauss-Hermite functions are globally supported and orthogonal, but their built-in wiggles and global support make the impact of basis-configuration changes (degree, knots) hard to control locally; B-splines, by contrast, have compact (local) support, so a change of knots or degree affects only a limited pseudo-wavelength range and gives more direct control over flexibility. The trade-off is that B-splines are not orthogonal, so the PCA-based basis optimisation (Appendix~\ref{appendix:definition-XP-bases}) is still required to concentrate information in low-order coefficients. Even with B-splines the issue of wiggliness has not been resolved (Sect.~\ref{sec:wiggles}). Appendix~\ref{appendix:definition-XP-bases} gives the knot sequences and further details.

This allows Eq.~\ref{eq:intcal} to be expanded:
\begin{equation}
    f_i = \sum_j a_{ij} \sum_{k=0}^K b_k B_{k, i+j}\label{eq:intcal:su}
\end{equation}
where $b_k$ are the coefficients that define the unique shape of the source's mean spectrum, and $B_{k,i+j}$ are the basis functions evaluated at specific PWL coordinates.

To ensure maximum efficiency in data storage and analysis, we apply the same basis optimisation to these coefficients as in \gdr{3} \citep[see also App. \ref{appendix:definition-XP-bases} and ][]{2023A&A...674A...2D}: Given the set of internal calibrators, we compute the sample covariance matrix of their ``raw'' coefficients. We then use principal components analysis (PCA) in order to diagonalise this sample covariance matrix. This corresponds to a rotation of the basis in order to concentrate the majority of the spectral information into the lower-order coefficients. We emphasise that the published \xp coefficients are in the optimised basis and still exhibit non-zero correlations for individual sources because the basis optimisation has diagonalised the \textit{sample} covariance matrix, not individual covariance matrices. The definition of the optimised bases is embedded in \gaiaxpy.

\subsection{Systematic differences between two FoVs}
\label{sect:systematic-FOV-differences}

The main objective of the internal calibration is to bring all epoch spectra observed under different conditions (gates and window classes), in different CCD rows or different FoVs onto the same self-consistent system. We tested the quality of the final internal \xp instrument model by separately computing two mean \xp spectra (coefficient vectors and covariance matrices), using only epoch spectra from the preceding FoV and the following FoV, respectively. For a successful internal calibration, those two mean spectra should be consistent with each other within their covariances.

\begin{figure}
    \centering
    \includegraphics[width=0.98\linewidth]{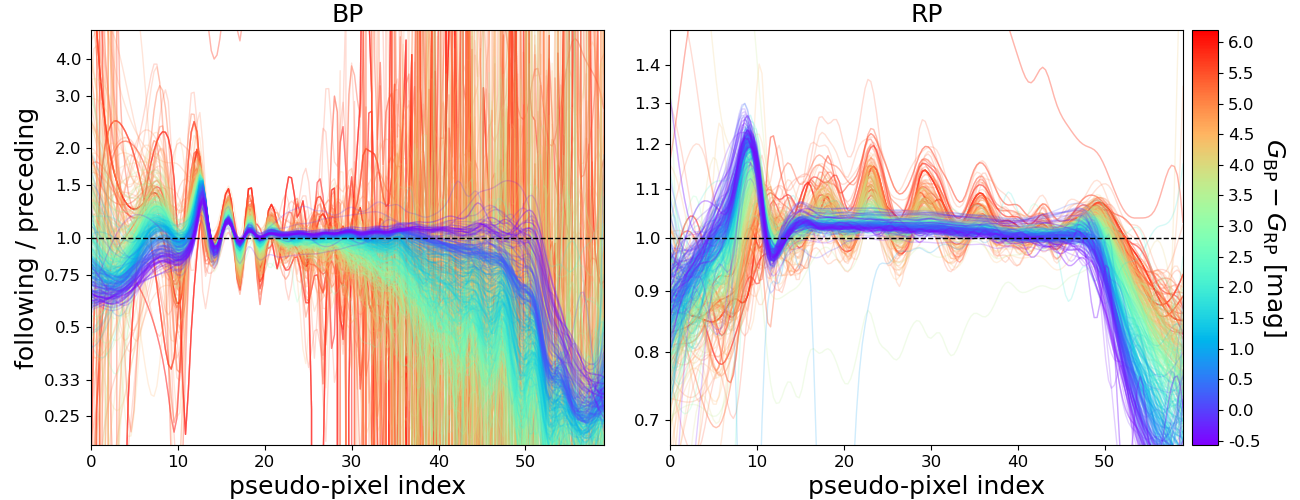}
    \caption{Flux ratios of mean \xp spectra of following divided by preceding FoV colour-coded by $G_{\rm BP}-G_{\rm RP}$ colour for an early test of the internal calibration model. BP is shown in the left panel, RP in the right panel. This early model showed large colour-dependent discrepancies between the two FoVs.}
    \label{fig:FOV-systematics-early-model}
    
    \includegraphics[width=0.98\linewidth]{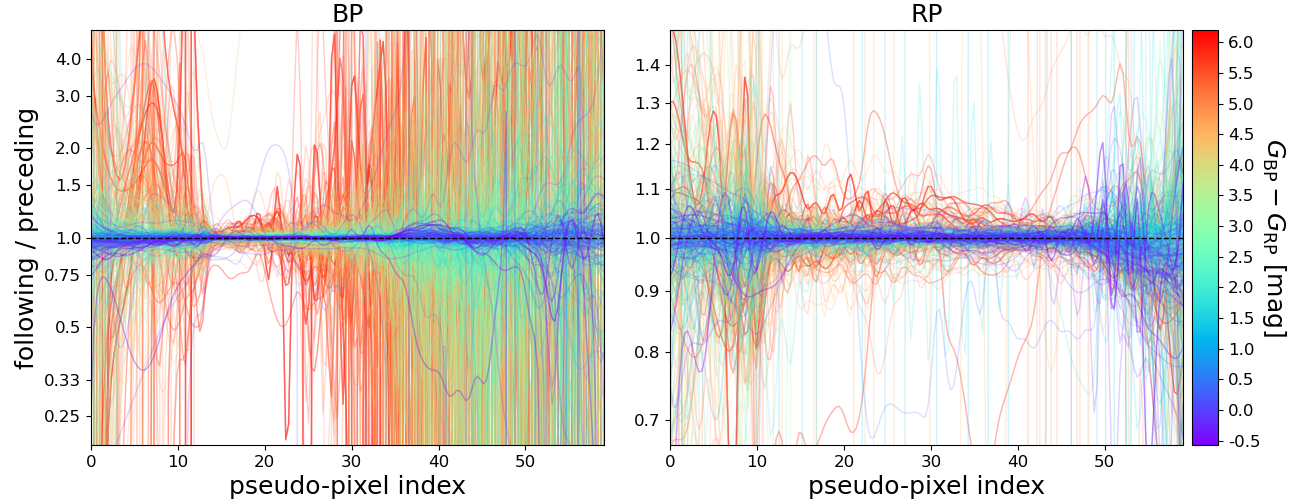}
    \caption{Same as Fig.~\ref{fig:FOV-systematics-early-model} but for the final internal calibration model. The systematic discrepancies between FoVs have been reduced significantly.}
    \label{fig:FOV-systematics-later-model}
\end{figure}

For an early version of the internal calibration model -- an early run of the internal calibration eventually leading to \gdr{4} -- that was very similar to \gdr{3}, Fig.~\ref{fig:FOV-systematics-early-model} illustrates that there were significant systematic discrepancies between the two FoVs. The pixel flux ratios could differ between the two FoVs by a factor of 3 and more. As is evident from Fig.~\ref{fig:FOV-systematics-early-model}, those systematic discrepancies were dependent on the colour of the source. Consequently, the systematic discrepancies depended on the astrophysical characteristics of the source at hand (e.g.\ red giants would have been affected differently than dwarf stars).

The colour-dependence of the systematic discrepancies in Fig.~\ref{fig:FOV-systematics-early-model} was an important clue to its likely origin: The two FoVs are known to have different LSF. In particular, the LSF wings are known to be different. Consequently, a more detailed model of the LSF wings was the most promising approach.
Within the internal calibration model given by Eq.~\ref{eq:intcal},
the LSF is captured by the summation over index $j$ of the $a_{ij}$ coefficients. For the early model shown in Fig.~\ref{fig:FOV-systematics-early-model} the range of $j$ covered only 0, $\pm 1$, $\pm 2$ in pseudo-pixels. The same configuration was also used for the \xp spectra in \gdr{3}. Consequently, the \xp spectra released in \gdr{3} must have suffered from systematic discrepancies comparable to those in Fig.~\ref{fig:FOV-systematics-early-model}.
We extended the range of $j$ to 0, $\pm 0.5$, $\pm 1$, $\pm 1.5$, $\pm 2$, $\pm 3$, $\pm 5$, $\pm 7$, $\pm 9$, $\pm 12$, thereby covering the LSF wings in much more detail than before. Indeed, this significantly reduced the systematic differences between the two FoVs, as is evident from Fig.~\ref{fig:FOV-systematics-later-model}.

Naturally, including more steps in $j$ entailed a larger number of $a_{ij}$ model parameters. In order to exclude the possibility that Fig.~\ref{fig:FOV-systematics-later-model} is better only because we have more fit parameters, we ran another test where we used the exact same number of fit parameters as in Fig.~\ref{fig:FOV-systematics-later-model}, but instead spaced more densely 0, $\pm 0.25$, $\pm 0.5$, $\pm 1$, $\pm 1.5$, $\pm 2$, $\pm 2.5$, $\pm 3$, $\pm 3.5$, $\pm 4$, i.e.\ \emph{not} covering the LSF wings. This model had the exact same number of fit parameters, yet it failed to produce equally good results as Fig.~\ref{fig:FOV-systematics-later-model} and showed flux discrepancies as large as in Fig.~\ref{fig:FOV-systematics-early-model}. This strongly suggested that the extended LSF wings are sufficiently different between both FoVs and thus had to be modelled carefully.

As a matter of fact, after completing \xp processing for \gdr{4}, further investigations by the authors of this paper in preparation for the processing leading to \gdr{5} have revealed the existence of both low and high frequency ripples in the LSF. The origin of these features is uncertain. The high-frequency ripples are only present in the preceding FoV. Taking these into account will be a major effort when calibrating the \xp spectra for \gdr{5}. 

\subsection{Outlier detection and masking}
\label{sec:outliers}

All available observations of a source are pooled together and compared with one another to detect outliers, both at the level of whole transits and at the level of individual samples. The resulting masks are applied in the calibration process and when generating the mean spectra catalogue (Sect.~\ref{section-where-we-define-B-splines}).

A transit is rejected as a whole if it is poorly centred in its window, if its spectral wings are consistently the brightest or faintest of all epochs (the signature of hot or dead columns or gross background errors), or if its integrated flux is far below that of the other epochs (below half the median, or more than $7\sigma$ below it). The last criterion also catches transits with an incorrectly recorded gate configuration. These statistics use all epochs, including those affected by contamination\footnote{We refer in this case to the contamination due to water ice building up on the optics in the first months \citep{Prusti2016}.} in the early stages of the mission. Excluding them would narrow the flux distribution and cause those epochs to be rejected.

Individual samples are tested against a reference spectrum built from the remaining epochs. This is done separately for each FoV, because the line-spread function differs between the two, most visibly in the wings. When enough epochs are available, only those after the third decontamination at about OBMT-Rev 4120 are used. The reference is a spline fitted to the samples of these epochs, after strong positive deviations from a running median have been removed. Each epoch is scaled to the spline by a single multiplicative factor, to allow for source variability. A sample is flagged if its residual from the spline is large compared with the residuals of neighbouring samples, measured by the most negative residual nearby. It must exceed that value by a factor of 1.85 both before and after scaling, or by a factor of 5 in any case. Only positive deviations are flagged, because negative ones are more likely caused by contamination. A transit with more than 20 flagged samples is rejected entirely.

\begin{figure}
    \centering
    \includegraphics[width=0.98\linewidth]{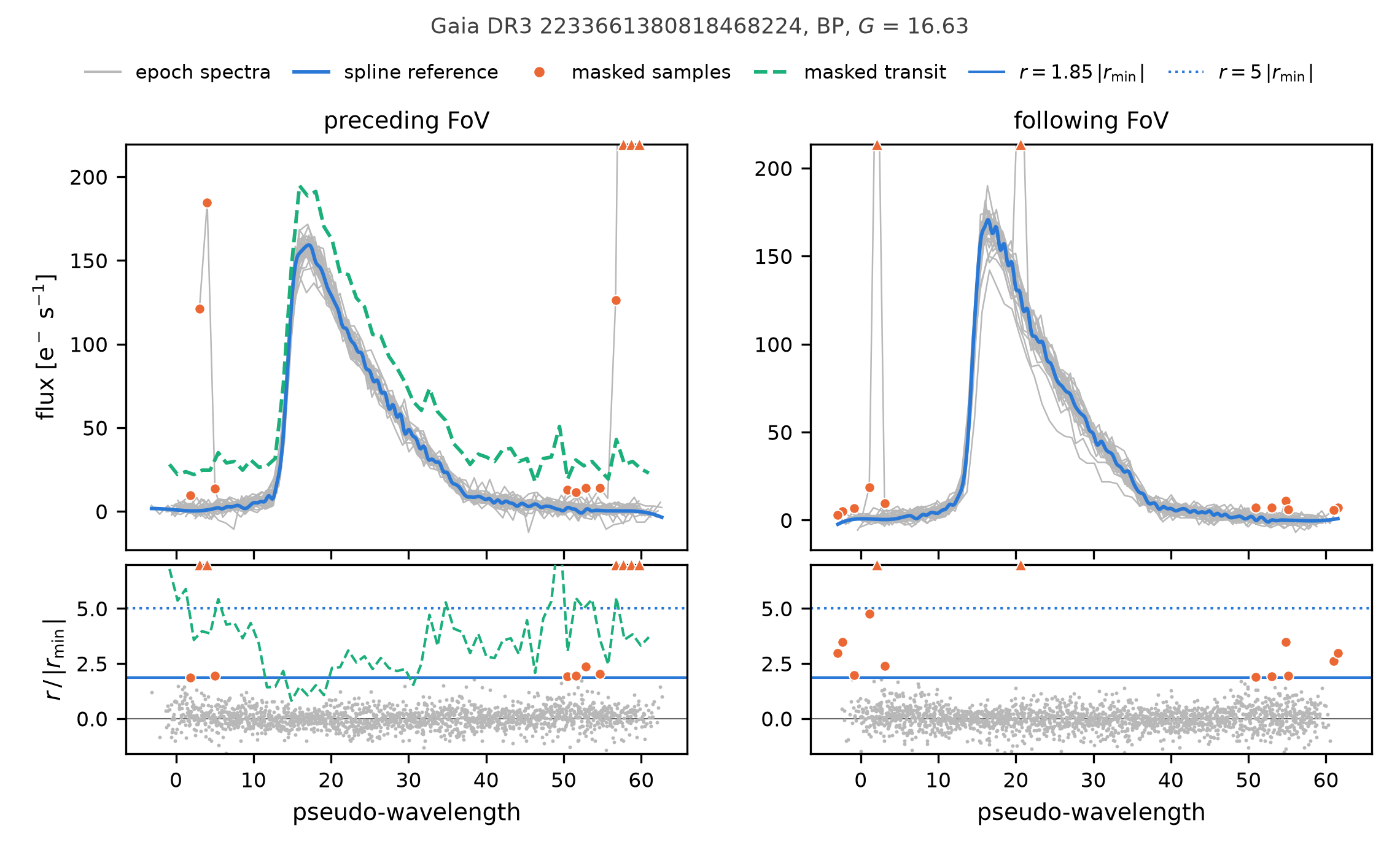}
    \caption{Outlier detection for the BP epoch spectra of \texttt{Gaia DR4 2233661380818468224} (\gband = 16.63, 64 transits). The two columns show the preceding and following FoVs, which are analysed separately. Top: epoch spectra (grey) with the spline reference (blue). Masked samples are marked in orange. Triangles on the upper edge mark masked samples beyond the plotted range. The dashed green spectrum is a transit that was masked entirely: its flux is offset high over the whole pseudo-wavelength range, and more than 20 of its samples exceed the threshold. Bottom: residuals $r$ from the reference spline, divided by $|r_{\rm min}|$, the size of the most negative residual among neighbouring samples. Samples above $5|r_{\rm min}|$ (dotted line) are masked. Samples between $1.85|r_{\rm min}|$ (solid line) and $5|r_{\rm min}|$ are masked only if they also exceed the corresponding threshold after the epoch has been scaled to the spline.}
    \label{fig:epoch-example-outliers-example}
\end{figure}

\begin{figure}
    \centering
    \includegraphics[width=0.8\linewidth]{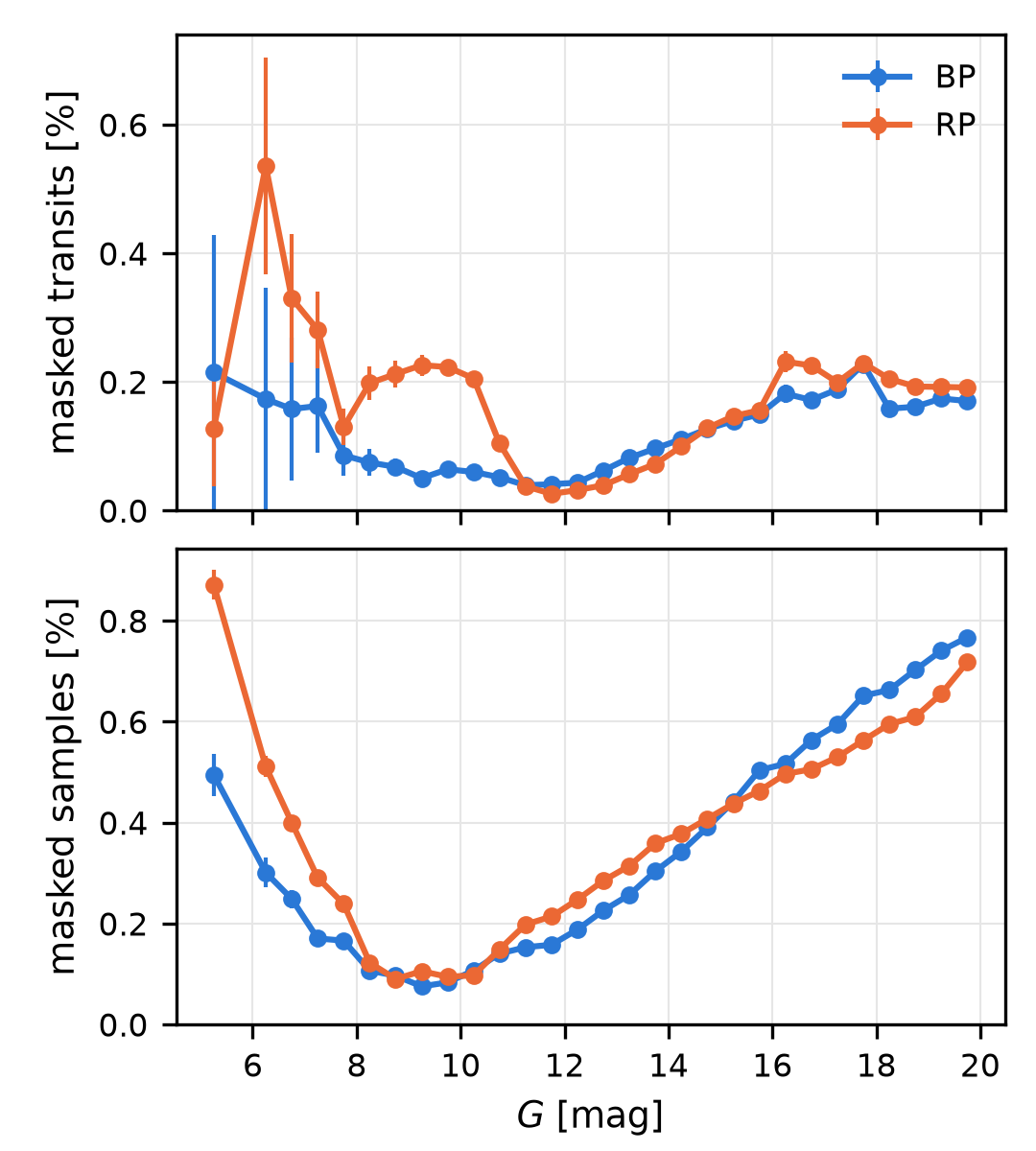}
    \caption{Fraction of masked spectra (top panel) and masked samples (bottom panel) against magnitude.}
    \label{fig:epoch-example-outliers-stats}
\end{figure}

As a result of this process, sample-level masks are attached to each epoch spectrum in \gdr{4}. These are arrays containing the indices of the masked samples. These can list all samples in the case of entire transits being considered outliers or a selection of individual samples. Masked samples are excluded from the calibration and from the mean spectra, but they remain in the released epoch data. Figure~\ref{fig:epoch-example-outliers-example} shows the procedure for one source.
Figure~\ref{fig:epoch-example-outliers-stats} shows the statistics of transit- and sample-level outliers against magnitude for a subset of sources covering the magnitude range $[6, 20]$ with colour in the range $[-0.6, 4.0]$ and more than 30 observed spectra in both \xp and \texttt{ruwe} $<1.1$. Naturally, sources affected by crowding will show larger fractions of outliers, and the outlier detection is expected to be less reliable when only few observations are available.

\section{Epoch spectra}
\label{sect:epoch-spectra}

\gdr{4} not only provides 1.8~billion mean \xp spectra but also 121~billion epoch \xp spectra, corresponding to the individual transits. These epoch spectra open up time domain investigations with \xp. However, there are \textit{substantial} differences between mean \xp spectra and epoch \xp spectra. The following sections provide a guide on how to correctly use epoch \xp spectra.

\subsection{Why epoch spectra are not calibrated}
\label{sect:why-epoch-spectra-are-not-calibrated}

It is crucial to be aware that epoch \xp spectra are only \emph{partially calibrated}. Only pre-processing has been applied to the epoch spectra \citep[see Sect.~\ref{sect:pseudo-wavelength-calibration} and ][]{DR4-DPACP-288}, placing them on a common pseudo-wavelength scale for a time-dependent instrument. In particular, neither the internal calibration to a mean instrument (Sect.~\ref{sect:internal-calibration}) nor the external calibration to physical wavelengths and fluxes \citep{DR4-DPACP-287} have been applied to epoch spectra.

Going back to Eq.~\ref{eq:intcal} to set the background stage, the $f_i$ are the measured fluxes of the observed epoch \xp spectra and $h_j$ denote a sampled spectrum in the mean internal instrument system that has been established by the internal calibration (Sect.~\ref{sect:internal-calibration}). The $a_{ij}$ represent the \xp instrument (or our estimate of what the \xp instrument might be) and the matrix product $\sum_j a_{ij}h_j$ in Eq.~\ref{eq:intcal} tells us how to transform the spectrum $\vec{h}$ living in the mean instrument into the specific instrument configuration (FoV, CCD row, gates, window class, time) in which the epoch spectrum $f$ was observed. A ``calibration'' of epoch spectra would mean that we need a mapping from observed $f$ back to $\vec{h}$ living in the mean internal instrument:
\begin{equation}\label{eq:inverse-aij-model-for-epoch-calibration}
\vec h = \left(a_{ij}\right)^{-1}\cdot\vec f
\end{equation}
In theory, this is a matrix inversion of the instrument model matrix $a_{ij}$. In practice, it is impossible to invert the $a_{ij}$ for two reasons:

The first show-stopper is that the estimated $a_{ij}$ coefficients are noisy. And even though the noise on the $a_{ij}$ estimates is Gaussian, inverting the $a_{ij}$ matrix is a highly non-linear transformation and would thus introduce large systematic errors. The resulting ``calibrated epoch spectra'' would be unusable because they would be dominated by systematics. This is exactly the same reason why it is not possible to invert a noisy parallax measurement in order to obtain a distance \citep[e.g.][]{2015PASP..127..994B}. Therefore, we expressly discourage users from attempting to calibrate epoch \xp spectra on their own.

The second reason is that the $a_{ij}$ matrix is ill-determined for many (not all) calibration units. In fact, there is no reason to expect that the $a_{ij}$ ought to be invertible: A spectrum may have characteristics that are not observable in one (or any) calibration unit. 
The finer and wider $a_{ij}$ grid (up to 12 pseudo-pixels for \gdr{4}) means that there are more unknowns in $\vec h$ than the ~60 measurements in $\vec f$, so the (pseudo-)inverse of $a_{ij}$ would be very unstable.

\subsection{Pseudo-flux of epoch spectra}

Given the way \gaia is observing the sky, the same source will (almost) never be observed under the same conditions. Every epoch \xp spectrum is observed in a different CCD row, in a different FoV, or at a different time (the \xp instrument is evolving with time). As a result, every epoch \xp spectrum has a different pseudo-flux scale. 
In particular, it is not possible to apply the physical flux scale from the external calibration \citep{DR4-DPACP-287} to a partially-calibrated epoch \xp spectrum. The reason is that the external flux calibration is based on an average mean \xp instrument and no single epoch \xp spectrum will ever have been observed under an instrument configuration corresponding to this mean \xp instrument.
Instead, every epoch \xp spectrum comes with its own individual and idiosyncratic flux scale. Therefore, when visualising epoch \xp spectra, we must keep in mind that the flux scales may not be comparable for different epoch spectra.

\subsection{How to use epoch spectra}
\label{sect:how-to-use-epoch-spectra}

Given that it is impossible to calibrate individual epoch spectra, i.e.\ we cannot ``invert'' the internal instrument model, the only option left is to go \textit{forward} through the instrument model. This brings us back to Eq.~\ref{eq:intcal}:
Using epoch \xp spectra inevitably requires us to define a model spectrum $\vec{h}$. In fact, we can think of $\vec{h}$ as being our forward model for the calibrated epoch spectrum. This model can be constant (then $\vec{h}$ represents the mean spectrum) or it can be time dependent when working with genuinely variable sources. Whatever the use case, there is no working with epoch \xp spectra without invoking a model spectrum of some kind.

Such a model spectrum allows us to circumvent the problem of having more unknowns than measurements for epoch spectra. It also enables us to go \emph{forward} through the noisy $a_{ij}$ coefficients as given by Eq.~\ref{eq:intcal} and thereby avoid systematic errors from having to invert noisy $a_{ij}$ coefficients. In order to simplify the usage of epoch \xp spectra, \gaiaxpy \citep{RuzMieres2026} contains several new functionalities: For a given epoch \xp spectrum it automatically identifies the applicable set of $a_{ij}$ coefficients, depending on the instrument configuration under which that epoch \xp spectrum has been observed. It then applies these $a_{ij}$ coefficients to the user's model spectrum and returns a model prediction of the epoch \xp spectrum according to Eq.~\ref{eq:intcal}.

The following Section offers an example based on the epoch \xp data for a variable source. More details are then provided in Appendix \ref{appendix:epoch-spectra-GaiaXPy}. A different application of this approach is shown in Appendix \ref{appendix:epoch-calibration-GaiaXPy} for a transient object.

\subsection{Demonstration with a Cepheid}
\label{sec:cepheid}

\begin{figure}
    \centering
    \includegraphics[width=0.9\linewidth]{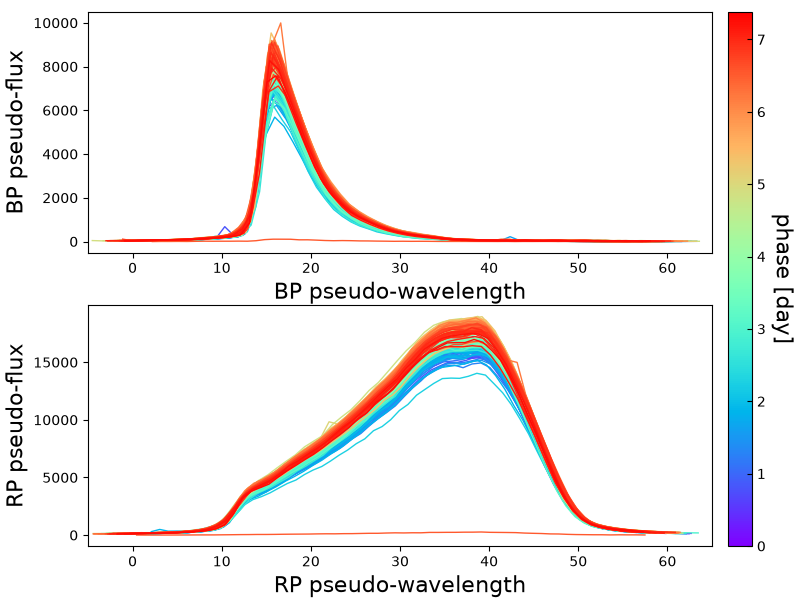}
    \caption{Epoch spectra of the Cepheid \gdr{4} 2020938380858128896 with period of 7.38~days for BP (top panel) and RP (bottom panel). Note the one epoch spectrum with significantly lower flux level than all other epoch spectra. Most likely, this is a mismatched transit and this epoch spectrum actually belongs to another nearby fainter source.
    }
    \label{fig:epoch-spectra-Cepheid}

    \includegraphics[width=0.9\linewidth]{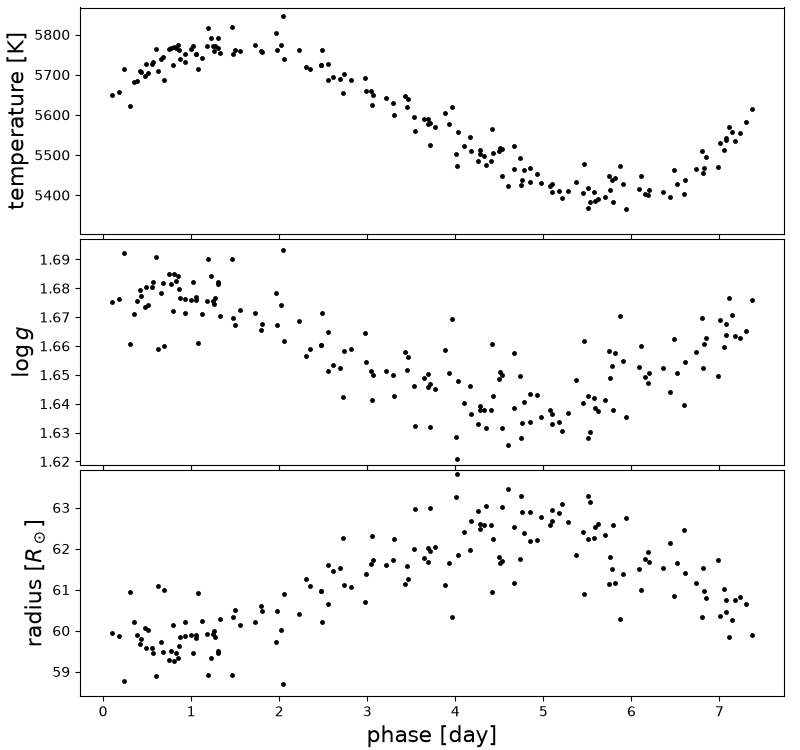}
    \caption{Time variation of temperature, surface gravity and radius. Results are folded by the oscillation period of the Cepheid with id \gdr{4} 2020938380858128896. We emphasise that our model has no concept of time or periodicity.
    }
    \label{fig:epoch-example-Cepheid-amplitude}
\end{figure}

We demonstrate the usage of epoch spectra with the Cepheid (\texttt{Gaia DR4 2020938380858128896}) which has an oscillation period of 7.38~days \citep{DR4-DPACP-275}. We choose this particular Cepheid because it has many transits (172) and with an apparent magnitude of $G\sim 11.94$~mag it is neither particularly bright nor particularly faint. The epoch spectra for this Cepheid are shown in Fig.~\ref{fig:epoch-spectra-Cepheid}. Appendix~\ref{appendix:epoch-spectra-GaiaXPy} provides technical details including the relevant functionalities from \gaiaxpy.

Since we need a model for working with epoch \xp spectra, we adopt the MARCS model grid \citep{Gustafsson2008,DR4-DPACP-192} where the model SEDs have been processed by the \xp instrument model \citep{DR4-DPACP-287}.\footnote{The model spectra were processed with the same instrument model that is provided within \gaiaxpy, though this was done with an internal Java version for the usage in \citet{DR4-DPACP-237}, not with \gaiaxpy.} These model spectra live in the internal mean instrument and come as model \xp coefficients. Using \gaiaxpy, we sample every model spectrum according to each epoch's individual $a_{ij}$ and then multiply by $a_{ij}$ in order to bring the model spectra into epoch space. We fit all epoch spectra simultaneously with the following parameterisation: We impose that all epoch spectra have the same extinction $A_0$, the same metallicity [M/H], the same distance and the same stellar mass, but each epoch spectrum gets its own individual temperature and surface gravity. For $N$ epoch spectra, we thus have $4+2N$ fit parameters, which yields 348 free parameters for the 172 epoch spectra of this Cepheid. We fit those parameters using the Adam gradient algorithm \citep{2014arXiv1412.6980K}.

The distance and mass parameters are introduced in order to exploit the amplitude of epoch \xp spectra following the same approach as \citet{GSPPhot}.
The distance parameter may be constrained by the parallax measurement, but for this particular Cepheid we noticed an inconsistency between the reported parallax implying a distance of 7.2~kpc \citep[5.3~kpc when using the tentative parallax bias correction from][]{DR4-DPACP-207} and the distance of 3.2~kpc implied by the period-luminosity relation from \citet{DR4-DPACP-277}. We adopt the latter (3.2$\pm 0.2$~kpc) as the constraint on the distance parameter; the best-fit value $d=3.24$~kpc is consistent with it. The quoted mass $M=6.18\,\Msun$ is a best-fit point estimate that is poorly constrained and degenerate with the surface gravities (see below); it should not be read as an independent measurement. The stellar mass enables us to use the epoch surface gravities to compute epoch radii. The distance and epoch radii then provide us with epoch \xp amplitudes $(R/d)^2$.

We emphasise that the parameterisation of our model does not know anything about time or periodicity, it only allows for the temperatures and gravities to differ freely between epochs.
As is evident from Fig.~\ref{fig:epoch-example-Cepheid-amplitude}, the model naturally uncovers temperatures, surface gravities and radii whose time variations are consistent with the known period of this Cepheid star. The best-fit parameters for this Cepheid are $M=6.18\,\Msun$, $d=3.24$ kpc, ${\rm [M/H]}=+0.28$ and $A_0=4.76$ mag.\footnote{This is a proof-of-concept: these are only point estimates and we do not run an MCMC for uncertainty estimation.} We note however, that the mass is poorly constrained and a change in mass is easily absorbed by a change in surface gravities which are only weakly constrained by the shape of epoch \xp spectra.

Finally, we emphasise that \gdr{4} does contain stellar parameters derived from epoch RVS spectra for 9\,776 Cepheids and RR~Lyrae \citep[table name \texttt{gaiadr4.ap\_rvs\_epoch}, for details see][]{DR4-DPACP-265}. Moreover, \gdr{4} contains stellar parameters derived from epoch RP spectra (ignoring BP spectra) of 8\,796 ultra-cool dwarfs \citep[table name \texttt{gaiadr4.ap\_xp\_epoch}, for details see][]{DR4-DPACP-237}. Yet, there are no such results in the \gdr{4} archive from epoch BP/RP spectra for Cepheids, RR Lyrae or anything other than ultra-cool dwarfs. Figure~\ref{fig:epoch-example-Cepheid-amplitude} is only a proof of concept for a single example.

\section{Validation and a posteriori calibrations}
\label{sec:validation}

\subsection{Pseudo-wavelength calibration}
\label{sect:pseudo-wavelength-calibration}

As mentioned in Sect.~\ref{sect:internal-calibration} and similarly to previous releases, in the initial stages of the processing the epoch spectra are calibrated for geometry differences between the various calibration units (defined by XP, FoV, row, gate and window class) and for differential dispersion effects. This process allows the conversion of the sample coordinate within each observed window into a common internal scale referred to as pseudo-wavelength.

\begin{figure}
    \centering
    \includegraphics[width=1.0\linewidth]{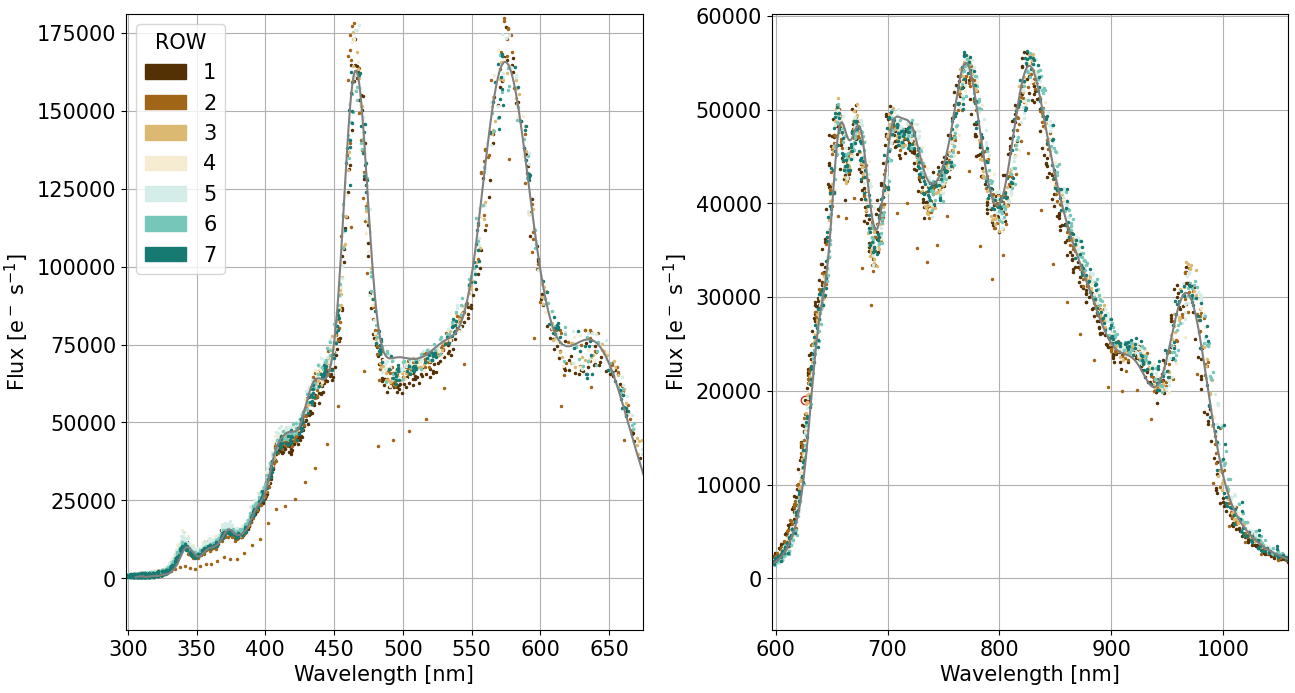}
    \caption{BP (left) and RP (right) epoch spectra for source \texttt{Gaia DR4 5850593970891000576} (\gband=9.5 and \bprp=0.23) colour-coded by CCD row. The black line shows the mean spectrum for this source. The small offset between epochs from different rows for the gated epoch spectra of this bright source is particularly visible in RP.}
    \label{fig:epoch:offset:example}
\end{figure}

The model adopted to calibrate the geometry differences in AL included various components \citep{2023A&A...674A...2D}.
One of these components modelled the time-dependent differential effects introduced by gating. This was calibrated jointly for all CCD rows and FoVs. During the validation in preparation for \gdr{4} however, small AL offsets between epoch spectra observed with different gate configurations were detected. An example of this is shown in Fig.~\ref{fig:epoch:offset:example} where epochs for a given source from different configurations are plotted using different colours. The offsets are particularly evident in this case due to the prominent emission lines featured by this object.

To resolve this, an ad hoc calibration of configuration-specific corrections was performed in the post-processing phase. The derived corrections have not been applied internally when calibrating the mean instrument or generating the mean spectra simply because they were not available yet.

\begin{figure}
    \centering
    \includegraphics[width=0.9\linewidth]{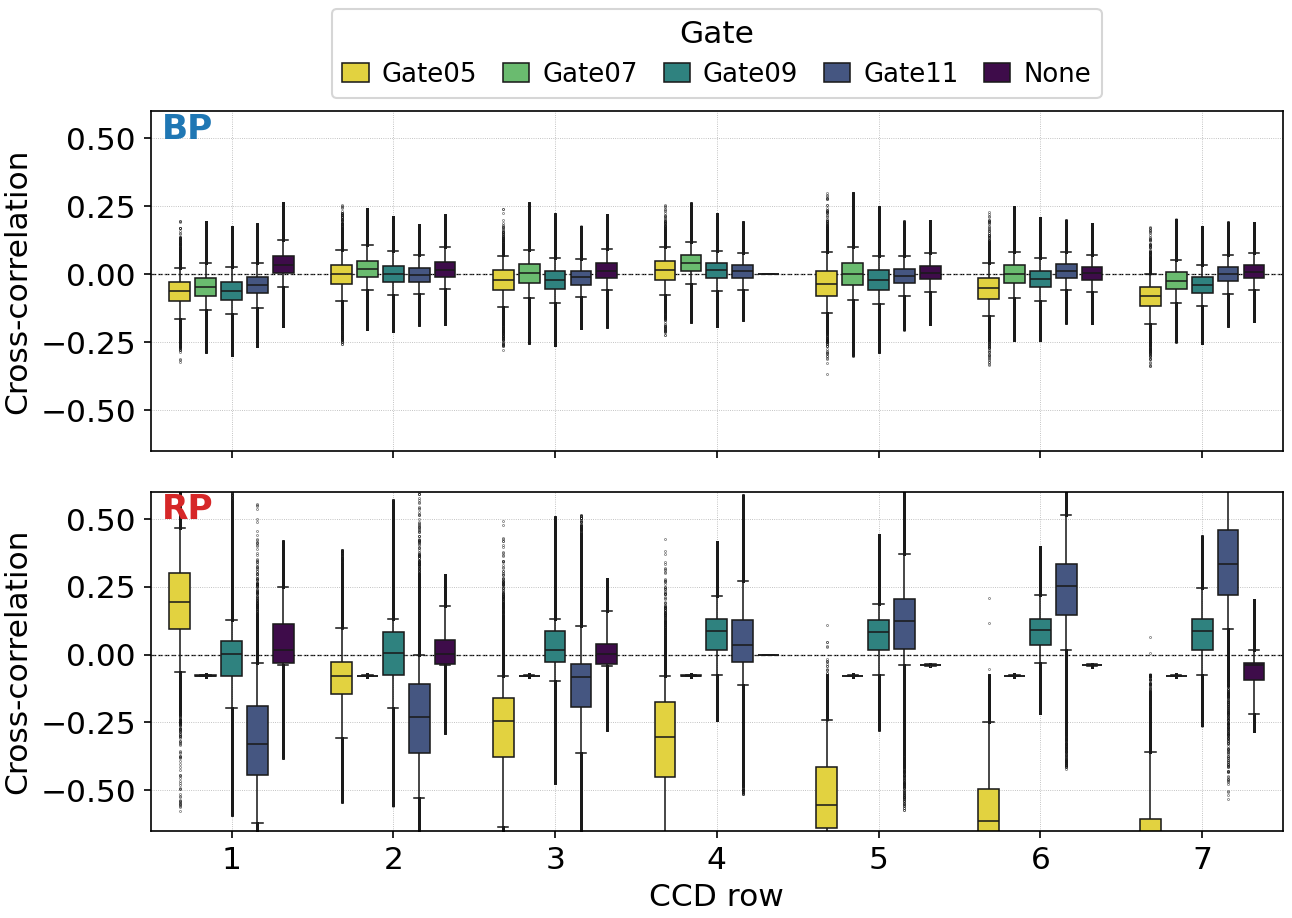}
    \caption{PWL corrections for the preceding FoV. The box plot shows the location of the median value and the interquartile range. Different colours are used for each gate configuration. The top panel shows results for BP, while the bottom panel shows RP results.}
    \label{fig:epoch:offset:corrections}
\end{figure}

This process used a sample of approximately 150\,000 well-behaved sources brighter than magnitude 11, of which 32\,000 were observed in at least two different gate configurations.
For each source, the configuration with the most epochs was selected as a local reference. Every other epoch was cross-correlated against this reference by resampling the spectra onto a common PWL grid. To improve precision, a parabola was fitted to the peak of the cross-correlation function to obtain sub-sample estimates rather than relying on discrete grid points.
The pairwise shifts were chained to the single global reference configuration (preceding FoV, CCD Row 4, no gate). This was achieved by building a graph where nodes represented instrument configurations and edges carried the median shifts. The path to the global reference was chosen to maximise the number of source contributions (the {\it strongest link}) rather than the shortest path.
The accumulated median offsets (p50) relative to the global reference were calculated for every (FoV, row, gate) combination. These corrections ($c$) are applied to the PWL array of the epoch spectra PWL positions $u$ as: 
\begin{equation}
 u' = u - c
\end{equation}
Figure~\ref{fig:epoch:offset:corrections} shows the corrections for the preceding FoV.
The issue is particularly pronounced in RP spectra observed with gate 5 and gate 11.
Corrections for both FoVs will be made available via Zenodo at the time of publication\footnote{The corrections come in a table with the following columns:\texttt{fov}, \texttt{xp}, \texttt{gate}, \texttt{row}, \texttt{p16}, \texttt{p50}, \texttt{p86}, \texttt{sigma} and \texttt{n}. Users wishing to apply the correction to an epoch spectrum will need to extract the appropriate entry based on the FoV, XP type, gate and CCD row. The correction is applied by subtracting the value given in the \texttt{p50} (50th percentile or median value) column to the PWL values available from the archive. \texttt{sigma} provides a reliable measure of the uncertainty of the median correction and \texttt{n} the number of measurements that were used to determine the correction. The same corrections will be embedded in \gaiaxpy in an upcoming release after \gdr{4}.}.

\subsection{Faint-end flux bias in mean spectra}
\label{sec:non-linearities}
 
Validation of the \gdr{4} mean BP/RP spectra against external
photometry revealed a magnitude-dependent systematic in the integrated flux of
faint sources. When residuals with respect to reference photometry are plotted
as a function of magnitude, they are flat at bright magnitudes but deviate from 
a constant value steeply towards the faint end, a shape that has earned it the name
``hockey-stick'' effect~\citep{2023A&A...674A...3M}.
 
Mean spectra are obtained by solving Eq.~\ref{eq:intcal:su} 
with a weighted least-squares fit, where each epoch sample is weighted by the
inverse of its variance (see Sect.~\ref{section-where-we-define-B-splines}). 
This estimator is unbiased only if the
normalised residuals of the epoch samples with respect to the mean spectrum are
symmetrically distributed. 
During the validation post-processing, an investigation showed that this condition is
violated in the low-signal wings of the spectra of faint sources, where the
distribution of normalised residuals becomes asymmetric. The asymmetry is
thought to originate from the rejection of outlier samples (see Sect.~\ref{sec:outliers}). 
In this regime the weighted solution is biased, while an
unweighted least-squares solution, fitted to the same epoch data, is not
affected by the asymmetric weighting and was therefore adopted as the reference
for characterising the effect.
Note that at the time of this investigation, the data for the release had already 
been produced and delivered to the archive. It was therefore not possible to 
replace it with an alternative version.

To quantify the effect, we selected about 190\,000 sources from the Landolt and
Stetson validation samples~\citep{2022Pancino}
covering $-0.6 < \gbp -\grp < 4.0$ and $14 < \gband < 21$, with the
selection designed to produce distributions as flat as possible in both colour
and magnitude. For each source we computed two sets of mean spectra: one with
the weighted least-squares solution used for \gdr{4} and one with an
unweighted solution. All other ingredients (input epoch spectra, calibrations,
basis functions and configuration) were identical. We then compared the two
solutions at three levels: the unweighted and weighted sampled spectra, $h^\mathrm{uw}(u)$ and $h^\mathrm{w}(u)$; the fluxes integrated over the full pseudo-wavelength
range; and the corresponding integrated magnitudes.
 
\begin{figure}
  \centering
  \includegraphics[width=0.98\linewidth]{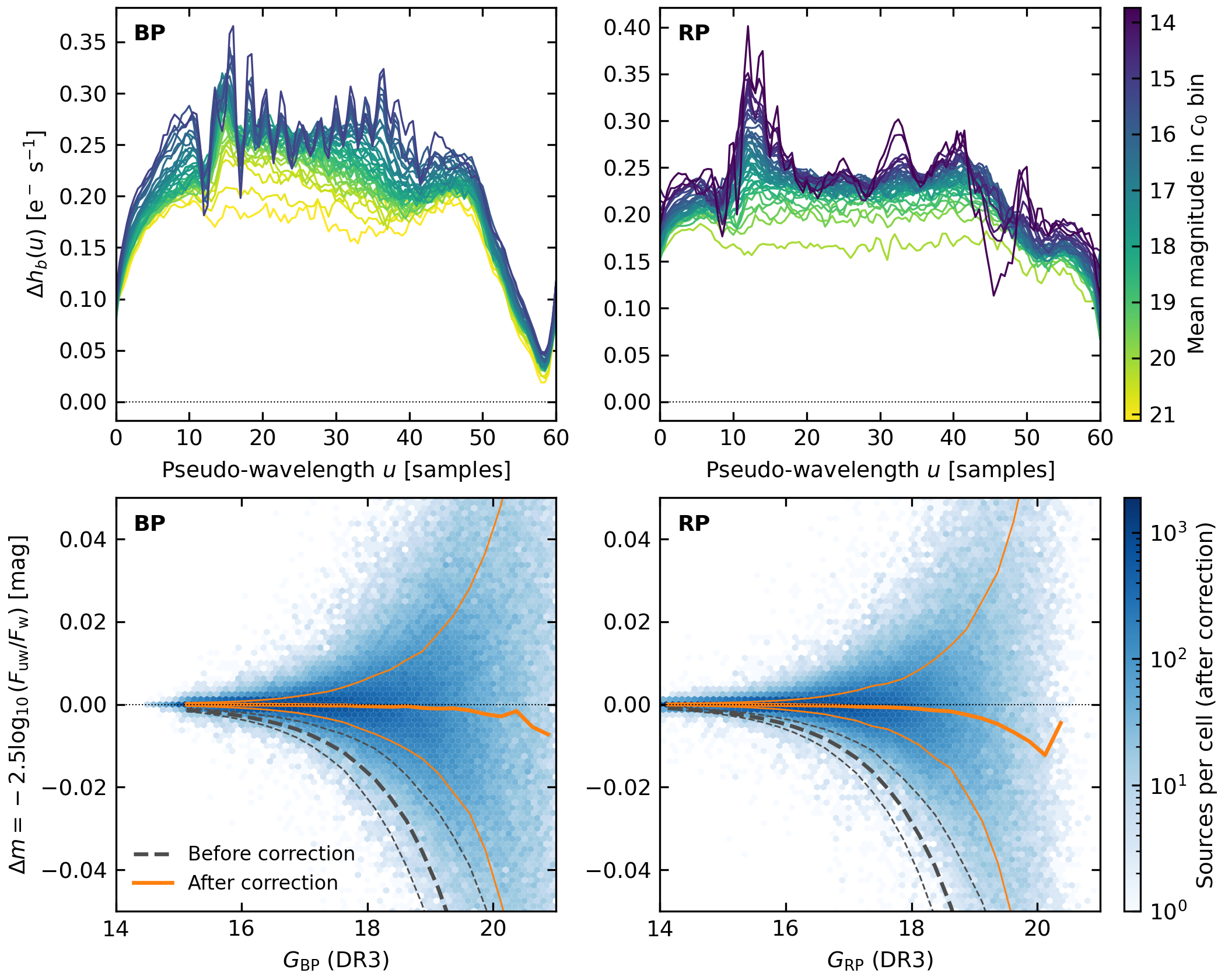}
  \caption{Hockey-stick correction. Top: correction $\Delta h_b(u)$
  (Eq.~\ref{eq:hscorr}) as a function of pseudo-wavelength for BP (left) and
  RP (right), colour-coded by the mean magnitude of each $c_0$ bin.
  Bottom: difference between unweighted and weighted integrated magnitudes as
  a function of magnitude, before (grey) and after (orange) correction. Lines
  show the running median and the 16th and 84th percentiles for magnitude bins containing at least 500 sources.}
  \label{fig:hockeystick}
\end{figure}

The difference in integrated magnitude between the unweighted and weighted
solutions shows a strong dependence on magnitude, reaching an amplitude of 
$\sim$0.05 mag at $G_\mathrm{BP}\simeq 19.5$ as shown by the dashed line in the bottom panels of Fig.~\ref{fig:hockeystick}. It shows no significant 
dependence on colour or on the number
of epoch spectra contributing to the mean, so these parameters were not included
in the correction model. In flux space, the effect corresponds to an
approximately constant additive offset, with only a mild dependence on
pseudo-wavelength at the sample level. A first correction model that ignored any
residual dependence on brightness over-corrected the faintest sources,
producing a trend of opposite sign and smaller amplitude. The final model
therefore includes an explicit brightness dependence.
 
As a brightness proxy we use the zeroth coefficient, $c_0$, of the mean
spectrum. Because the first optimised basis function closely follows the
average spectral shape (see App. \ref{appendix:definition-XP-bases}), $c_0$ scales with the integrated flux.
Using it avoids an extra integration step when the correction is applied. We
divided the dataset into bins, $b$, in $c_0$, each containing at least 4000
sources, and defined the correction for each bin at each pseudo-wavelength
sample $u_k$ as
\begin{equation}
  \Delta h_b(u_k) = \mathrm{median}\left[ h^\mathrm{uw}(u_k) - h^\mathrm{w}(u_k)
  \right] ,
  \label{eq:hscorr}
\end{equation}
where the median is taken over all sources in the bin. To correct a mean spectrum, 
$\Delta h_b$ is added to the sampled spectrum, and the corrected coefficients are 
recovered as
\begin{equation}
  \mathbf{c}' = \mathbf{c} + \mathbf{B}^{+}\,\Delta\mathbf{h}_b ,
  \label{eq:hscoeff}
\end{equation}
where $\mathbf{B}$ is the matrix of basis functions evaluated at the samples
$u_k$ and $\mathbf{B}^{+}$ is its pseudo-inverse. The correction is therefore
an additive, $c_0$-dependent vector in coefficient space. We neglect the
uncertainty of the correction itself, so the covariance matrices are left
unchanged.

After correction, the difference between the unweighted and the
weighted-corrected integrated magnitudes is consistent with zero over the full
magnitude range for both BP and RP (Fig.~\ref{fig:hockeystick}).

We validated the correction by computing synthetic photometry
\citep[XPSP;][ for discussion and details]{DR4-DPACP-286, DR4-DPACP-287} from corrected spectra for several external
reference samples: Landolt \citep[Johnson-Kron-Cousins;][]{2022Pancino}, SDSS \citep{2021Than}, DES~Y6 \citep{DESY6} and Pan-STARRS1 \citep{Magnier2020}.
Compared with DR3 XPSP \citep{2023A&A...674A..33M}, the corrected DR4 XPSP show
(i) substantially reduced non-linearity, with the amplitude of the faint-end
trend at $G = 19$ smaller by about 0.02--0.05~mag depending on the passband;
(ii) lower scatter around the median trend at all magnitudes; and
(iii) weaker trends with colour, most notably in the PS1 $g$ band, where the
maximum deviation from zero decreases by about 0.05~mag.
A residual non-linearity remains in the corrected spectra. Its amplitude
decreases from $g$ to $z$ and changes sign in $y$, so it depends on wavelength
and is not accounted for by the present correction. Users relying on the
spectrophotometric accuracy of faint sources should be aware of this residual
systematic. The detailed validation of the DR4 XPSP is presented in \citet{DR4-DPACP-286}.

These corrections were obtained after the generation of the XP spectra catalogue for \gdr{4}.
This implies that the mean BP/RP spectra published in the \gaia archive are
\emph{not} corrected for the non-linear effects. The correction is implemented as a calibration step in \gaiaxpy \citep{RuzMieres2026} and is applied by default by its \texttt{calibrate} and \texttt{generate} functionalities, but it can optionally be disabled. No individually corrected spectra are delivered as a separate \gaia archive product. Users who work directly with the coefficients (e.g. with the forward-modelling
approach of Sect.~\ref{sect:how-to-use-epoch-spectra} or Appendix~\ref{appendix:epoch-spectra-GaiaXPy}) should apply Eq.~\ref{eq:hscoeff} before
comparing with models.

The outlier detection at sample level is being revised for \gdr{5} to try and 
mitigate this effect at its source rather than correct it a posteriori.
 
\subsection{Completeness}

We briefly assess the completeness of \xp spectra by taking the ratio of sources with spectra over all sources within the \gaia catalogue itself. The full completeness also requires an estimate of the \gdr{4} selection function. Currently, estimates of the \gaia catalogue's selection function have been provided for \gdr{3} by the GaiaUnlimited collaboration \citep[e.g.][]{2023A&A...669A..55C} and \citet{2026arXiv261032551C}. We caution that those may not be applicable to \gdr{4}. For \gdr{4}, an updated selection function will be studied by Castro-Ginard et al. (private communication).

\begin{figure}
    \centering
    \includegraphics[width=0.98\linewidth]{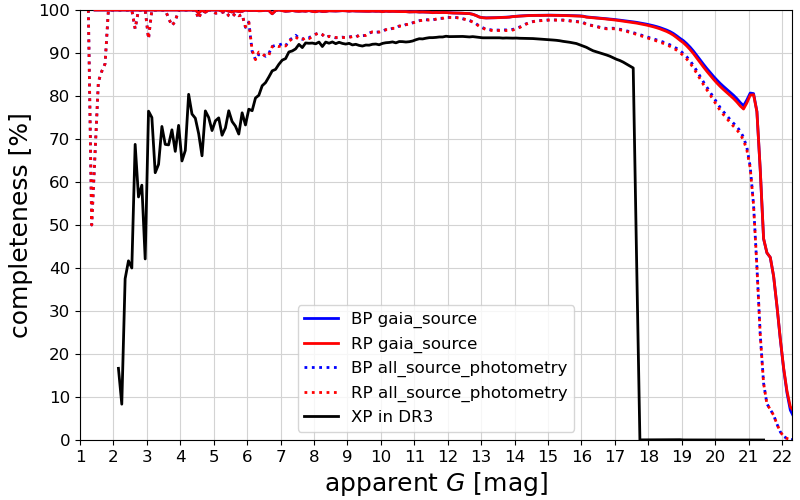}
    \caption{Completeness of \xp spectra w.r.t.\ \texttt{gaia\_source} (solid lines) and \texttt{all\_source\_photometry} (dashed lines). Blue is for BP and red is for RP. For comparison, the black line shows the completeness of \xp spectra in \gdr{3}.}
    \label{fig:XP-completeness}
\end{figure}

Figure~\ref{fig:XP-completeness} shows the completeness of \xp spectra as function of apparent magnitude. First and foremost, the completeness is higher than in \gdr{3} everywhere and above 95\% for $G<17$.
The completeness is higher when taking the ratio with respect to \texttt{gaia\_source} than to \texttt{all\_source\_photometry}, simply because the latter contains more sources, many of which may be spurious detections.
Between $G\sim 18$ and $G\sim 21$, the completeness decreases to 80\%. For sources fainter than $G\sim 21$, the completeness drops drastically to 10--20\%. This is because no CCD window is allocated for \xp spectra when the \emph{on-board} magnitude is fainter than 21st magnitude. We note that the on-board magnitude does not translate one-to-one to apparent $G$ magnitude.
Finally, there is a minor drop of \xp completeness to $\sim$95\% around $G\sim 13$. This is where the CCDs in the astrometric field (where parallax and $G$ are measured) change from 1D to 2D windows. It remains unclear why this should affect \xp completeness.

We do not show a skymap of the \xp completeness. This would not reveal anything apart from the obvious fact that the \xp completeness is lower in regions of high source density (bulge, LMC, SMC, clusters). This is because the CCD window allocated to \xp spectra is 3.5 arcsec $\times$ 2.1 arcsec \citep[e.g.][]{2021A&A...652A..86C} such that in dense regions no CCD windows may be allocated for \xp or even if they are allocated they start to overlap thus resulting in heavy truncation of windows.

\subsection{Comparison of signal-to-noise ratio to \gdr{3}}

How much better are \xp spectra in \gdr{4} than they were in \gdr{3}? Apart from the reduction of systematic errors (e.g.\ Sect.~\ref{sect:systematic-FOV-differences}), \gdr{4} is based on significantly more observational data and thus \xp spectra should be less noisy.

\begin{figure}
    \centering
    \includegraphics[width=0.98\linewidth]{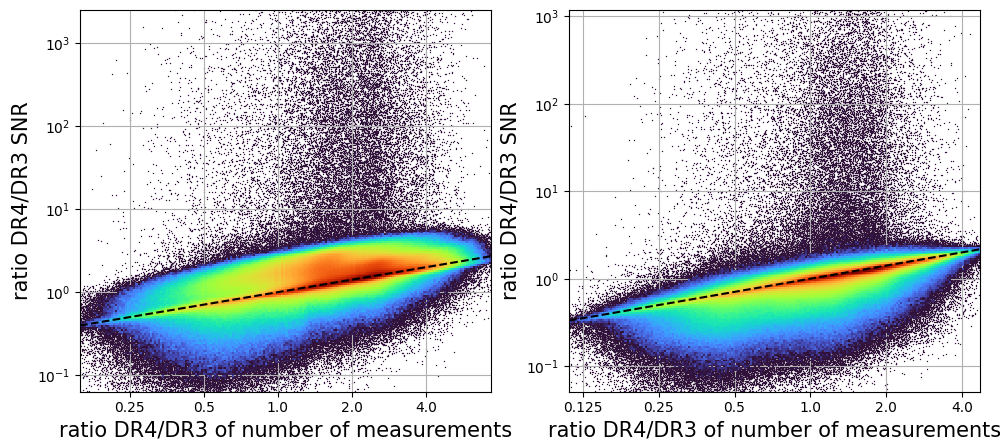}
    \caption{Comparison of signal-to-noise ratios in \gdr{4} vs \gdr{3} as function of number of measurements in \gdr{4} and \gdr{3}. Left panel shows BP, right panel shows RP. The colourmap is in logarithmic number density and the dashed line indicates a scaling with the square-root of change in number of measurements. Using the ratio of \gdr{4} divided by \gdr{3} for each source reduces the impact of the apparent magnitude and colour of individual sources.}
    \label{fig:SNR-comparison-DR3-vs-DR4}
\end{figure}

It is difficult to define the concept of ``signal-to-noise ratio'' for \xp spectra, given their coefficient representation and the presence of correlated errors. A rough makeshift estimate can be intuitively motivated to be the length of the coefficient vector weighted by the inverse covariance matrix:
\begin{equation}\label{eq:def-signal-to-noise-ratio}
{\rm SNR} = \sqrt{\vec c^T\cdot C^{-1}\cdot\vec c}
\end{equation}
Figure~\ref{fig:SNR-comparison-DR3-vs-DR4} shows how these signal-to-noise ratios compare between \gdr{4} and \gdr{3}. The majority of sources shows higher signal-to-noise ratio in \gdr{4} than in \gdr{3}, where the effect is more pronounced in BP than in RP. 

Intuitively, going from 34 months of data in \gdr{3} to 66 months in \gdr{4}, one would expect a factor $\sim$1.9 increase in the number of measurements. In practice, fewer than 1.9$\times$ epochs contribute for a non-negligible fraction of sources because of the more rigorous filtering of bad observations in \gdr{4} (Sect.~\ref{sec:primaries}); the fraction of sources whose gain is below 1.9$\times$ is not quantified here but is visible as the cloud below the dashed line in Fig.~\ref{fig:SNR-comparison-DR3-vs-DR4}.

We further note that for the majority of sources in Fig.~\ref{fig:SNR-comparison-DR3-vs-DR4} the signal-to-noise ratio follows the square-root in number of observations. This suggests that the improved internal calibration and the change of the basis functions do not significantly affect the mean spectra. This is not surprising, given that the noise is dominated by the epoch pixel flux errors and the overall flux is driven by the brightness of a source. Both BP and RP also exhibit a small number of sources with significantly increased signal-to-noise ratio in \gdr{4} compared to \gdr{3}. These appear to be artefacts from the inversion of the covariance matrices in Eq.~\ref{eq:def-signal-to-noise-ratio}.

\subsection{Primaries vs secondaries and selection criteria}
\label{sec:primaries}

The \gdr{4} data cover 66 months, compared with 34 months for \gdr{3}, so one might expect about $66/34 \approx 1.9$ times as many epochs to contribute to each mean BP/RP spectrum. As Fig.~\ref{fig:SNR-comparison-DR3-vs-DR4} shows, this is not the case for a non-negligible fraction of sources. This is not a loss of data. It follows from changes in the criteria defining which epochs contribute to a mean spectrum. 
Several conditions are combined, and they are more demanding than in \gdr{3}.
They depend on acquisition information, on upstream processing (cross-match, image parameter determination, availability of the attitude) and on the PhotPipe processing (background and crowding evaluation). For example, blended transits, where more than one source is captured within the acquired window, contributed to the mean spectra in \gdr{3}, while they are now mostly excluded when a sufficient number of unaffected epochs are available, and so are truncated windows. In addition, the astrometric solution available to PhotPipe had more gaps in attitude coverage with respect to the one used for the previous release, about 500 OBMT-Rev in total. No epochs can be processed in those periods.

A detailed description of the selection criteria needs to start from the distinction between primary and secondary epochs and sources. This was introduced in preparation for \gdr{4} to enable early delivery of PhotPipe data to other DPAC groups without having to wait until the completion of the ad hoc processing that is required when dealing with data that is \textit{complicated} due to various possible reasons.
Primary sources are those for which a sufficient number of clean (or primary) BP and RP observations is available. They were selected once, on the full set of transits ingested for \gdr{4} and before any calibration: a source was classified as primary if it had at least ten valid CCD transits in each of BP and RP. A FoV transit was considered invalid if the cross-match reported more than one peak in the window in the AF observation, an ambiguous match, or a low-priority double detection. A BP or RP CCD transit was considered invalid if the window was missing or truncated at acquisition, if it was acquired with a complex gate configuration or with any gate active in 1D window, if it was closer than 50 TDI lines to the last charge injection or this distance was unknown, or if the bias estimation or the predicted position of the source in the window was not nominal. About 1.44 billion sources met these requirements. All remaining sources are secondary sources. These were processed separately, at a later stage, with relaxed criteria that allow the use of epochs affected by, e.g., blending or truncation when not enough unaffected epochs are available. The threshold of ten transits applies to the source classification only and should not be confused with the epoch-level threshold described below. During the processing and due to PhotPipe processing results, a fraction of the primary sources were demoted to secondaries due to their number of epochs falling below the threshold. Being primary is not a quality flag for the final mean spectrum: a primary source can still have a poor mean spectrum, and many secondary sources have good ones. The \texttt{spec\_proc\_flag} field in the \texttt{xp\_summary} table encodes the information about which sources were selected as primaries.

The mean spectra generation for primary sources used only epochs that are considered primary.
For secondary sources instead, several conditions are applied to select the epochs contributing to the mean spectra. 
Epochs are selected in tiers. An epoch is selected directly if it received nominal processing in the IDU image parameter determination, if there were no ambiguous cross-match results, if its crowding status was known and the expected contamination level was below $10\%$ of the flux from the target source, if signal from blending sources had been removed successfully, if no truncation had been applied at acquisition.
If at least 20 epochs pass, the mean spectrum is computed from these epochs only. The other epochs are left out even if they could have been used. Only when fewer than 20 epochs pass is the set topped up to that number, first from a reserve list and then, if needed, from a list of crowded epochs. Reserve epochs are successfully de-truncated, have no numerical saturation and are free of hot columns. After the selection, a sample-level outlier rejection runs, and it can discard a whole epoch if more than 20 of its samples are flagged (see Sect.~\ref{sec:outliers}). This produces an overdensity of mean spectra with 20 contributing transits, with a secondary peak at 19. For such sources, the number of contributing transits mostly reflects the threshold rather than the number of observations available, which can be several times larger. Users should keep in mind that the number of contributing transits in \gdr{4} is not comparable one-to-one with \gdr{3}. The gain in signal-to-noise is correspondingly smaller than the $\sqrt{1.9}$ factor that the longer time span alone would suggest. In exchange, the epochs used are cleaner.

\subsection{Wiggliness}\label{sec:wiggles}

Published \xp coefficients are subject to random noise. The underlying B-spline basis functions are locally supported, but the PCA-based basis optimisation rotates them into a non-local basis; consequently the random noise on the \xp coefficients translates into long-range correlations in the sampled spectra, often visible by eye as ``wiggles''. Consequently, the presence of wiggles in \xp spectra is unavoidable and the question is how severe these wiggles are. Note that corrections for non-linearities (hockey-stick, from Sect. \ref{sec:non-linearities}) were not applied to coefficients in the wiggliness/SNR evaluations; SNR and wiggliness are reported here on the released (uncorrected) coefficients. 

\begin{figure}
    \centering
    \includegraphics[width=0.98\linewidth]{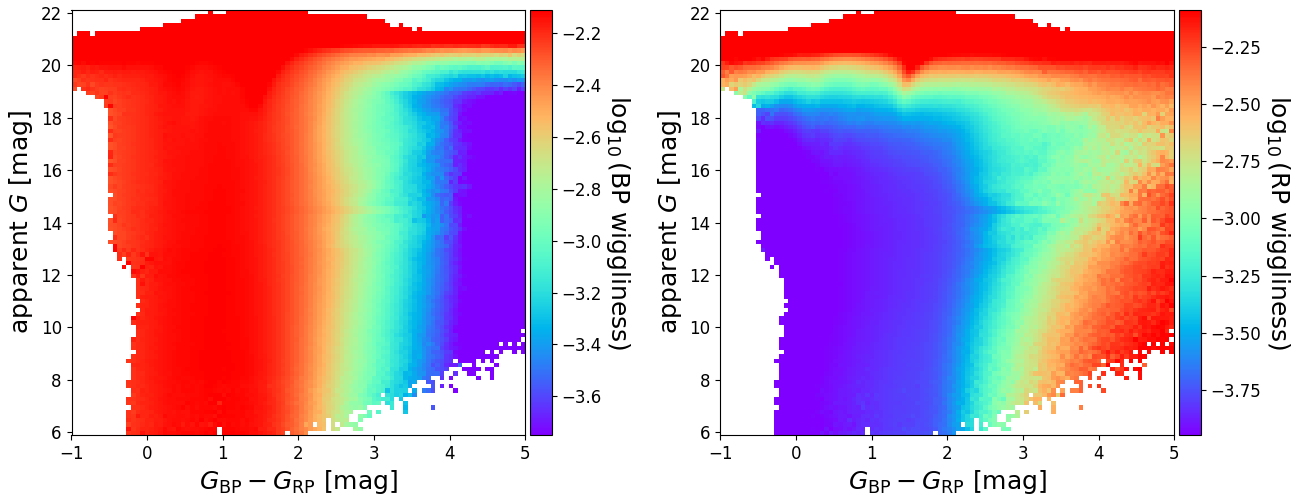}
    \caption{\xp wiggliness in colour vs.\ apparent-magnitude diagram for BP (left panel) and RP (right panel).}
    \label{fig:wiggliness-in-CAMD}
\end{figure}

In Appendix~\ref{appendix:XP-wiggliness}, we develop a makeshift measure in order to quantify the ``\xp wiggliness''. As is evident from Fig.~\ref{fig:wiggliness-in-CAMD}, the wiggliness in both BP and RP increases as sources become fainter and their spectra become noisier\footnote{While wiggliness is closely related to signal-to-noise, it is still a useful quantity because it targets a specific behaviour of mean spectra.}. Moreover, blue sources have higher BP wiggliness than red sources, independently of their brightness. Conversely, red sources have higher RP wiggliness than blue sources, again independently of their brightness. For RP, the presence of molecular absorption features for very cool and very red stars may play a role here. We also note that high wiggliness often (not always) goes hand in hand with \xp covariance matrices having low determinants, which may indicate numerical instabilities in the solution.

\section{Summary}
\label{sec:summary}

\gdr{4} publishes 1.8~billion mean \xp spectra and 121~billion partially-calibrated epoch \xp spectra. Both mean and partially-calibrated epoch spectra are provided as DataLink products or as bulk download but not as searchable tables in the \gaia archive. Additionally, the \gaia archive contains searchable tables related to \xp: \texttt{xp\_summary} (auxiliary information about mean \xp spectra), \texttt{xp\_epoch\_crowding} (transit-level crowding status), and \texttt{ap\_xp\_epoch} (epoch RP-based parameters for ultra-cool dwarfs). These tables should be used to refine queries on spectra and to build dedicated samples before interrogating the DataLink protocol. Given that the data volumes amount to 24~TB for mean \xp spectra and 109~TB for epoch \xp spectra, this helps to reduce the burden of downloading large volumes of unnecessary data.

\begin{figure*}
    \centering
    \includegraphics[width=0.98\linewidth]{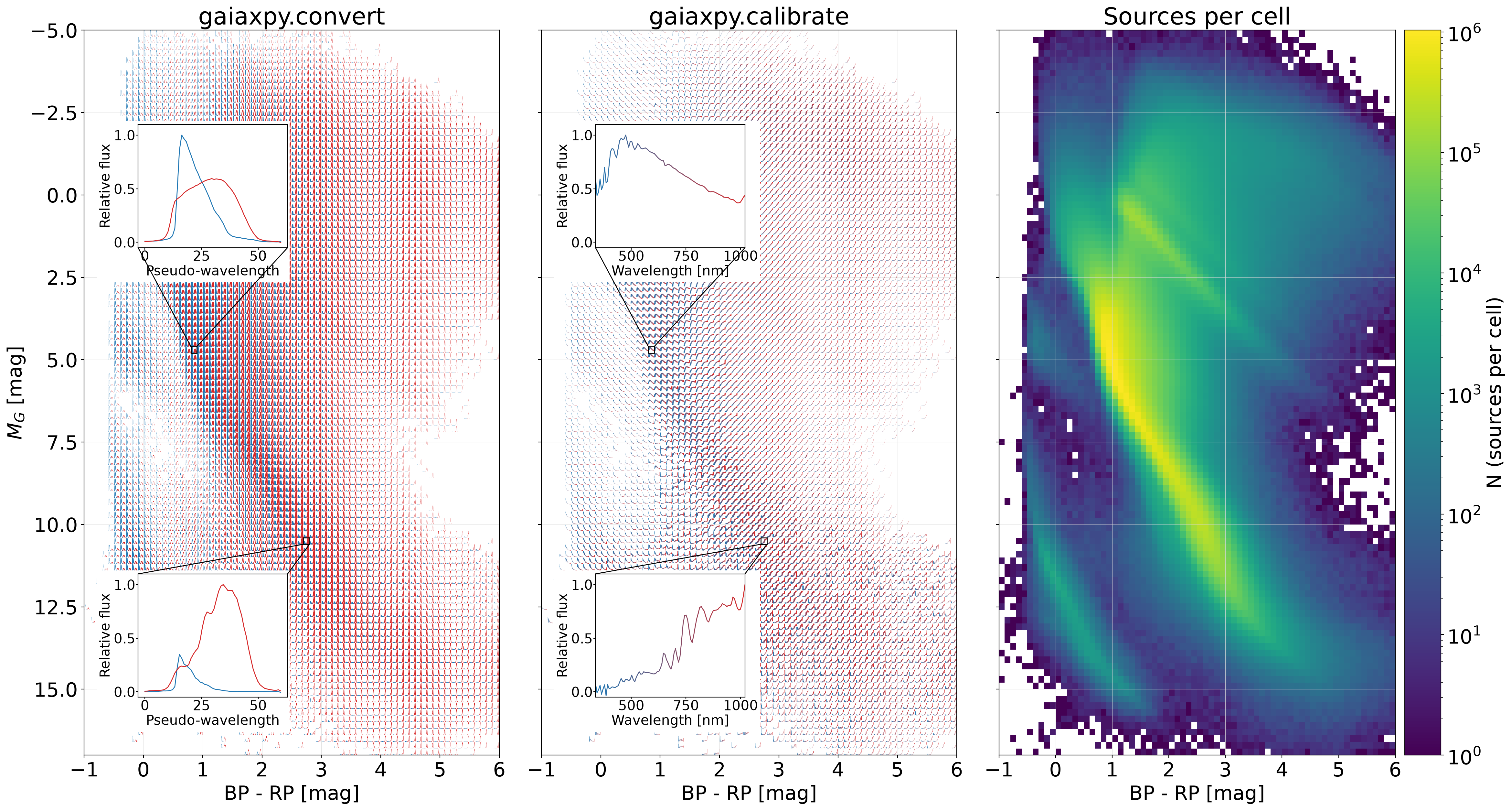}
    \caption{Atlas of \gdr{4} mean \xp spectra across the colour–absolute magnitude diagram. In each cell of $G_\mathrm{BP}-G_\mathrm{RP}$ and $M_G$, up to four spectra are averaged into a representative spectrum, from sources with parallax S/N > 10, \texttt{ruwe} < 1.2 and at least 20 epochs in BP and RP. Left: internally calibrated BP (blue) and RP (red) spectra (obtained using the \texttt{gaiaxpy.convert}). Middle: externally calibrated spectra (\texttt{gaiaxpy.calibrate}). Right: number of sources per cell. The insets show single spectra at $G_\mathrm{BP}-G_\mathrm{RP}$ and $M_G$ $[0.85, 4.7]$ and $[2.7, 10.5]$.}
    \label{fig:atlas}
\end{figure*}

Figure \ref{fig:atlas} offers a taste of the mean \xp spectra catalogue. In the left-most and central panels a representative internally and externally calibrated spectrum for each colour and absolute magnitude cell is created from a selection of reliable sources. All spectra are normalised to the peak. The right-most panel shows instead the number of sources with mean spectra in \gdr{4} in each cell. The two insets in the left and central panels show a solar-type main sequence star 
and an M dwarf.

The mean \xp spectra have been used within \gdr{4} for the estimation of astrophysical parameters and the results reported in \citet{DR4-DPACP-237} and \citet{DR4-DPACP-245} show significant improvements over \gdr{3} \citep[also see][]{DR4-DPACP-215}. The same point is illustrated by the \gdr{4} performance-verification analysis of the Magellanic Clouds, M31 and M33~\citep{DR4-DPACP-203}. Likewise, the usage of epoch and mean \xp spectra in the computation of reflectances for Solar system objects \citep{DR4-DPACP-271} shows improvements over \gdr{3}.

\begin{figure}
\centering
\includegraphics[width=0.98\linewidth]{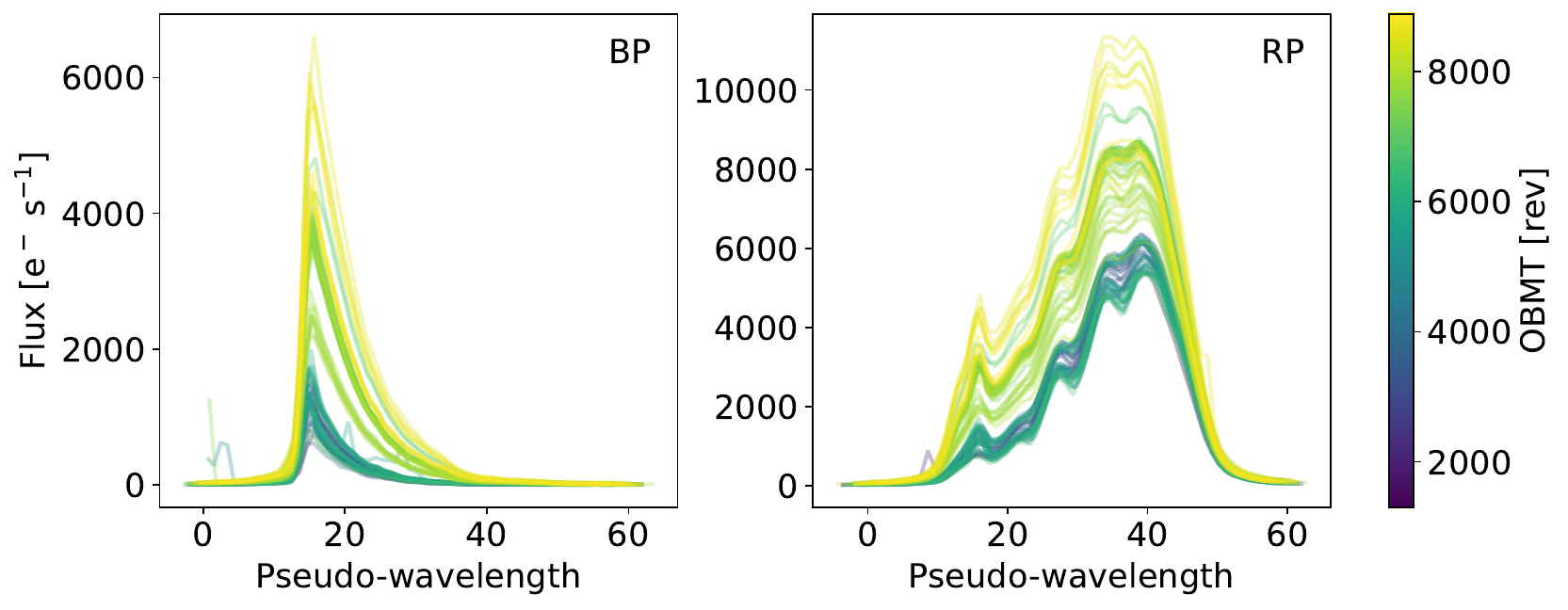}
\includegraphics[width=0.98\linewidth]{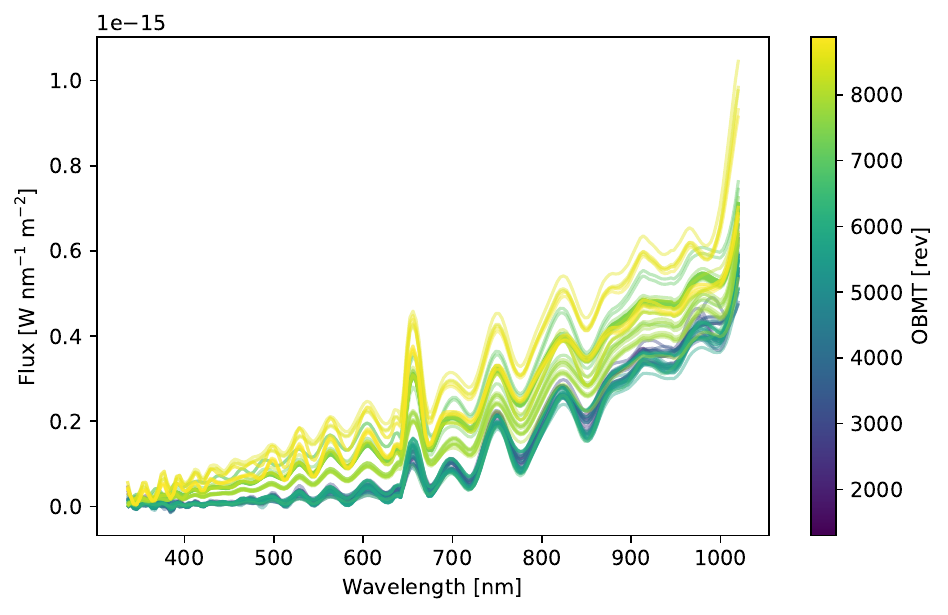}
\caption{Epoch XP spectra of the symbiotic star \texttt{Gaia18cji}, coloured by observation time (OBMT-Rev). \emph{Top:} internally calibrated BP (left) and RP (right) epoch spectra against pseudo-wavelength; masked samples are not shown. \emph{Bottom:} externally calibrated epoch spectra obtained with the time-pooled fit described in Appendix~\ref{appendix:epoch-calibration-GaiaXPy}.}\label{fig:alert}
\end{figure}

For the first time, \gaia is also publishing the individual observations behind each mean spectrum: 121 billion epoch spectra, one for each time a source crossed the focal plane. 
Epoch spectra open a new window on the transient sky and on variable objects. In Sect. \ref{sec:cepheid} we have shown an example of an application for a variable source, a Cepheid. Figure \ref{fig:alert} shows instead the epoch spectra for a symbiotic star, a red giant paired with a hot companion, \texttt{Gaia18cji} or \texttt{Gaia DR4 4285195248971297920}. In 2018, the \gaia Science Alerts \citep{hodgkin_harrison_breedt_wevers_rixon_delgado_yoldas_kostrzewa-rutkowska_wyrzykowski_van_leeuwen_et_al._2021}, the system that monitored on a daily basis \gaia's data for anything that suddenly changes, flagged it because it had brightened by three magnitudes over three years in a slow, steady rise. The top panels show the partially-calibrated epoch spectra, while the bottom panel shows the result of applying the external calibration to those epochs. This requires some assumptions and choices to overcome the issues described in Sect. \ref{sect:why-epoch-spectra-are-not-calibrated}. Full details on how these calibrated epoch spectra were generated, including code snippets are available in Appendix \ref{appendix:epoch-calibration-GaiaXPy}. The bottom panel shows how together with the flux increase, some of the spectral features (e.~g. the absorption in the TiO bands, clearest in the range $[705, 760]$ nm, and the emission in the H$\alpha$ at 656 nm) also strengthen, as expected for an object of this type.
 
The main new features in \gdr{4} compared to the previous release are in no particular order:
\begin{itemize}
\item Change of basis functions for representing mean \xp spectra to $B$-splines (previously Gauss-Hermite functions) where the number of BP coefficients has been reduced to 51, while the number of RP coefficients remains at 55 (see Appendix~\ref{appendix:definition-XP-bases}). These changes should be transparent to users though, since \gaiaxpy handles the basis functions internally. Unfortunately, the issue of wiggliness in \xp spectra persists.
\item More detailed description of the internal \xp instrument (i.e.\ more $a_{ij}$ coefficients). In particular, this allowed us to better describe the differences between the two FoVs such that they no longer cause systematic differences in mean spectra (Fig.~\ref{fig:FOV-systematics-early-model} vs Fig.~\ref{fig:FOV-systematics-later-model}).
\item More stringent rejection of outliers in epoch spectra in order to allow for better mean \xp spectra.
\end{itemize}
None of the post-processing corrections (hockey-stick and PWL gate/row offsets) are in the published archive tables. \gaiaxpy applies the hockey-stick correction by default, the PWL corrections are available on Zenodo and will be included in an upcoming GaiaXPy release, and a residual non-linearity remains, as discussed in \citet{DR4-DPACP-286}.
As in the previous release, source mean \xp spectra come with coefficient vectors and covariance matrices that represent a Gaussian likelihood. This likelihood fully encapsulates the information of the underlying data under the chosen B-spline model. In fact, it fully encapsulates any model ``nested'' within the chosen model, specifically truncated versions thereof. These coefficient vectors and covariance matrices are the fundamental data format of \xp spectra: a continuous representation (coefficients of basis functions) rather than a sampled grid of flux vs. wavelength. Sampled mean \xp spectra in  absolute flux and wavelength scales can be obtained by invoking the \xp instrument model, which is an additional step from the external calibration. Potential problems found in sampled \xp spectra therefore could either originate from the \xp spectra themselves or from the external calibration. 

In \gdr{3}, the \xp instrument model \citep{2023A&A...674A...3M} was not published, such that users had to resort to empirical forward modelling \citep[e.g.][]{2023MNRAS.524.1855Z} or ignore the \xp covariances entirely by using classic machine learning \citep[e.g.][]{2023ApJS..267....8A,2024ApJS..272....2L}. In \gdr{4}, the \xp instrument model is published \citep{DR4-DPACP-287} and should be employed for forward modelling. We show in Appendix~\ref{appendix:using-XP-covariance-matrices} how to make computationally efficient use of the \xp covariance matrices in practice.

We encourage the use of the \gaiaxpy package\footnote{\url{https://gaia-dpci.github.io/GaiaXPy-website/}} which has been updated to \gdr{4}. \gaiaxpy provides several functionalities: \texttt{calibrate} to convert \xp coefficients into sampled spectra with physical wavelengths and absolute fluxes \citep{DR4-DPACP-287}, \texttt{generate} that computes synthetic photometry from given \xp coefficients \citep{DR4-DPACP-286},  \texttt{simulate} that converts model SEDs into \xp coefficients \citep{DR4-DPACP-287}, and the tools for forward modelling epoch \xp spectra.

\textbf{Warning:} A fraction of mean \xp spectra have covariance matrices that are (numerically) singular or near-singular, typically associated with high-wiggliness sources (Sect.~\ref{sec:wiggles}); inverting such matrices (e.g. in Eq.~\ref{eq:def-signal-to-noise-ratio}) can produce spurious results. Users should check matrix condition numbers before inversion. See \citet{DR4-DPACP-215} and Appendix~\ref{appendix:using-XP-covariance-matrices}.

\begin{acknowledgements}

This work presents results from the European Space Agency (ESA) space mission {\it Gaia}. {\it Gaia} data are being processed by the {\it Gaia} Data Processing and Analysis Consortium (DPAC). Funding for the DPAC is provided by national institutions, in particular the institutions participating in the {\it Gaia} Multilateral Agreement (MLA). The {\it Gaia} mission website is \url{https://www.cosmos.esa.int/gaia}. The {\it Gaia} archive website is \url{https://archives.esac.esa.int/gaia}. The detailed list of acknowledgements for the {\it Gaia} mission and data processing can be found in \citet{DR4-DPACP-297} and at \url{https://gea.esac.esa.int/archive/documentation/GDR4/Miscellaneous/sec_acknowl}. Instructions for how to acknowledge the use of {\it Gaia} data are given at \url{https://www.cosmos.esa.int/web/gaia-users/credits}.

Specific acknowledgements for the authors of this paper are given in the Appendix~\ref{app:acknowledgements}.

This publication made use of the online authoring Overleaf platform (\url{https://www.overleaf.com/}).

\end{acknowledgements}

\bibliographystyle{aa} 
\bibliography{refs,DR4-papers} 

\begin{thebibliography}{51}
\expandafter\ifx\csname natexlab\endcsname\relax\def\natexlab#1{#1}\fi

\bibitem[{{Andrae} {et~al.}(2023{\natexlab{a}}){Andrae}, {Fouesneau}, {Sordo}, {Bailer-Jones}, {Dharmawardena}, {Rybizki}, {De Angeli}, {Lindstr{\o}m}, {Marshall}, {Drimmel}, {Korn}, {Soubiran}, {Brouillet}, {Casamiquela}, {Rix}, {Abreu Aramburu}, {{\'A}lvarez}, {Bakker}, {Bellas-Velidis}, {Bijaoui}, {Brugaletta}, {Burlacu}, {Carballo}, {Chaoul}, {Chiavassa}, {Contursi}, {Cooper}, {Creevey}, {Dafonte}, {Dapergolas}, {de Laverny}, {Delchambre}, {Demouchy}, {Edvardsson}, {Fr{\'e}mat}, {Garabato}, {Garc{\'\i}a-Lario}, {Garc{\'\i}a-Torres}, {Gavel}, {Gomez}, {Gonz{\'a}lez-Santamar{\'\i}a}, {Hatzidimitriou}, {Heiter}, {Jean-Antoine Piccolo}, {Kontizas}, {Kordopatis}, {Lanzafame}, {Lebreton}, {Licata}, {Livanou}, {Lobel}, {Lorca}, {Magdaleno Romeo}, {Manteiga}, {Marocco}, {Mary}, {Nicolas}, {Ordenovic}, {Pailler}, {Palicio}, {Pallas-Quintela}, {Panem}, {Pichon}, {Poggio}, {Recio-Blanco}, {Riclet}, {Robin}, {Santove{\~n}a}, {Sarro}, {Schultheis}, {Segol}, {Silvelo}, {Slezak}, {Smart}, {S{\"u}veges}, {Th{\'e}venin},
  {Torralba Elipe}, {Ulla}, {Utrilla}, {Vallenari}, {van Dillen}, {Zhao}, \& {Zorec}}]{GSPPhot}
{Andrae}, R., {Fouesneau}, M., {Sordo}, R., {et~al.} 2023{\natexlab{a}}, \aap, 674, A27

\bibitem[{{Andrae} {et~al.}(2023{\natexlab{b}}){Andrae}, {Rix}, \& {Chandra}}]{2023ApJS..267....8A}
{Andrae}, R., {Rix}, H.-W., \& {Chandra}, V. 2023{\natexlab{b}}, \apjs, 267, 8

\bibitem[{{Bailer-Jones}(2015)}]{2015PASP..127..994B}
{Bailer-Jones}, C. A.~L. 2015, \pasp, 127, 994

\bibitem[{{Bellazzini} {et~al.}(2026)}]{DR4-DPACP-286}
{Bellazzini}, M. {et~al.} 2026, in prep.

\bibitem[{{Busso} {et~al.}(2026)}]{DR4-DPACP-288}
{Busso}, G. {et~al.} 2026, in prep.

\bibitem[{{Cantat-Gaudin} {et~al.}(2023){Cantat-Gaudin}, {Fouesneau}, {Rix}, {Brown}, {Castro-Ginard}, {Kostrzewa-Rutkowska}, {Drimmel}, {Hogg}, {Casey}, {Khanna}, {Oh}, {Price-Whelan}, {Belokurov}, {Saydjari}, \& {Green}}]{2023A&A...669A..55C}
{Cantat-Gaudin}, T., {Fouesneau}, M., {Rix}, H.-W., {et~al.} 2023, \aap, 669, A55

\bibitem[{{Carrasco} {et~al.}(2021){Carrasco}, {Weiler}, {Jordi}, {Fabricius}, {De Angeli}, {Evans}, {van Leeuwen}, {Riello}, \& {Montegriffo}}]{2021A&A...652A..86C}
{Carrasco}, J.~M., {Weiler}, M., {Jordi}, C., {et~al.} 2021, \aap, 652, A86

\bibitem[{{Carrasco} {et~al.}(2026){Carrasco}, {Weiler}, {Malhotra}, {Anders}, {Jordi}, {Masana}, {Casta{\~n}eda}, \& {Boix}}]{2026A&A...711A.215C}
{Carrasco}, J.~M., {Weiler}, M., {Malhotra}, S., {et~al.} 2026, \aap, 711, A215

\bibitem[{{Castro-Ginard} {et~al.}(2026){Castro-Ginard}, {Brown}, {Belotto Evangelista}, {Portell}, {Casey}, {Drimmel}, {Sellentin}, {Cantat-Gaudin}, {Fouesneau}, {Khanna}, {Kurbatov}, \& {Price-Whelan}}]{2026arXiv261032551C}
{Castro-Ginard}, A., {Brown}, A. G.~A., {Belotto Evangelista}, E., {et~al.} 2026, arXiv e-prints, arXiv:2610.32551

\bibitem[{{Cellino} {et~al.}(2026){Cellino}, {Galluccio}, {Muinonen}, \& {Tanga}}]{DR4-DPACP-272}
{Cellino}, A., {Galluccio}, L., {Muinonen}, K., \& {Tanga}, P. 2026, submitted

\bibitem[{{Chandra} {et~al.}(2024){Chandra}, {Semenov}, {Rix}, {Conroy}, {Bonaca}, {Naidu}, {Andrae}, {Li}, \& {Hernquist}}]{2024ApJ...972..112C}
{Chandra}, V., {Semenov}, V.~A., {Rix}, H.-W., {et~al.} 2024, \apj, 972, 112

\bibitem[{{Clementini} {et~al.}(2026){Clementini}, {Garofalo}, {Ripepi}, \& {Trabucchi}}]{DR4-DPACP-277}
{Clementini}, G., {Garofalo}, A., {Ripepi}, V., \& {Trabucchi}, M. 2026, \aap, in prep

\bibitem[{{Creevey} {et~al.}(2026){Creevey}, {Andrae}, {Bellas-Velidis}, {Delchambre}, \& {Drimmel}}]{DR4-DPACP-237}
{Creevey}, O., {Andrae}, R., {Bellas-Velidis}, I., {Delchambre}, L., \& {Drimmel}, R. 2026, submitted

\bibitem[{{Cropper} {et~al.}(2018){Cropper}, {Katz}, {Sartoretti}, {Prusti}, {de Bruijne}, {Chassat}, {Charvet}, {Boyadjian}, {Perryman}, {Sarri}, {Gare}, {Erdmann}, {Munari}, {Zwitter}, {Wilkinson}, {Arenou}, {Vallenari}, {G{\'o}mez}, {Panuzzo}, {Seabroke}, {Allende Prieto}, {Benson}, {Marchal}, {Huckle}, {Smith}, {Dolding}, {Jan{\ss}en}, {Viala}, {Blomme}, {Baker}, {Boudreault}, {Crifo}, {Soubiran}, {Fr{\'e}mat}, {Jasniewicz}, {Guerrier}, {Guy}, {Turon}, {Jean-Antoine-Piccolo}, {Th{\'e}venin}, {David}, {Gosset}, \& {Damerdji}}]{2018A&A...616A...5C}
{Cropper}, M., {Katz}, D., {Sartoretti}, P., {et~al.} 2018, \aap, 616, A5

\bibitem[{{De Angeli} {et~al.}(2023){De Angeli}, {Weiler}, {Montegriffo}, {Evans}, {Riello}, {Andrae}, {Carrasco}, {Busso}, {Burgess}, {Cacciari}, {Davidson}, {Harrison}, {Hodgkin}, {Jordi}, {Osborne}, {Pancino}, {Altavilla}, {Barstow}, {Bailer-Jones}, {Bellazzini}, {Brown}, {Castellani}, {Cowell}, {Delchambre}, {De Luise}, {Diener}, {Fabricius}, {Fouesneau}, {Fr{\'e}mat}, {Gilmore}, {Giuffrida}, {Hambly}, {Hidalgo}, {Holland}, {Kostrzewa-Rutkowska}, {van Leeuwen}, {Lobel}, {Marinoni}, {Miller}, {Pagani}, {Palaversa}, {Piersimoni}, {Pulone}, {Ragaini}, {Rainer}, {Richards}, {Rixon}, {Ruz-Mieres}, {Sanna}, {Sarro}, {Rowell}, {Sordo}, {Walton}, \& {Yoldas}}]{2023A&A...674A...2D}
{De Angeli}, F., {Weiler}, M., {Montegriffo}, P., {et~al.} 2023, \aap, 674, A2

\bibitem[{{El-Badry} {et~al.}(2024){El-Badry}, {Rix}, {Latham}, {Shahaf}, {Mazeh}, {Bieryla}, {Buchhave}, {Andrae}, {Yamaguchi}, {Isaacson}, {Howard}, {Savino}, \& {Ilyin}}]{2024OJAp....7E..58E}
{El-Badry}, K., {Rix}, H.-W., {Latham}, D.~W., {et~al.} 2024, The Open Journal of Astrophysics, 7, 58

\bibitem[{{Fabricius}(2026)}]{DR4-DPACP-215}
{Fabricius}, C. 2026, in prep.

\bibitem[{{Gaia Collaboration} {et~al.}(2026{\natexlab{a}}){Gaia Collaboration}, Brown, Vallenari, Sahlmann, de~Bruijne, Prusti, Arenou, Babusiaux, Bakker, Barbier, Biermann, Creevey, Ducourant, Evans, Eyer, Jordi, Klioner, Lammers, Lindegren, Luri, Mignard, Randich, Sartoretti, Smiljanic, Tanga, Teyssier, Walton, Aerts, Bailer-Jones, Bastian, Cropper, Drimmel, Hutton, Jansen, Katz, Lattanzi, Nicolas, Soubiran, Thévenin, van Leeuwen, Andrae, Audard, Blomme, Castañeda, Angeli, Fabricius, Fouesneau, Frémat, Galluccio, Guerrier, Heiter, Masana, Messineo, Nienartowicz, Pailler, Panuzzo, Roux, Seabroke, Sordo, Gracia-Abril, Mora, Portell, Altmann, Benson, Berthier, Burgess, Busonero, Busso, Cacciari, Cánovas, Carrasco, Carry, Cellino, Cheek, Clementini, Damerdji, Davidson, de~Teodoro, Delchambre, Dell'Oro, Garcia, Garabato, García-Lario, Torres, Gavras, Haigron, Hambly, Harrison, Hatzidimitriou, Hernández, Hestroffer, Hodgkin, Holl, Jamal, de~Fombelle, Jordan, Krone-Martins, Lanzafame, Lobel, Löffler,
  Lorca, Marchal, Marrese, Moitinho, Montegriffo, Muinonen, Campos, Oreshina-Slezak, Osborne, Pancino, Pauwels, Recio-Blanco, Riello, Robin, Roegiers, Sarro, Siopis, Smith, Sozzetti, Utrilla, Weingrill, Zhao, Abbas, Ábrahám, Aramburu, Ahmed, Akhmetov, Alessi, Almeida, Altavilla, Álvarez, Anders, Anderson, Varela, Antoja, Baig, Baines, Bakaev, Baker, Balaguer-Núñez, Balog, Barache, Barbieri, Barstow, Bartolomé, Bashi, Bassilana, Baudeau, Becciani, Bellas-Velidis, Bellazzini, Beordo, Bernet, Bertolotto, Bertone, Bianchi, Binnenfeld, Bland-Hawthorn, Boch, Boeche, Duran, Bombrun, Bossini, Bouquillon, Bragaglia, Braine, Bramante, Breedt, Brouillet, Bucciarelli, Butkevich, Buzzi, Caballero, Cabezas, Caffau, Cancelliere, Cantat-Gaudin, Mitjans, Guilarte, Carballo, Carlucci, Carnerero, Casamiquela, Casey, Cassam-Chenaï, Castellani, Castro-Ginard, Cesare, Chamarthi, Charlot, Chaudet, Chemin, Chiavassa, Chornay, Chosson, Chritin, Cooper, Cornez, Couanon, Cowell, Cristi-Cambiaso, Crosta, Crowley, Reyes, Dafonte,
  Ponte, David, de~Laverny, March, Ridder, Somma, de~Souza, de~Torres, del Peloso, Delbo, Delgado, Delisle, Demleitner, Denglos, Dharmawardena, Giacomo, Matteo, Diener, Distefano, Dolding, Dolgakov, Dsilva, El-Badry, Enke, Escribano, Esquej, Fabrizio, Faes, Faherty, Faigler, Fatović, Fedorets, Centeno, Fernández-Hernández, Fernique, Fienga, Figueras, Filipello, Fouron, Gai, Gaillard, Galinier, Garcia-Serrano, Garofalo, Gerlach, Geyer, Giacobbe, Gilmore, Girona, Giuffrida, Gomboc, Gomez, González-Núñez, Gosset, Granvik, Barrera, Grieger, Guerra, Gutiérrez-Sánchez, Halbwachs, Harnqvist, Haywood, Helmi, Hidalgo, Hilger, Hobbs, Hottier, Huckle, Huijse, Moreno, Illingworth, Jiménez-Arranz, Jorissen, Campillo, Juhasz, Kaczmarek, Kallimanis, Kervella, Khanna, Kordopatis, Korn, Kóspál, Kostrzewa-Rutkowska, Kruszyńska, Lainey, Lambert, Lanza, Laporte, Latorre, Campion, Lebreton, Lebzelter, Leccia, Leclerc, Lecoeur-Taibi, Lecoutre, Liao, Liberato, Licata, Lister, Liu, López-Miralles, Loup, Madarász, Mahy,
  Makan, Manche, Manick, Mann, Manteiga, Marcellino, Marchant, Marconi, Pina, Marinoni, Marshall, Lozano, Polo, Martín-Fleitas, Marton, Mas, Mascarenhas, Masip, Massalkhi, Mazeh, McMillan, Meichsner, Merc, Messina, Mészáros, Millar, Mints, Mohamed, Mohandasan, Molina, Molinaro, Molnár, Monari, Monguió, Montero, Monti, Morbidelli, Moreira, Morel, Morris, Mowlavi, Mudimadugula, Muraveva, Murphy, Musella, Nagy, Nardetto, Navarrete, O'Brien, Ogden, Oliveira, Ordenovic, Orenstein, de~Landaluce, Pagani, Pagano, Calatayud, Palaversa, Palicio, Pallas-Quintela, Panem, Pawlak, Payne-Wardenaar, Pearson, Penttilä, Pérez-Couto, Perina, Phillips, Pinamonti, Pineau, Plachy, Plum, Poggio, Polidoro, Pourbaix$^\dagger$, Price-Whelan, Prša, Pulone, Rainer, Raiteri, Ramos, Ramos-Lerate, Ratajczak, Fiorentin, Reylé, Rimoldini, Diaz, Ripepi, Riva, Rix, Rixon, Robichon, Robin, Romero-Gómez, Roquette, Rowell, Royer, Mieres, Rybicki, Sadowski, Núñez, Sellés, Sairam, Santos, Gimenez, Sanna, Santana-Ros, Sarasso, Schölch,
  Schultheis, Sciacca, Ségransan, Semczuk, Serpell, Shahaf, Siebert, Siltala, Slezak, Smart, Snaith, Solano, Soler-Terricabras, Solitro, Souami, Spoto, Squillante, Steele, Steidelmüller, Stuhlinger, Szabados, Szilágyi, Taris, Taylor, Teixeira, Tepper-Garcia, Thuillot, Tolomei, Tonello, Torra, Elipe, Trabucchi, Trentin, Tsantaki, Turon, Ulla, Unger, van Leeuwen, Vanel, Vecchiato, Dirk, Vicente, Villar, Voutsinas, Weiler, Wicker, Wyrzykowski, Yoldas, Zalma, Zorec, Zucker, \& Župi{ć}}]{DR4-DPACP-297}
{Gaia Collaboration}, Brown, A. G.~A., Vallenari, A., {et~al.} 2026{\natexlab{a}} [\eprint[arXiv]{2612.06191}]

\bibitem[{{Gaia Collaboration} {et~al.}(2026{\natexlab{b}}){Gaia Collaboration}, Jim\'enez-Arranz, Fouesneau, McMillan, Chemin, Navarrete, Schölch, Hatzidimitriou, Lobel, Semczuk, Korn, Kordopatis, Andrae, Romero-Gόmez, Luri, Brown, Vallenari, Sahlmann, de~Bruijne, Prusti, Arenou, Babusiaux, Bakker, Barbier, Biermann, Creevey, Ducourant, Evans, Eyer, Jordi, Klioner, Lammers, Lindegren, Mignard, Randich, Sartoretti, Smiljanic, Tanga, Teyssier, Walton, Aerts, Bailer-Jones, Bastian, Cropper, Drimmel, Hutton, Jansen, Katz, Nicolas, Soubiran, Thévenin, van Leeuwen, Audard, Blomme, Castañeda, De~Angeli, Fabricius, Frémat, Galluccio, Guerrier, Heiter, Masana, Messineo, Nienartowicz, Pailler, Panuzzo, Roux, Seabroke, Sordo, Gracia-Abril, Mora, Portell, Altmann, Benson, Berthier, Burgess, Busonero, Busso, Cánovas, Carrasco, Carry, Cellino, Cheek, Clementini, Damerdji, Davidson, de~Teodoro, Delchambre, Dell’Oro, Fraile~Garcia, Garabato, García-Lario, Garralda~Torres, Gavras, Haigron, Hambly, Harrison,
  Hernández, Hodgkin, Holl, Jamal, Jevardat~de Fombelle, Jordan, Krone-Martins, Lanzafame, Löffler, Lorca, Marchal, Marrese, Moitinho, Montegriffo, Muinonen, Nuñez~Campos, Oreshina-Slezak, Osborne, Pancino, Pauwels, Recio-Blanco, Riello, Robin, Roegiers, Sarro, Siopis, Smith, Sozzetti, Utrilla, Weingrill, Zhao, Abbas, Άbrahám, Abreu~Aramburu, Ahmed, Akhmetov, Alessi, Almeida, Altavilla, Άlvarez, Anderson, Anglada~Varela, Antoja, Baig, Baines, Baker, Balaguer-Núñez, Balog, Barache, Barbieri, Barstow, Bartolomé, Bashi, Bassilana, Baudeau, Becciani, Bellazzini, Beordo, Bernet, Bertolotto, Bertone, Bianchi, Binnenfeld, Bland-Hawthorn, Boch, Boeche, Boix~Duran, Bombrun, Bossini, Bouquillon, Braine, Bramante, Breedt, Brouillet, Bucciarelli, Butkevich, Buzzi, Caballero, Cabezas, Caffau, Cancelliere, Cantat-Gaudin, Capilla~Guilarte, Carballo, Carnerero, Casamiquela, Casey, Castellani, Castro-Ginard, Cesare, Chamarthi, Charlot, Chaudet, Chiavassa, Chornay, Chosson, Chritin, Cooper, Cornez, Couanon, Cowell,
  Cristi-Cambiaso, Crosta, Crowley, Cruz~Reyes, Dafonte, Dal~Ponte, David, de~Laverny, De~March, De~Somma, de~Souza, de~Torres, del Peloso, Delbo, Delgado, Delisle, Denglos, Dharmawardena, Di~Giacomo, Diener, Distefano, Dolding, Dolgakov, Dsilva, El-Badry, Enke, Escribano, Esquej, Fabrizio, Faes, Faigler, Fatović, Fedorets, Fernandez~Centeno, Fernández-Hernández, Fernique, Fienga, Figueras, Filipello, Fouron, Gai, Gaillard, Galinier, Garcia-Serrano, Garofalo, Gerlach, Geyer, Giacobbe, Gilmore, Girona, Giuffrida, Gomboc, Gomez, González-Núñez, Gosset, Granvik, Gregori~Barrera, Grieger, Guerra, Gutiérrez-Sánchez, Harnqvist, Haywood, Helmi, Hidalgo, Hilger, Hobbs, Hottier, Huckle, Huijse, Hurtado~Moreno, Illingworth, Jorissen, Juaristi~Campillo, Juhasz, Kaczmarek, Kallimanis, Kervella, Khanna, Kόspál, Kostrzewa-Rutkowska, Kruszyńska, Lainey, Lambert, Lanza, Laporte, Latorre, Le~Campion, Lebreton, Lebzelter, Leccia, Leclerc, Lecoeur-Taibi, Lecoutre, Liao, Liberato, Licata, Lister, Liu, Lόpez-Miralles,
  Loup, Madarász, Mahy, Makan, Manche, Manick, Mann, Manteiga, Marcellino, Marchant, Marconi, Marín~Pina, Marinoni, Marshall, Martín~Lozano, Martin~Polo, Martín-Fleitas, Marton, Mas, Mascarenhas, Masip, Massalkhi, Mazeh, Meichsner, Merc, Messina, Mészáros, Millar, Mints, Mohamed, Mohandasan, Molina, Molinaro, Molnár, Monari, Monguiό, Montero, Monti, Moreira, Morris, Mowlavi, Mudimadugula, Muraveva, Murphy, Musella, Nagy, Nardetto, O’Brien, Ogden, Oliveira, Ordenovic, Orenstein, Ortiz~de Landaluce, Pagani, Pagano, Palacios~Calatayud, Palaversa, Palicio, Pallas-Quintela, Pawlak, Payne-Wardenaar, Pearson, Penttilä, Pérez-Couto, Perina, Phillips, Pinamonti, Pineau, Plachy, Plum, Poggio, Polidoro, Pourbaix, Prša, Pulone, Rainer, Raiteri, Ramos, Ramos-Lerate, Ratajczak, Re~Fiorentin, Reylé, Rimoldini, Rios~Diaz, Ripepi, Riva, Rix, Rixon, Robichon, Robin, Rowell, Ruz~Mieres, Rybicki, Sadowski, Sáez~Núñez, Sagristà~Sellés, Sairam, Saiz~Santos, Sanchez~Gimenez, Sanna, Santana-Ros, Sarasso,
  Schultheis, Sciacca, Ségransan, Serpell, Shahaf, Siebert, Siltala, Slezak, Smart, Snaith, Solano, Soler-Terricabras, Solitro, Souami, Spoto, Squillante, Steele, Steidelmüller, Stuhlinger, Szabados, Szilágyi, Taris, Taylor, Teixeira, Tepper-Garcia, Thuillot, Tolomei, Tonello, Torra, Torralba~Elipe, Trabucchi, Trentin, Tsantaki, Turon, Ulla, Unger, van Leeuwen, Vanel, Vecchiato, Dirk, Vicente, Villar, Voutsinas, Weiler, Wicker, Wyrzykowski, Yoldas, Zorec, Zucker, \& Župić}]{DR4-DPACP-203}
{Gaia Collaboration}, Jim\'enez-Arranz, O., Fouesneau, M., {et~al.} 2026{\natexlab{b}}, \aap

\bibitem[{{Gaia Collaboration} {et~al.}(2016){Gaia Collaboration}, {Prusti}, {de Bruijne}, {Brown}, {Vallenari}, {Babusiaux}, {Bailer-Jones}, {Bastian}, {Biermann}, {Evans}, {Eyer}, {Jansen}, {Jordi}, {Klioner}, {Lammers}, {Lindegren}, {Luri}, {Mignard}, {Milligan}, {Panem}, {Poinsignon}, {Pourbaix}, {Randich}, {Sarri}, {Sartoretti}, {Siddiqui}, {Soubiran}, {Valette}, {van Leeuwen}, {Walton}, {Aerts}, {Arenou}, {Cropper}, {Drimmel}, {H{\o}g}, {Katz}, {Lattanzi}, {O'Mullane}, {Grebel}, {Holland}, {Huc}, {Passot}, {Bramante}, {Cacciari}, {Casta{\~n}eda}, {Chaoul}, {Cheek}, {De Angeli}, {Fabricius}, {Guerra}, {Hern{\'a}ndez}, {Jean-Antoine-Piccolo}, {Masana}, {Messineo}, {Mowlavi}, {Nienartowicz}, {Ord{\'o}{\~n}ez-Blanco}, {Panuzzo}, {Portell}, {Richards}, {Riello}, {Seabroke}, {Tanga}, {Th{\'e}venin}, {Torra}, {Els}, {Gracia-Abril}, {Comoretto}, {Garcia-Reinaldos}, {Lock}, {Mercier}, {Altmann}, {Andrae}, {Astraatmadja}, {Bellas-Velidis}, {Benson}, {Berthier}, {Blomme}, {Busso}, {Carry}, {Cellino}, {Clementini},
  {Cowell}, {Creevey}, {Cuypers}, {Davidson}, {De Ridder}, {de Torres}, {Delchambre}, {Dell'Oro}, {Ducourant}, {Fr{\'e}mat}, {Garc{\'\i}a-Torres}, {Gosset}, {Halbwachs}, {Hambly}, {Harrison}, {Hauser}, {Hestroffer}, {Hodgkin}, {Huckle}, {Hutton}, {Jasniewicz}, {Jordan}, {Kontizas}, {Korn}, {Lanzafame}, {Manteiga}, {Moitinho}, {Muinonen}, {Osinde}, {Pancino}, {Pauwels}, {Petit}, {Recio-Blanco}, {Robin}, {Sarro}, {Siopis}, {Smith}, {Smith}, {Sozzetti}, {Thuillot}, {van Reeven}, {Viala}, {Abbas}, {Abreu Aramburu}, {Accart}, {Aguado}, {Allan}, {Allasia}, {Altavilla}, {{\'A}lvarez}, {Alves}, {Anderson}, {Andrei}, {Anglada Varela}, {Antiche}, {Antoja}, {Ant{\'o}n}, {Arcay}, {Atzei}, {Ayache}, {Bach}, {Baker}, {Balaguer-N{\'u}{\~n}ez}, {Barache}, {Barata}, {Barbier}, {Barblan}, {Baroni}, {Barrado y Navascu{\'e}s}, {Barros}, {Barstow}, {Becciani}, {Bellazzini}, {Bellei}, {Bello Garc{\'\i}a}, {Belokurov}, {Bendjoya}, {Berihuete}, {Bianchi}, {Bienaym{\'e}}, {Billebaud}, {Blagorodnova}, {Blanco-Cuaresma}, {Boch},
  {Bombrun}, {Borrachero}, {Bouquillon}, {Bourda}, {Bouy}, {Bragaglia}, {Breddels}, {Brouillet}, {Br{\"u}semeister}, {Bucciarelli}, {Budnik}, {Burgess}, {Burgon}, {Burlacu}, {Busonero}, {Buzzi}, {Caffau}, {Cambras}, {Campbell}, {Cancelliere}, {Cantat-Gaudin}, {Carlucci}, {Carrasco}, {Castellani}, {Charlot}, {Charnas}, {Charvet}, {Chassat}, {Chiavassa}, {Clotet}, {Cocozza}, {Collins}, {Collins}, {Costigan}, {Crifo}, {Cross}, {Crosta}, {Crowley}, {Dafonte}, {Damerdji}, {Dapergolas}, {David}, {David}, {De Cat}, {de Felice}, {de Laverny}, {De Luise}, {De March}, {de Martino}, {de Souza}, {Debosscher}, {del Pozo}, {Delbo}, {Delgado}, {Delgado}, {di Marco}, {Di Matteo}, {Diakite}, {Distefano}, {Dolding}, {Dos Anjos}, {Drazinos}, {Dur{\'a}n}, {Dzigan}, {Ecale}, {Edvardsson}, {Enke}, {Erdmann}, {Escolar}, {Espina}, {Evans}, {Eynard Bontemps}, {Fabre}, {Fabrizio}, {Faigler}, {Falc{\~a}o}, {Farr{\`a}s Casas}, {Faye}, {Federici}, {Fedorets}, {Fern{\'a}ndez-Hern{\'a}ndez}, {Fernique}, {Fienga}, {Figueras}, {Filippi},
  {Findeisen}, {Fonti}, {Fouesneau}, {Fraile}, {Fraser}, {Fuchs}, {Furnell}, {Gai}, {Galleti}, {Galluccio}, {Garabato}, {Garc{\'\i}a-Sedano}, {Gar{\'e}}, {Garofalo}, {Garralda}, {Gavras}, {Gerssen}, {Geyer}, {Gilmore}, {Girona}, {Giuffrida}, {Gomes}, {Gonz{\'a}lez-Marcos}, {Gonz{\'a}lez-N{\'u}{\~n}ez}, {Gonz{\'a}lez-Vidal}, {Granvik}, {Guerrier}, {Guillout}, {Guiraud}, {G{\'u}rpide}, {Guti{\'e}rrez-S{\'a}nchez}, {Guy}, {Haigron}, {Hatzidimitriou}, {Haywood}, {Heiter}, {Helmi}, {Hobbs}, {Hofmann}, {Holl}, {Holland}, {Hunt}, {Hypki}, {Icardi}, {Irwin}, {Jevardat de Fombelle}, {Jofr{\'e}}, {Jonker}, {Jorissen}, {Julbe}, {Karampelas}, {Kochoska}, {Kohley}, {Kolenberg}, {Kontizas}, {Koposov}, {Kordopatis}, {Koubsky}, {Kowalczyk}, {Krone-Martins}, {Kudryashova}, {Kull}, {Bachchan}, {Lacoste-Seris}, {Lanza}, {Lavigne}, {Le Poncin-Lafitte}, {Lebreton}, {Lebzelter}, {Leccia}, {Leclerc}, {Lecoeur-Taibi}, {Lemaitre}, {Lenhardt}, {Leroux}, {Liao}, {Licata}, {Lindstr{\o}m}, {Lister}, {Livanou}, {Lobel}, {L{\"o}ffler},
  {L{\'o}pez}, {Lopez-Lozano}, {Lorenz}, {Loureiro}, {MacDonald}, {Magalh{\~a}es Fernandes}, {Managau}, {Mann}, {Mantelet}, {Marchal}, {Marchant}, {Marconi}, {Marie}, {Marinoni}, {Marrese}, {Marschalk{\'o}}, {Marshall}, {Mart{\'\i}n-Fleitas}, {Martino}, {Mary}, {Matijevi{\v{c}}}, {Mazeh}, {McMillan}, {Messina}, {Mestre}, {Michalik}, {Millar}, {Miranda}, {Molina}, {Molinaro}, {Molinaro}, {Moln{\'a}r}, {Moniez}, {Montegriffo}, {Monteiro}, {Mor}, {Mora}, {Morbidelli}, {Morel}, {Morgenthaler}, {Morley}, {Morris}, {Mulone}, {Muraveva}, {Musella}, {Narbonne}, {Nelemans}, {Nicastro}, {Noval}, {Ord{\'e}novic}, {Ordieres-Mer{\'e}}, {Osborne}, {Pagani}, {Pagano}, {Pailler}, {Palacin}, {Palaversa}, {Parsons}, {Paulsen}, {Pecoraro}, {Pedrosa}, {Pentik{\"a}inen}, {Pereira}, {Pichon}, {Piersimoni}, {Pineau}, {Plachy}, {Plum}, {Poujoulet}, {Pr{\v{s}}a}, {Pulone}, {Ragaini}, {Rago}, {Rambaux}, {Ramos-Lerate}, {Ranalli}, {Rauw}, {Read}, {Regibo}, {Renk}, {Reyl{\'e}}, {Ribeiro}, {Rimoldini}, {Ripepi}, {Riva}, {Rixon},
  {Roelens}, {Romero-G{\'o}mez}, {Rowell}, {Royer}, {Rudolph}, {Ruiz-Dern}, {Sadowski}, {Sagrist{\`a} Sell{\'e}s}, {Sahlmann}, {Salgado}, {Salguero}, {Sarasso}, {Savietto}, {Schnorhk}, {Schultheis}, {Sciacca}, {Segol}, {Segovia}, {Segransan}, {Serpell}, {Shih}, {Smareglia}, {Smart}, {Smith}, {Solano}, {Solitro}, {Sordo}, {Soria Nieto}, {Souchay}, {Spagna}, {Spoto}, {Stampa}, {Steele}, {Steidelm{\"u}ller}, {Stephenson}, {Stoev}, {Suess}, {S{\"u}veges}, {Surdej}, {Szabados}, {Szegedi-Elek}, {Tapiador}, {Taris}, {Tauran}, {Taylor}, {Teixeira}, {Terrett}, {Tingley}, {Trager}, {Turon}, {Ulla}, {Utrilla}, {Valentini}, {van Elteren}, {Van Hemelryck}, {van Leeuwen}, {Varadi}, {Vecchiato}, {Veljanoski}, {Via}, {Vicente}, {Vogt}, {Voss}, {Votruba}, {Voutsinas}, {Walmsley}, {Weiler}, {Weingrill}, {Werner}, {Wevers}, {Whitehead}, {Wyrzykowski}, {Yoldas}, {{\v{Z}}erjal}, {Zucker}, {Zurbach}, {Zwitter}, {Alecu}, {Allen}, {Allende Prieto}, {Amorim}, {Anglada-Escud{\'e}}, {Arsenijevic}, {Azaz}, {Balm}, {Beck}, {Bernstein},
  {Bigot}, {Bijaoui}, {Blasco}, {Bonfigli}, {Bono}, {Boudreault}, {Bressan}, {Brown}, {Brunet}, {Bunclark}, {Buonanno}, {Butkevich}, {Carret}, {Carrion}, {Chemin}, {Ch{\'e}reau}, {Corcione}, {Darmigny}, {de Boer}, {de Teodoro}, {de Zeeuw}, {Delle Luche}, {Domingues}, {Dubath}, {Fodor}, {Fr{\'e}zouls}, {Fries}, {Fustes}, {Fyfe}, {Gallardo}, {Gallegos}, {Gardiol}, {Gebran}, {Gomboc}, {G{\'o}mez}, {Grux}, {Gueguen}, {Heyrovsky}, {Hoar}, {Iannicola}, {Isasi Parache}, {Janotto}, {Joliet}, {Jonckheere}, {Keil}, {Kim}, {Klagyivik}, {Klar}, {Knude}, {Kochukhov}, {Kolka}, {Kos}, {Kutka}, {Lainey}, {LeBouquin}, {Liu}, {Loreggia}, {Makarov}, {Marseille}, {Martayan}, {Martinez-Rubi}, {Massart}, {Meynadier}, {Mignot}, {Munari}, {Nguyen}, {Nordlander}, {Ocvirk}, {O'Flaherty}, {Olias Sanz}, {Ortiz}, {Osorio}, {Oszkiewicz}, {Ouzounis}, {Palmer}, {Park}, {Pasquato}, {Peltzer}, {Peralta}, {P{\'e}turaud}, {Pieniluoma}, {Pigozzi}, {Poels}, {Prat}, {Prod'homme}, {Raison}, {Rebordao}, {Risquez}, {Rocca-Volmerange}, {Rosen},
  {Ruiz-Fuertes}, {Russo}, {Sembay}, {Serraller Vizcaino}, {Short}, {Siebert}, {Silva}, {Sinachopoulos}, {Slezak}, {Soffel}, {Sosnowska}, {Strai{\v{z}}ys}, {ter Linden}, {Terrell}, {Theil}, {Tiede}, {Troisi}, {Tsalmantza}, {Tur}, {Vaccari}, {Vachier}, {Valles}, {Van Hamme}, {Veltz}, {Virtanen}, {Wallut}, {Wichmann}, {Wilkinson}, {Ziaeepour}, \& {Zschocke}}]{Prusti2016}
{Gaia Collaboration}, {Prusti}, T., {de Bruijne}, J.~H.~J., {et~al.} 2016, \aap, 595, A1

\bibitem[{{Gaia Collaboration} {et~al.}(2023){Gaia Collaboration}, {Vallenari}, {Brown}, {et~al.}}]{2023A&A...674A...1G}
{Gaia Collaboration}, {Vallenari}, A., {Brown}, A.~G.~A., {et~al.} 2023, \aap, 674, A1

\bibitem[{{Galluccio} {et~al.}(2026){Galluccio}, {Galinier}, \& {Delbo}}]{DR4-DPACP-271}
{Galluccio}, L., {Galinier}, M., \& {Delbo}, M. 2026, in prep.

\bibitem[{{Gustafsson} {et~al.}(2008){Gustafsson}, {Edvardsson}, {Eriksson}, {et~al.}}]{Gustafsson2008}
{Gustafsson}, B., {Edvardsson}, B., {Eriksson}, K., {et~al.} 2008, \aap, 486, 951

\bibitem[{{Hattori}(2025)}]{2025ApJ...980...90H}
{Hattori}, K. 2025, \apj, 980, 90

\bibitem[{{Heiter}(2026)}]{DR4-DPACP-245}
{Heiter}, U. 2026, in prep.

\bibitem[{Hodgkin {et~al.}(2021)Hodgkin, Harrison, Breedt, Wevers, Rixon, Delgado, Yoldas, Kostrzewa-Rutkowska, Wyrzykowski, van Leeuwen, Blagorodnova, Campbell, Eappachen, Fraser, Ihanec, Koposov, Kruszyńska, Marton, Rybicki, Brown, Burgess, Busso, Cowell, De~Angeli, Diener, Evans, Gilmore, Holland, Jonker, van Leeuwen, Mignard, Osborne, Portell, Prusti, Richards, Riello, Seabroke, Walton, Ábrahám, Altavilla, Baker, Bastian, O'Brien, de~Bruijne, Butterley, Carrasco, Castañeda, Clark, Clementini, Copperwheat, Cropper, Damljanovic, Davidson, Davis, Dennefeld, Dhillon, Dolding, Dominik, Esquej, Eyer, Fabricius, Fridman, Froebrich, Garralda, Gomboc, González-Vidal, Guerra, Hambly, Hardy, Holl, Hourihane, Japelj, Kann, Kiss, Knigge, Kolb, Komossa, Kóspál, Kovács, Kun, Leto, Lewis, Littlefair, Mahabal, Mundell, Nagy, Padeletti, Palaversa, Pigulski, Pretorius, van Reeven, Ribeiro, Roelens, Rowell, Schartel, Scholz, Schwope, Sipőcz, Smartt, Smith, Serraller, Steeghs, Sullivan, Szabados, Szegedi-Elek,
  Tisserand, Tomasella, van Velzen, Whitelock, Wilson, \& Young}]{hodgkin_harrison_breedt_wevers_rixon_delgado_yoldas_kostrzewa-rutkowska_wyrzykowski_van_leeuwen_et_al._2021}
Hodgkin, S.~T., Harrison, D.~L., Breedt, E., {et~al.} 2021, \aap, 652

\bibitem[{{Kingma} \& {Ba}(2014)}]{2014arXiv1412.6980K}
{Kingma}, D.~P. \& {Ba}, J. 2014, arXiv e-prints, arXiv:1412.6980

\bibitem[{{Korn} {et~al.}(2026)}]{DR4-DPACP-192}
{Korn}, A. {et~al.} 2026, in prep.

\bibitem[{{Laroche} \& {Speagle}(2025)}]{2025ApJ...979....5L}
{Laroche}, A. \& {Speagle}, J.~S. 2025, \apj, 979, 5

\bibitem[{{Li} {et~al.}(2024){Li}, {Wong}, {Hogg}, {Rix}, \& {Chandra}}]{2024ApJS..272....2L}
{Li}, J., {Wong}, K. W.~K., {Hogg}, D.~W., {Rix}, H.-W., \& {Chandra}, V. 2024, \apjs, 272, 2

\bibitem[{{Lindegren} {et~al.}(2026){Lindegren}, {Torra}, \& {Ramos-Lerate}}]{DR4-DPACP-207}
{Lindegren}, L., {Torra}, F., \& {Ramos-Lerate}, M. 2026, submitted

\bibitem[{{Magnier} {et~al.}(2020){Magnier}, {Schlafly}, {Finkbeiner}, {Tonry}, {Goldman}, {R{\"o}ser}, {Schilbach}, {Casertano}, {Chambers}, {Flewelling}, {Huber}, {Price}, {Sweeney}, {Waters}, {Denneau}, {Draper}, {Hodapp}, {Jedicke}, {Kaiser}, {Kudritzki}, {Metcalfe}, {Stubbs}, \& {Wainscoat}}]{Magnier2020}
{Magnier}, E.~A., {Schlafly}, E.~F., {Finkbeiner}, D.~P., {et~al.} 2020, \apjs, 251, 6

\bibitem[{{Malhotra} {et~al.}(2026){Malhotra}, {Weiler}, {Anders}, {Carrasco}, {Garcia-Moreno}, {Jordi}, {Blagorodnova}, {Castro-Ginard}, {Casta{\~n}eda}, {Boix}, \& {Luri}}]{2026arXiv260621420M}
{Malhotra}, S., {Weiler}, M., {Anders}, F., {et~al.} 2026, \aap, 714, A90

\bibitem[{{Martin} {et~al.}(2024){Martin}, {Starkenburg}, {Yuan}, {Fouesneau}, {Ardern-Arentsen}, {De Angeli}, {Gran}, {Montelius}, {Rusterucci}, {Andrae}, {Bellazzini}, {Montegriffo}, {Esselink}, {Zhang}, {Venn}, {Viswanathan}, {Aguado}, {Battaglia}, {Bayer}, {Bonifacio}, {Caffau}, {C{\^o}t{\'e}}, {Carlberg}, {Fabbro}, {Fern{\'a}ndez-Alvar}, {Gonz{\'a}lez Hern{\'a}ndez}, {Gonz{\'a}lez Rivera de La Vernhe}, {Hill}, {Ibata}, {Jablonka}, {Kordopatis}, {Lardo}, {McConnachie}, {Navarrete}, {Navarro}, {Recio-Blanco}, {S{\'a}nchez-Janssen}, {Sestito}, {Thomas}, {Vitali}, \& {Youakim}}]{2024A&A...692A.115M}
{Martin}, N.~F., {Starkenburg}, E., {Yuan}, Z., {et~al.} 2024, \aap, 692, A115

\bibitem[{{Montegriffo} {et~al.}(2023{\natexlab{a}}){Montegriffo}, {Bellazzini}, {De Angeli}, {et~al.}}]{2023A&A...674A..33M}
{Montegriffo}, P., {Bellazzini}, M., {De Angeli}, F., {et~al.} 2023{\natexlab{a}}, \aap, 674, A33

\bibitem[{{Montegriffo} {et~al.}(2023{\natexlab{b}}){Montegriffo}, {De Angeli}, {Andrae}, {Riello}, {Pancino}, {Sanna}, {Bellazzini}, {Evans}, {Carrasco}, {Sordo}, {Busso}, {Cacciari}, {Jordi}, {van Leeuwen}, {Vallenari}, {Altavilla}, {Barstow}, {Brown}, {Burgess}, {Castellani}, {Cowell}, {Davidson}, {De Luise}, {Delchambre}, {Diener}, {Fabricius}, {Fr{\'e}mat}, {Fouesneau}, {Gilmore}, {Giuffrida}, {Hambly}, {Harrison}, {Hidalgo}, {Hodgkin}, {Holland}, {Marinoni}, {Osborne}, {Pagani}, {Palaversa}, {Piersimoni}, {Pulone}, {Ragaini}, {Rainer}, {Richards}, {Rowell}, {Ruz-Mieres}, {Sarro}, {Walton}, \& {Yoldas}}]{2023A&A...674A...3M}
{Montegriffo}, P., {De Angeli}, F., {Andrae}, R., {et~al.} 2023{\natexlab{b}}, \aap, 674, A3

\bibitem[{{Montegriffo} {et~al.}(2026)}]{DR4-DPACP-287}
{Montegriffo}, P. {et~al.} 2026, in prep.

\bibitem[{{Palicio} {et~al.}(2026)}]{DR4-DPACP-265}
{Palicio}, P. {et~al.} 2026, in prep.

\bibitem[{{Pancino} {et~al.}(2012){Pancino}, {Altavilla}, {Marinoni}, {Cocozza}, {Carrasco}, {Bellazzini}, {Bragaglia}, {Federici}, {Rossetti}, {Cacciari}, \& et~al.}]{2012MNRAS.426.1767P}
{Pancino}, E., {Altavilla}, G., {Marinoni}, S., {et~al.} 2012, \mnras, 426, 1767

\bibitem[{{Pancino} {et~al.}(2022){Pancino}, {Marrese}, {Marinoni}, {Sanna}, {Turchi}, {Tsantaki}, {Rainer}, {Altavilla}, {Monelli}, \& {Monaco}}]{2022Pancino}
{Pancino}, E., {Marrese}, P.~M., {Marinoni}, S., {et~al.} 2022, \aap, 664, A109

\bibitem[{Pancino {et~al.}(2021)Pancino, Sanna, Altavilla, Marinoni, Rainer, Cocozza, Ragaini, Galleti, Bellazzini, Bragaglia, Tessicini, Voss, Carrasco, Jordi, Harrison, De Angeli, Evans, \& Fanari}]{Pancino2021}
Pancino, E., Sanna, N., Altavilla, G., {et~al.} 2021, \mnras, 503, 3660

\bibitem[{{Riello} {et~al.}(2018){Riello}, {De Angeli}, {Evans}, {Busso}, {Hambly}, {Davidson}, {Burgess}, {Montegriffo}, {Osborne}, {Kewley}, {Carrasco}, {Fabricius}, {Jordi}, {Cacciari}, {van Leeuwen}, \& {Holland}}]{Riello2018}
{Riello}, M., {De Angeli}, F., {Evans}, D.~W., {et~al.} 2018, \aap, 616, A3

\bibitem[{{Riello} {et~al.}(2021){Riello}, {De Angeli}, {Evans}, {Montegriffo}, {Carrasco}, {Busso}, {Palaversa}, {Burgess}, {Diener}, {Davidson}, {Rowell}, {Fabricius}, {Jordi}, {Bellazzini}, {Pancino}, {Harrison}, {Cacciari}, {van Leeuwen}, {Hambly}, {Hodgkin}, {Osborne}, {Altavilla}, {Barstow}, {Brown}, {Castellani}, {Cowell}, {De Luise}, {Gilmore}, {Giuffrida}, {Hidalgo}, {Holland}, {Marinoni}, {Pagani}, {Piersimoni}, {Pulone}, {Ragaini}, {Rainer}, {Richards}, {Sanna}, {Walton}, {Weiler}, \& {Yoldas}}]{Riello2021}
{Riello}, M., {De Angeli}, F., {Evans}, D.~W., {et~al.} 2021, \aap, 649, A3

\bibitem[{{Ripepi} {et~al.}(2026){Ripepi}, {Molinaro}, {Clementini}, {Leccia}, {Marconi}, {Garofalo}, {Moln{\'a}r}, {Musella}, {Plachy}, {Sartoretti}, {Szabados}, {Trentin}, {Audard}, {Chaudet}, {Chornay}, {Holl}, {Jevardat de Fombelle}, {Mowlavi}, {Nienartowicz}, {Rimoldini}, {Garc{\'i}a-Lario}, {Gavras}, {Evans}, {Riello}, \& {Eyer}}]{DR4-DPACP-275}
{Ripepi}, V., {Molinaro}, S., {Clementini}, G., {et~al.} 2026, \aap, submitted

\bibitem[{{Rix} {et~al.}(2022){Rix}, {Chandra}, {Andrae}, {Price-Whelan}, {Weinberg}, {Conroy}, {Fouesneau}, {Hogg}, {De Angeli}, {Naidu}, {Xiang}, \& {Ruz-Mieres}}]{2022ApJ...941...45R}
{Rix}, H.-W., {Chandra}, V., {Andrae}, R., {et~al.} 2022, \apj, 941, 45

\bibitem[{{Ruz-Mieres} {et~al.}(2026){Ruz-Mieres}, {De Angeli}, {Montegriffo}, {Palaversa}, \& {Evans}}]{RuzMieres2026}
{Ruz-Mieres}, D., {De Angeli}, F., {Montegriffo}, P., {Palaversa}, L., \& {Evans}, D.~W. 2026, \rasti

\bibitem[{{Rykoff} {et~al.}(2023){Rykoff}, {Tucker}, {Burke}, {Allam}, {Bechtol}, {Bernstein}, {Brout}, {Gruendl}, {Lasker}, {Smith}, {Wester}, {Yanny}, {Abbott}, {Aguena}, {Alves}, {Andrade-Oliveira}, {Annis}, {Bacon}, {Bertin}, {Brooks}, {Carnero Rosell}, {Carretero}, {Castander}, {Choi}, {da Costa}, {Pereira}, {Davis}, {De Vicente}, {Diehl}, {Doel}, {Drlica-Wagner}, {Everett}, {Ferrero}, {Frieman}, {Garc{\'\i}a-Bellido}, {Giannini}, {Gruen}, {Gutierrez}, {Hinton}, {Hollowood}, {James}, {Kuehn}, {Lahav}, {Marshall}, {Mena-Fern{\'a}ndez}, {Menanteau}, {Myles}, {Nord}, {Ogando}, {Palmese}, {Pieres}, {Plazas Malag{\'o}n}, {Raveri}, {Rodgr{\'\i}guez-Monroy}, {Sanchez}, {Santiago}, {Schubnell}, {Sevilla-Noarbe}, {Smith}, {Soares-Santos}, {Suchyta}, {Swanson}, {Varga}, {Vincenzi}, {Walker}, {Weaverdyck}, \& {Wiseman}}]{DESY6}
{Rykoff}, E.~S., {Tucker}, D.~L., {Burke}, D.~L., {et~al.} 2023, arXiv e-prints, arXiv:2305.01695

\bibitem[{Thanjavur {et~al.}(2021)Thanjavur, Ivezi\'{c}, Allam, Tucker, Smith, \& Gwyn}]{2021Than}
Thanjavur, K., Ivezi\'{c}, {\v{Z}}., Allam, S.~S., {et~al.} 2021, MNRAS, 505, 5941

\bibitem[{{Weiler} {et~al.}(2023){Weiler}, {Carrasco}, {Fabricius}, \& {Jordi}}]{2023A&A...671A..52W}
{Weiler}, M., {Carrasco}, J.~M., {Fabricius}, C., \& {Jordi}, C. 2023, \aap, 671, A52

\bibitem[{{Yamaguchi} {et~al.}(2024){Yamaguchi}, {El-Badry}, {Rees}, {Shahaf}, {Mazeh}, \& {Andrae}}]{2024PASP..136h4202Y}
{Yamaguchi}, N., {El-Badry}, K., {Rees}, N.~R., {et~al.} 2024, \pasp, 136, 084202

\bibitem[{{Zhang} {et~al.}(2023){Zhang}, {Green}, \& {Rix}}]{2023MNRAS.524.1855Z}
{Zhang}, X., {Green}, G.~M., \& {Rix}, H.-W. 2023, \mnras, 524, 1855

\end{thebibliography}

\begin{appendix} 
\nolinenumbers

\section{List of acronyms}\label{app:acronyms}
Table~\ref{tab:acronyms} lists the acronyms used in this paper.
\begin{table}[ht]
\caption{Acronyms used in this paper, with their definitions and first-use locations.}
\label{tab:acronyms}
\centering
\small
\begin{tabular}{lll}
\hline\hline
Acronym & Definition & First use \\
\hline
AF & Astrometric Field & Sect.~2.1 \\
BP/RP & Blue/Red Photometer & throughout \\
CMD & Colour--Magnitude Diagram & Sect.~2.1 \\
DR3/DR4/DR5 & Gaia Data Release 3/4/5 & throughout \\
FoV & Field of View & Sect.~2 \\
FWHM & Full Width at Half Maximum & Appendix~C \\
LSF & Line-Spread Function & Sect.~2 \\
LSQ & Least Squares & Sect.~2.2 \\
OBMT & On Board Mission Timeline & Sect.~2.1 \\
OBMT-Rev & OBMT in spacecraft revolutions & Sect.~2.1 \\
PWL & Pseudo-Wavelength & Sect.~1 \\
QR & (Householder) QR decomposition & Sect.~2.3 \\
RUWE & Renormalised Unit Weight Error & Sect.~2.1 \\
SM & Star Mapper & Sect.~2.1 \\
TDI & Time-Delayed Integration & Sect.~4.5 \\
XP & BP/RP spectroscopic instrument & throughout \\
\hline
\end{tabular}
\end{table}

\section{Mean spectra and epoch spectra share the same pseudo-wavelength system}\label{appendix:epoch-and-mean-instrument-have-same-pseudowavelengths}

The transformation between the mean instrument and individual epoch spectra as given by Eq.~\ref{eq:intcal} implies a linear mapping. This is defined by the $a_{ij}$ matrix, which, as a matrix operation, can rotate, shear and stretch the mean spectrum $\vec{h}$. Moreover, in the most general case, such a linear map can transform between two different vector spaces, i.e., the pseudo-wavelength systems would be different between the mean instrument system and every epoch spectrum, i.e.\ we would have $f(u)$ and $h(v)$ where $u\neq v$. In this appendix, we demonstrate that this is \textit{not} the case and that there is only a single pseudo-wavelength system (i.e.\ $u=v$).

\texttt{Gaia DR4 5850593970891000576} (also known as HIP 66948 and TYC 9016-132-1) is a hot, luminous (\gband = 9.536) early-type star (O or early B) with strong emission lines that are clearly visible in epoch \xp spectra. If every calibration unit had its own pseudo-wavelength system, the emission features would \textit{not} coincide. However, as is evident from Fig.~\ref{fig:epoch:offset:example}, the emission features, while having different flux scales due to the different calibration units, have the same pseudo-wavelength positions (except for the small corrections described in Sect.~\ref{sect:pseudo-wavelength-calibration}).

This means that the dispersion relation mapping from physical wavelength to pseudo-wavelength derived in \citet{DR4-DPACP-287} is not only applicable to the mean \xp instrument, but also to all epoch \xp spectra. In fact, this is employed by the investigations of Solar system objects \citep{DR4-DPACP-271}.

\section{Definition of \xp basis functions}
\label{appendix:definition-XP-bases}

While in \gdr{3} Gauss-Hermite functions were used as bases for the mean spectra representation, in \gdr{4} B-splines were adopted. Since B-splines are localised basis functions, they allow for more control at locations where higher flexibility is needed. 

Table \ref{tab:bprp_knots}  provides the list of knots used in the B-spline definition of the mean spectra in the source update step. For both BP and RP, a few more knots outside the range $[0, 60]$ were required for the estimation of the \aij coefficients during the instrument update, however the corresponding coefficients are trimmed from the published arrays.

The knot sequences for the B-spline representation of \xp spectra were tailored to balance modelling accuracy against parameter efficiency. For BP, internal knots within the central pseudo-wavelength (PWL) range ($\approx 10$ to $52$) were distributed dynamically according to the cumulative distribution of the empirical LSF full width at half maximum (FWHM). In the wings outside this core region, knot density was reduced to constrain the number of free parameters, yielding a model with 51 coefficients. Conversely, because the RP instrument exhibits a more uniform LSF FWHM along its dispersion axis, its internal knots were spaced uniformly across the central PWL range ($8.8$ to $54.8$), resulting in a 55-coefficient model.

\begin{table}[ht]
\caption{Knot sequences (pseudo-wavelength) for the B-spline representation of BP and RP mean spectra.}
\label{tab:bprp_knots}
\centering
\setlength{\tabcolsep}{6pt}
\begin{tabular}{rr | rr | rr}
\hline\hline
BP & RP & BP & RP & BP & RP \\
\hline
0.000 & 0.000 & 25.773 & 22.800 & 45.360 & 41.800 \\
2.000 & 2.000 & 26.833 & 23.800 & 46.371 & 42.800 \\
4.000 & 4.000 & 27.889 & 24.800 & 47.381 & 43.800 \\
6.000 & 6.000 & 28.939 & 25.800 & 48.390 & 44.800 \\
8.000 & 7.400 & 29.986 & 26.800 & 49.398 & 45.800 \\
10.100 & 8.800 & 31.028 & 27.800 & 50.404 & 46.800 \\
11.200 & 9.800 & 32.068 & 28.800 & 51.410 & 47.800 \\
12.300 & 10.800 & 33.104 & 29.800 & 52.495 & 48.800 \\
13.450 & 11.800 & 34.137 & 30.800 & 53.871 & 49.800 \\
14.658 & 12.800 & 35.167 & 31.800 & 55.247 & 50.800 \\
15.838 & 13.800 & 36.195 & 32.800 & 56.624 & 51.800 \\
16.995 & 14.800 & 37.220 & 33.800 & 58.000 & 52.800 \\
18.133 & 15.800 & 38.244 & 34.800 & 60.000 & 53.800 \\
19.256 & 16.800 & 39.265 & 35.800 & & 54.800 \\
20.366 & 17.800 & 40.285 & 36.800 & & 56.000 \\
21.464 & 18.800 & 41.303 & 37.800 & & 58.000 \\
22.553 & 19.800 & 42.320 & 38.800 & & 60.000 \\
23.633 & 20.800 & 43.334 & 39.800 & & \\
24.706 & 21.800 & 44.348 & 40.800 & & \\
\hline
\end{tabular}
\end{table}

Following the same approach adopted for \gdr{3} \citep{2023A&A...674A...2D}, the set of bases was optimised to improve the efficiency of the representation. The mean spectra of a subset of calibrators were used to find the orthogonal matrix that defines the rotation of the standard bases required to ensure that most of the information is contained in the coefficients of bases with the lowest indices. This also opens the possibility to apply different truncation strategies, e.g. dropping coefficients of bases with high indices that are sometimes poorly constrained by noisy data.

\begin{figure}
    \centering
    \includegraphics[width=0.9\linewidth]{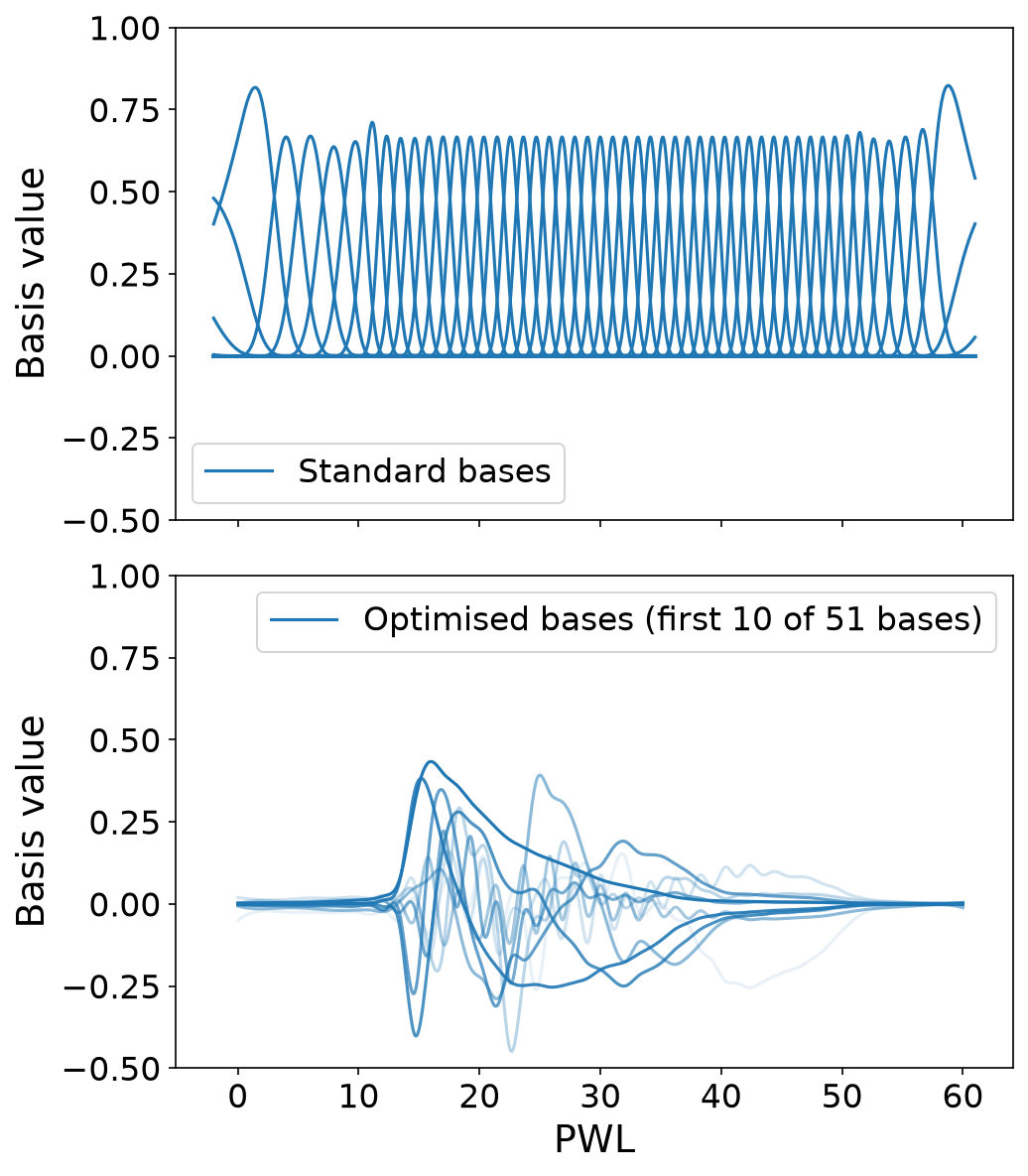}
    \caption{BP bases used for the mean spectra representation: the top panel shows the canonical bases used throughout the internal calibration process, the bottom panel shows instead the first few optimised bases used in the generation of mean spectra for \gdr{4}.}
    \label{fig:bases}
\end{figure}

Figure~\ref{fig:bases} shows the standard B-spline bases in the top panel and the first few bases in the optimised BP sets of bases in the bottom panel. Darker shades are used for bases with lower indices. The first optimised bases, being tailored to the actual spectra, reproduce the average spectrum and exhibit the imprint of the transmission curve. Higher order bases become increasingly complex with narrower wavy structures required to fit the sharpest features in the spectra.

\section{Fitting epoch spectra with \gaiaxpy}
\label{appendix:epoch-spectra-GaiaXPy}

When working with epoch spectra, models are needed as explained in Sect.~\ref{sect:how-to-use-epoch-spectra}. Since every epoch spectrum comes with its own pseudo-wavelength sampling and pseudo-flux scale, it is difficult to apply standard machine-learning algorithms. Forward modelling is the recommended approach.

When fitting epoch spectra for a source, we need to evaluate the $a_{ij}$ matrices for BP and RP for each individual epoch spectrum. \gaiaxpy provides the functionality for doing this for many epoch spectra in bulk:
\begin{verbatim}
from gaiaxpy.xp_epoch_spectra import (
    evaluate_aij, 
    evaluate_design, 
    load_calibration_libraries)

# Load aij calibrations
calibrations = load_calibration_libraries(
    "path/to/calibrations.h5"
    )
# Evaluate aij matrices for given epoch spectra
aijs = evaluate_aij(
     "EPOCH_SPECTRUM_XP.ecsv.gz", 
     calibrations, 
     full=True
    ) 
# Compute design matrices for predictions
epochs = evaluate_design(aijs)
\end{verbatim}
where \texttt{aijs} is a pandas DataFrame that contains the \texttt{source\_id}, \texttt{transit\_id}, the $a_{ij}$ matrices for BP and RP, as well as the neighbourhood pseudo-wavelength sampling of BP and RP required for evaluating the model such that the model matches the $a_{ij}$ format. Note that while the neighbourhood pseudo-wavelength sampling always has 167 pixels for both BP and RP, the actual pseudo-wavelength values are different from epoch to epoch. The placeholder \texttt{path/to/calibrations.h5} should point to the location of the calibrations file, which can be downloaded from the ESA \gaia Cosmos webpages at \href{https://www.cosmos.esa.int/web/gaia/gaiaxpy}{https://www.cosmos.esa.int/web/gaia/gaiaxpy} where it is listed as ``Auxiliary file with PhotPipe calibrations''. Furthermore, \texttt{epochs} is another pandas DataFrame that contains the \xp design matrices.

\begin{figure}
\begin{center}
\centerline{
\includegraphics[width=\columnwidth]{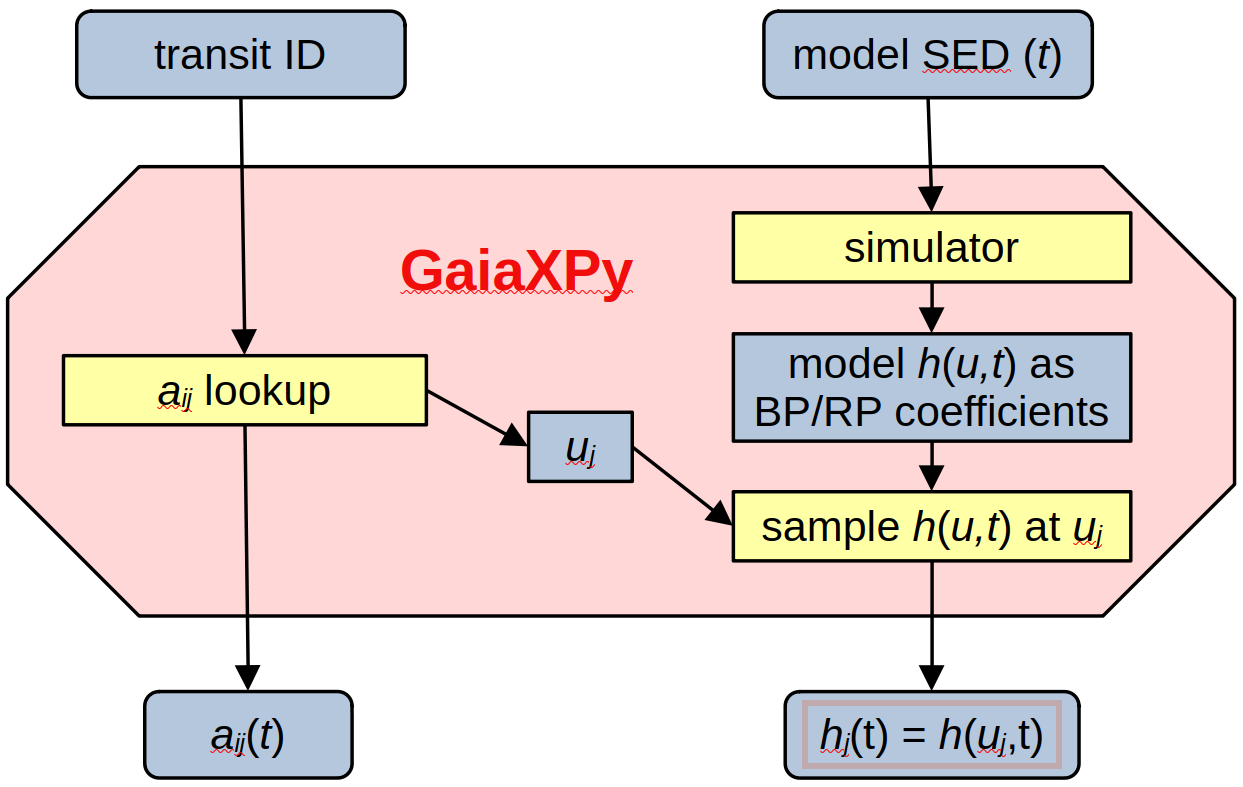}}
\caption{Workflow of modelling epoch \xp spectra. Starting from a transit ID, we can look up the $a_{ij}$ matrix and its pseudo-wavelengths $u_j$. Taking a time-dependent model SED, we can simulate it in order to obtain the model spectrum $h(u)$ in the format of \xp coefficients. This model $h(u)$ can then be sampled at the pseudo-wavelengths $u_j$ requested by the $a_{ij}$. All those functionalities are provided by \gaiaxpy.}
\label{fig:GaiaXPy-workflow}
\end{center}
\end{figure}

If we have an epoch spectrum with index \texttt{e} and a model coefficient vector \texttt{model}, we can make predictions of, say, BP as follows:
\begin{verbatim}
bp_pred = numpy.einsum(
              "ij,jk,k", 
              aijs["bp_a_ij"].iloc[e], 
              epochs["bp_design"].iloc[e], 
              model
          )
\end{verbatim}
If we use \gaiaxpy's simulator tool, the models will automatically come as \xp coefficients. If we use an ad-hoc model spectrum, we either need to define it as coefficients or interpolate it to the sampling required by the $a_{ij}$ as given by \texttt{epochs['bp\_pwl\_neighbour'].iloc[e]}. The $\chi^2$ for fitting the epoch spectra can then easily be computed in bulk:
\begin{verbatim}
# bp_fluxes, bp_errors: flux and 
# flux_error of the BP EpochSpectrum
valid = (~outlier_mask &
        numpy.isfinite(bp_pred) &
        (bp_errors > 0))
residuals = ((bp_fluxes[valid] - bp_pred[valid])
            / bp_errors[valid])
chi2 = numpy.sum(residuals**2)
\end{verbatim}
And the same for RP. The workflow of this is sketched in Fig.~\ref{fig:GaiaXPy-workflow}.

Note that neither the $a_{ij}$ matrices nor the design matrices change during the fitting process, because they only depend on the properties of the observed epoch spectra but not on the model or its fit parameters. Consequently, all the aforementioned operations only need to be done once when ``preparing'' the data before the fit.

\section{Externally calibrating epoch spectra with \gaiaxpy}
\label{appendix:epoch-calibration-GaiaXPy}

Epoch spectra are only partially calibrated, and each comes with its own pseudo-wavelength sampling (see Sect. \ref{sect:epoch-spectra}). To obtain externally calibrated epoch spectra in physical units, as in the bottom panel of Fig.~\ref{fig:alert}, we can describe each epoch by coefficients in the basis of the mean spectra and pass them to \gaiaxpy's \texttt{calibrate}, exactly as done for mean spectra.
A single transit, with 60 flux samples per photometer, constrains these coefficients poorly (see Sect. \ref{sect:why-epoch-spectra-are-not-calibrated}). A possible solution is to fit the coefficients $\mathbf{c}$ of epoch $k$ to all transits $e$ of the source. In this example we have chosen to weight each transit by its distance in time from epoch $k$ and to allow for a free flux scale $s_e$ per transit. The weights keep the result local in time. The scales let the source brighten or fade between transits without blurring the spectral shape: the neighbouring transits constrain the shape, while epoch $k$ itself, with $s_k = 1$, sets the flux level. For each photometer we minimise
\begin{equation}
\chi^2_k = \sum_e w_{ke}\,
\big\lVert \mathbf{f}_e - s_e\,\mathbf{M}_e\,\mathbf{c} \big\rVert^2_{\mathbf{W}_e} ,
\quad
w_{ke} = \mathrm{e}^{-(t_e - t_k)^2/2\tau^2} ,
\end{equation}
where $\mathbf{f}_e$ are the flux samples of transit $e$ and $\mathbf{W}_e$ the diagonal matrix of their inverse variances, which is zero for masked samples. $\mathbf{M}_e$ is the product of the transit's $a_{ij}$ matrix and design matrix, $t_e$ its observation time, and $\tau$ the width of the chosen time window. Since $\chi^2_k$ is quadratic in $\mathbf{c}$ for fixed scales, and in each $s_e$ for fixed $\mathbf{c}$, we alternate between the two least-squares solutions
\begin{align}
\mathbf{c} &= \Big(\sum_e w_{ke}\, s_e^2\, \mathbf{N}_e\Big)^{-1} \sum_e w_{ke}\, s_e\, \mathbf{b}_e , \\
s_{e} &= \mathbf{b}_e^{\mathsf{T}} \mathbf{c} \,/\, \mathbf{c}^{\mathsf{T}} \mathbf{N}_e\, \mathbf{c} \qquad (s_k = 1) ,
\end{align}
with $\mathbf{N}_e = \mathbf{M}_e^{\mathsf{T}} \mathbf{W}_e \mathbf{M}_e$ and $\mathbf{b}_e = \mathbf{M}_e^{\mathsf{T}} \mathbf{W}_e \mathbf{f}_e$. These two arrays are all that is needed from each transit, and they are computed once. \gaiaxpy's \texttt{EpochScaledBasesModel} fits a single shape with free per-epoch scales to all transits; the fit here is instead local in time, giving one coefficient vector per epoch. Because the design matrices from \texttt{evaluate\_design} are those of the \gdr{4} mean-spectrum basis, these vectors can be passed directly to \texttt{calibrate}. 

The data are prepared as in Appendix~\ref{appendix:epoch-spectra-GaiaXPy}. With \texttt{recover\_non\_nominal=True}, non-nominal 1D gated transits that have no calibration of their own use the corresponding 2D calibration:
\begin{verbatim}
import numpy as np
import pandas as pd
from gaiaxpy.xp_epoch_spectra import (
    evaluate_aij,
    evaluate_design,
    load_calibration_libraries)

calibrations = load_calibration_libraries(
    "path/to/calibrations.h5")
epochs = evaluate_design(evaluate_aij(
    "EPOCH_SPECTRUM_XP.ecsv.gz", calibrations,
    full=True, recover_non_nominal=True))
\end{verbatim}
The following function computes $\mathbf{N}_e$ and $\mathbf{b}_e$ for one photometer. It skips transits without a calibration and transits with all samples masked, and returns the row of each transit in \texttt{epochs}, so that the BP and RP spectra of the same transit can be matched later:
\begin{verbatim}
def normal_equations(epochs, xp):
    rows, t, N, b = [], [], [], []
    for r, e in epochs.iterrows():
        a = e[xp + "_a_ij"]
        D = e[xp + "_design"]
        if a is None or D is None:
            continue  # no calibration
        M = a @ D
        f = e[xp + "_flux"]
        w = e[xp + "_flux_error"] ** -2.0
        m = e[xp + "_masked_samples"]
        if np.all(pd.notna(m)):
            w[np.atleast_1d(m).astype(int)] = 0
        ok = np.isfinite(f * w) & (w > 0)
        if not ok.any():
            continue  # all samples masked
        M, f, w = M[ok], f[ok], w[ok]
        rows.append(r)
        t.append(e[xp + "_obs_time"])
        N.append(M.T @ (w[:, None] * M))
        b.append(M.T @ (w * f))
    return (rows, np.array(t),
            np.array(N), np.array(b))
\end{verbatim}
The fit of epoch \texttt{k} then alternates the two steps above. $\chi^2$ is bilinear in $\mathbf{c}$ and the $s_e$, so we alternate between the two linear solutions until both stop changing. The normal matrix is scaled to unit diagonal before it is inverted, because the coefficients span several orders of magnitude. Its inverse \texttt{C} is the covariance of the coefficients for the final scales:
\begin{verbatim}
def inverse(A):
    d = 1 / np.sqrt(np.diag(A))
    S = np.outer(d, d)
    return np.linalg.inv(A * S) * S

def pooled_fit(t, N, b, k, tau=30.0,
               n_iter=100):
    w = np.exp(-0.5 * ((t - t[k]) / tau) ** 2)
    s = np.ones(len(t))
    for _ in range(n_iter):
        A = np.tensordot(w * s**2, N, 1)
        C = inverse(A)
        c = C @ ((w * s) @ b)
        cNc = np.einsum("i,eij,j->e", c, N, c)
        s = np.clip(b @ c / cNc, 0, None)
        s[k] = 1.0
    return c, C

fit = {}
for xp in ("bp", "rp"):
    rows, t, N, b = normal_equations(
        epochs, xp)
    res = [pooled_fit(t, N, b, k)
           for k in range(len(t))]
    names = ["coefficients",
             "coefficient_covariances"]
    fit[xp] = pd.DataFrame(res, rows, names)
    fit[xp]["n_parameters"] = N.shape[1]
    fit[xp]["standard_deviation"] = 1.0
\end{verbatim}
The coefficients and their covariances are then externally calibrated like those of mean spectra. We put the \texttt{transit\_id} in place of the \texttt{source\_id} to label each epoch:
\begin{verbatim}
from gaiaxpy import calibrate

both = fit["bp"].index.intersection(
    fit["rp"].index)
coeffs = pd.DataFrame(
    {"source_id": epochs["transit_id"][both]})
for xp in ("bp", "rp"):
    coeffs = coeffs.join(
        fit[xp].loc[both].add_prefix(xp + "_"))
wl = np.linspace(336, 1020, 200)  # nm
spectra, wavelengths = calibrate(
    coeffs, sampling=wl,
    truncation=False, save_file=False)
\end{verbatim}
Each row of \texttt{spectra} then holds the flux and flux error of one transit with both BP and RP, at the wavelengths \texttt{wavelengths} (in nm).

\gaia\ observes a source in visits of one or two transits a few hours apart, separated by weeks. $\tau$ must span several visits. For \texttt{Gaia18cji} we used $\tau = 30$\,d: windows of a few days give noisy spectra, while values between 15 and 60\,d give similar results. Changes of the spectral shape on time-scales shorter than $\tau$ are smoothed, whereas changes of the overall flux are followed transit by transit through the scales. The covariances do not include the uncertainty of the scales, and neighbouring epochs share transits, so their errors are correlated. A hundred iterations were enough for \texttt{Gaia18cji}: the spectra differ from a joint Gauss--Newton solution for $\mathbf{c}$ and the scales by less than 0.2\% of their peak. For a periodic source, $t_e - t_k$ can be replaced by the phase difference, wrapped into $[-0.5, 0.5)$, to give spectra as a function of phase. For Fig.~\ref{fig:alert} we also masked isolated spikes, by adding them to the masked samples before computing $\mathbf{N}_e$ and $\mathbf{b}_e$, and we left out five epochs whose shape differed strongly from that of their neighbours.

\section{Quantification of \xp wiggliness}
\label{appendix:XP-wiggliness}

In this appendix, we develop a procedure to quantify the ``wiggliness'' of XP spectra. This measure of wiggliness is merely for illustrative purposes and we do \emph{not} suggest or endorse this as any form of ``standard quality metric''.

\subsection{Definition}

Intuitively, we understand ``wiggliness'' as the deviation from a smooth spectrum. Therefore, we first apply a linear smoothing filter $F$ to a given spectrum $\vec s$ to obtain a smoothed spectrum:
\begin{equation}
\vec s_\textrm{smooth} = F\cdot\vec s
\end{equation}
We then define the ``wiggliness'' as the squared-absolute value of the difference between the actual spectrum and the smoothed spectrum:
\begin{equation}
\textrm{wiggliness} = \|\vec s - \vec s_\textrm{smooth}\|^2 = \vec s^T\cdot(I-F)^T\cdot(I-F)\cdot\vec s
\end{equation}
Given the design matrix $D$ and the XP coefficient vector $\vec c$, we can use $\vec s=D\cdot\vec c$ to rewrite:
\begin{equation}\label{eq:definition-wiggliness}
\textrm{wiggliness} = \vec c^T\cdot W\cdot\vec c
\end{equation}
where 
\begin{equation}
W = D^T\cdot(I-F)^T\cdot(I-F)\cdot D
\end{equation}
denotes the $K\times K$ ``wiggliness matrix''. In order to make the wiggliness comparable for different sources, one may have to normalise the coefficient vectors for Eq.~\ref{eq:definition-wiggliness}.

\subsection{LOWESS filter}

\begin{figure}
\begin{center}
\centerline{
\includegraphics[width=\columnwidth]{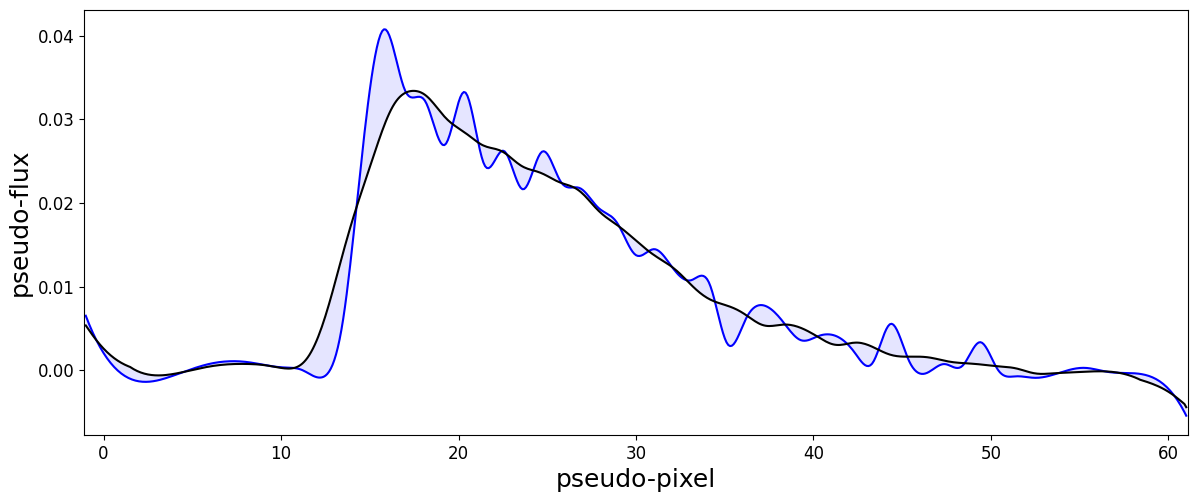}}
\caption{Illustration of LOWESS smoothing (black line) of an internal BP spectrum (blue line) for window size 25 (i.e.\ 2.5 pixels with factor 10 oversampling). The smoothing is poor around the sharp cutoff.}
\label{fig:lowess-example}
\end{center}
\end{figure}

We can choose different linear filters $F$, each one resulting in a different ``flavour'' of ``wiggliness''. Here, we consider LOWESS (LOcally WEighted Scatterplot Smoothing) regression as smoothing filter:
\begin{algorithm}[h!]
\caption{LOWESS regression}\label{algorithm:lowess}
\begin{algorithmic}
\State Choose window size $w\geq 1$.
\State Choose polynomial order $O\geq 1$.
\For{pixel index $p=1,2,3,4,\ldots$}
\State Take $w$ pixels left of $p$ and $w$ pixels right of $p$. Ignore $p$ itself.
\State Fit polynomial of order $O$ to taken pixels (which do not include $p$).
\State Evaluate best-fit polynomial at pixel $p$.
\EndFor
\end{algorithmic}
\end{algorithm}
In practice, one usually chooses a low polynomial order. We choose $O=1$, i.e., we fit a straight line. Figure~\ref{fig:lowess-example} shows an example of using LOWESS regression to smooth a BP spectrum. This example uses a window size of 2.5 pixels for the smoothing, which is the value we adopt throughout this work. We repeat again that we do \emph{not} suggest or endorse this as any form of ``standard quality metric''.

\section{Efficient usage of \xp covariance matrices in Python}
\label{appendix:using-XP-covariance-matrices}

\fbox{\parbox{\dimexpr\columnwidth-2\fboxsep-2\fboxrule}{\textbf{Warning:} Before inverting any \xp covariance matrix (e.g. in Eq.~\ref{eq:def-signal-to-noise-ratio}), check its condition number / determinant; a non-negligible fraction are (numerically) singular, typically for high-wiggliness sources. See \citet{DR4-DPACP-215}.}}

In this appendix, we show how one can use \xp covariance matrices efficiently within a $\chi^2$ evaluation. We illustrate this using Python and \texttt{tensorflow}. However, we warn the user that there are some singular covariance matrices \citep{DR4-DPACP-215}.

The first critical step is to compute the Cholesky decompositions, $C=L\cdot L^T$, for all covariance matrices in the sample at hand. We can then compute
\begin{equation}
\chi^2 
= \vec r^T\cdot C^{-1}\cdot\vec r 
= \vec r^T\cdot \left(L\cdot L^T\right)^{-1}\cdot\vec r
= \vec r^T\cdot L^{-T}\cdot L^{-1}\cdot\vec r
\end{equation}
\begin{equation}\label{eq:chi2-with-cholesky}
\phantom{\chi^2}
= \|L^{-1}\cdot\vec r\|^2
\end{equation}
Using the Cholesky decomposition is computationally more efficient. It is also more resistant to numerical instabilities, which may show up e.g.\ as negative $\chi^2$ values. Note that in Eq.~\ref{eq:chi2-with-cholesky} $\|L^{-1}\cdot\vec r\|\geq 0$ such that negative $\chi^2$ are impossible.

Pre-computing these Cholesky decompositions and inverting the triangular matrices can be done once and is usually not the bottleneck. It can thus be done ``lazily'', e.g., using \texttt{scipy}. Let us assume that we are given \texttt{n\_train} covariance matrices, each of shape $K\times K$ as an $N\times K\times K$ numpy array. Then we can do:
\begin{verbatim}
Linvs = np.empty([n_train,K,K], dtype=np.float32)
for n in range(n_train):
    # Cholesky decomposition
    L = scipy.linalg.cholesky(covariances[n], 
                              lower=True)
    # Invert exploiting triangularity.
    Linvs[n] = scipy.linalg.solve_triangular(L, 
                np.identity(K), lower=True)
# Convert from numpy array to tensor
Linvs = tf.convert_to_tensor(Linvs)
\end{verbatim}
Note that \texttt{jax} offers Cholesky decompositions in batches that are not only computationally more efficient but also numerically more stable than \texttt{numpy}.

The second critical step is to evaluate the $\chi^2$ by exploiting the computationally highly efficient Einstein summation that is provided by various modules (e.g.\ \texttt{numpy}, \texttt{scipy}, \texttt{tensorflow}, \texttt{jax} all provide an \texttt{einsum} function with the exact same user interface). Using or not using the Einstein summation is often the key difference between feasible and unfeasible computational cost. Here we show how to define a customised loss function that implements Eq.~\ref{eq:chi2-with-cholesky} for \texttt{tensorflow}:
\begin{verbatim}
def cholesky_weighted_loss(Linvs):
    
    def get_loss(y_true, y_pred):
        # Compute residual ... shape N x K
        r = y_true - y_pred
        # Linvs has shape N x K x K
        # Use Einstein summation: nij x nj -> ni
        Linv_r = tf.einsum('nij,nj->ni', Linvs, r)
        # Square the unit residuals and sum the up.
        return tf.reduce_sum(tf.square(Linv_r))
    return get_loss
\end{verbatim}
Under no circumstances whatsoever should a for-loop over the data be used to evaluate $\chi^2$. A for-loop would be computationally expensive, for realistic sample sizes it is usually prohibitive.

Assuming that a \texttt{tensorflow} model has been defined, this customised loss function can be set when compiling the model:
\begin{verbatim}
model.compile(loss=cholesky_weighted_loss(Linvs)) 
\end{verbatim}
Note that it is unfortunately not possible to handle the inverse Cholesky decompositions via the \texttt{weights} option in \texttt{tensorflow}'s loss.

\section{\gaia DR4 archive tables}\label{app:archive-tables}

In this section we provide a brief description of the various tables available on the \gdr{4} archive containing \xp data. A more detailed description of all tables and fields is available in the \gdr{4} documentation at \href{https://gea.esac.esa.int/archive/documentation/GDR4/index.html}{https://gea.esac.esa.int/archive/documentation/GDR4/index.html}.

\texttt{xp\_summary} provides for each source a number of parameters related to its mean \xp spectra, such as number of transits, number of transits affected by crowding or truncation (specific counters are provided for contaminated, blended, de-blended and de-truncated transits), statistics of the source update solution that generates the mean spectra (standard deviation, $\chi^2$, number of rejected measurements) and suggested number of relevant coefficients. The epoch counters refer only to epochs that contributed to the mean spectra. Separate parameters are provided for BP and RP.
This table is meant to be used to refine queries to avoid downloading large amounts of unnecessary data.

\texttt{xp\_continuous\_mean\_spectrum} provides access to the mean spectra in their continuous representation. For each \xp type, the table provides the array of coefficients, coefficient errors and correlations as well as the same statistics of the source update solution and suggested number of relevant coefficients available in \texttt{xp\_summary}. 
The structure of this table has not changed since \gdr{3}. A description of the various parameters is also available in App.~B in \cite{2023A&A...674A...2D}.

The new table \texttt{xp\_epoch\_crowding} contains transit-level information on the crowding status. It gives the list of source identifiers of treated and un-treated contaminating and blending sources as well as a rough estimate of the additional flux due to crowding within the window. Separate parameters are available for BP and RP. The \texttt{bp/rp\_proc\_flags} informs about the reliability of the various fields: transits that were too close to the edge of the CCD or to an attitude gap could have incomplete crowding information.

Epoch spectra are available via the \texttt{xp\_epoch\_spectrum} table. The spectrum is defined by three arrays containing PWL, flux and flux error and by the observation time. The three arrays have always length equal to 60. A number of additional parameters are provided for each spectrum to enable selecting the appropriate instrument model calibration. These are the gate, the window class, the AC coordinate, the AC centring error and AC rate. An additional array, of variable length, lists the indices of the samples that were flagged by the outlier detection (Sect.~\ref{sec:outliers}).

Note that \texttt{xp\_continuous\_mean\_spectrum}, \texttt{xp\_epoch\_crowding} and \texttt{xp\_epoch\_spectrum} are not available through the main archive TAP interface. Data are delivered via the Massive Data service indexed by the VO DataLink protocol. More details are available in Chapter 25 of the \gdr{4} documentation.

\section{Acknowledgements}\label{app:acknowledgements}

This work has been financially supported by the United Kingdom Space Agency, through the following grants to the University of Cambridge, ST/W002469/1, ST/X00158X/1, ST/Z000467/1, ST/Z000475/1, ST/Z000459/1, and ST/N000595/1, ST/S000976/1, ST/K000209/1, ST/W002493/1, ST/Z000475/1, ST/X001601/1 to the University of Edinburgh.
This work used IRIS computing resources funded by the Science and Technology Facilities Council (UK). 

R.A.\ thanks the German Space Agency DLR for support (grants 50QG1403, 50QG2102, and 50QG2605) and gratefully acknowledges the financial support provided by the German Federal Ministry of Research, Technology and Space (BMFTR) in the framework of the Knowledge creates perspectives for the region!, for the project StStG -- DZA -- Aufbauphase: Deutsches Zentrum f\"ur Astrophysik, Gro\ss{}forschungszentrum in der s\"achsischen Lausitz: Aufbauphase 2026, grant number 03WSP1746.

The Italian participation in DPAC has been supported by Istituto Nazionale di Astrofisica (INAF) and the Agenzia Spaziale Italiana (ASI) through grants I/037/08/0,  I/058/10/0,  2014-025-R.0, 2014-025-R.1.2015, 2018-24-HH.0 and grant 2025-10-HH.0 (PI M.G. Lattanzi to June 2026; PI R. Drimmel from June 2026 on) to INAF.
Co-funded by the European Union (ERC-2022-AdG, "StarDance: the non-canonical evolution of stars in clusters", Grant Agreement 101093572, PI: E. Pancino).

This work was supported by the Spanish
MICIN/AEI/10.13039/501100011033 and by "ERDF A way of making Europe"
by the European Union through grant PID2021-122842OB-C21 and PID2024-157964OB-C21, and the Institute of Cosmos Sciences University of Barcelona
(ICCUB, Unidad de Excellence Mar\'ia de Maeztu) through grant CEX2024-001451-M and the project 2021-SGR-00679 GRC de l'Ag\`encia de Gesti\'o
d'Ajuts Universitaris i de Recerca (Generalitat de Catalunya).

Y.~F. and A.~L. acknowledge the BELgian Federal Science Policy Office (BELSPO) for the provision of Gaia financial support in the framework of the PRODEX Programme of the European Space Agency (ESA) under contract number 4000150963. A.~L. acknowledges in part funding by the Belgian Federal Science Policy Office - Policy for Science Program Contract No.
P4S/251/Gaia-BRASS.

The Dutch participation in the photometric processing has been supported
by the Netherlands Research School for Astronomy (NOVA).

This work was supported by the Croatian Science Foundation under the project number IP-2025-02-1942 and has been financed within the Tenure Track Pilot Programme of the Croatian Science Foundation and the Ecole Polytechnique F\'ed\'erale de Lausanne and the Project TTP-2018-07-1171 "Mining the Variable Sky", with the funds of the Croatian-Swiss Research Programme.
\end{appendix}

\end{document}